\pdfoutput=1
\documentclass{article}

\usepackage{arxiv}
\usepackage[utf8]{inputenc}
\usepackage[T1]{fontenc}
\usepackage{amsmath}
\usepackage{stix}
\usepackage{booktabs}
\usepackage{tabularx}
\usepackage{placeins}
\usepackage{graphicx}
\usepackage{microtype}
\usepackage{xurl}
\usepackage[authoryear,round]{natbib}
\usepackage{xcolor}
\definecolor{navy}{HTML}{003049}
\usepackage[colorlinks=true,linkcolor=navy,citecolor=navy,urlcolor=navy]{hyperref}
\usepackage{doi}

\makeatletter
\renewcommand{\@maketitle}{%
  \vbox{%
    \hsize\textwidth
    \linewidth\hsize
    \vskip 0.1in
    \centering
    {\LARGE\sc \@title\par}
    \vskip 0.3in
    \begin{tabular}[t]{c}\@author\end{tabular}%
    \vskip 0.3in \@minus 0.1in
  }
}
\makeatother
\renewcommand{\headeright}{}

\graphicspath{{figures/}}

\title{DamBreakNet: A Hydrograph-Conditioned Convolutional Neural Network for Dam-Break Flood Mapping}
\author{\textbf{Marcus N\'obrega Gomes J\'unior}\\
  Department of Earth System Science, Stanford University\\
  Braun Hall, Room 315, 450 Jane Stanford Way, Stanford, CA 94305, USA\\
  \texttt{mngomes@stanford.edu}}
\date{}

\renewcommand{\shorttitle}{\small DamBreakNet: A Hydrograph-Conditioned Convolutional Neural Network for Dam-Break Flood Mapping}
\hypersetup{pdftitle={DamBreakNet: A Hydrograph-Conditioned Convolutional Neural Network for Dam-Break Flood Mapping},
  pdfauthor={Marcus N\'obrega Gomes J\'unior},
  pdfkeywords={deep learning , surrogate modelling , shallow water equations , flood hazard , population exposure , dam safety , Brazil}}

\begin{document}
\maketitle

\begin{abstract}
By 2050, most people worldwide will live downstream of dams built mainly in
the 20th century, yet many lack a flood map. In Brazil, only 128 of the 1,308
dams rated high risk and high potential damage report an Emergency Action
Plan. Two-dimensional models can map these floods but need a separate setup and
run per dam. DamBreakNet, a convolutional neural network trained
on two-dimensional full-momentum simulations, predicts maximum flood extent,
depth, velocity, and hazard from terrain, land cover, soil, and the breach
hydrograph. We trained it on 382 dams and tested it on 34 dams from withheld
basins and 232 dams with reservoirs below the training range. We compared
it with an empirical method (LNEC/ANA), a terrain method (HAND), and a
one-dimensional model (HydroHP), scored against these simulations. On the
test dams, DamBreakNet had a median critical success index of 0.70 for flood
extent, against 0.36 for LNEC/ANA, 0.40 for HAND, and 0.59 for HydroHP, each
on the dams it mapped. It had the lowest median errors in depth (0.53~m) and
exposed population (22\%), and its velocity and hazard errors were a third and
a quarter of HydroHP's. It took 11~s per dam, about 140 times faster than the
two-dimensional model (25~min), against 1 to 3~s for LNEC/ANA and HAND and
2~min for HydroHP. On the smaller dams,
its median critical success index was 0.51, against 0.24 to 0.30 for the
baselines. A QGIS plugin maps a selected dam with DamBreakNet, LNEC/ANA, and
HAND.
\end{abstract}


\section{Introduction}
\label{sec:introduction}

Dams supply water, food, and energy to much of the world, which has more than
58,700 large dams \citep{PereraEtAl2021}, and the Global Dam Watch database maps
more than 41,000 river barriers and 35,000 reservoirs \citep{LehnerEtAl2024}. Many of these
structures are ageing, and by 2050 most of the world's people will live
downstream of reservoirs impounded by dams built mainly in the 20th century
\citep{PereraEtAl2021}. The consequences of a failure therefore grow as
settlements expand below ageing dams. Modelling of the Brumadinho tailings dam
failure in Brazil reconstructed how the flood caused the loss of life and how
that loss could have been reduced \citep{LumbrosoEtAl2021}, which shows why
emergency preparedness must be in place before a dam fails.

Preparing for a potential dam break usually requires prior mapping of the flood
it would propagate downstream. Brazilian dam-safety law therefore requires every
Emergency Action Plan to delineate its evacuation zones from a flood map
\citep{Brasil2020Lei14066}. Yet many dams still lack both a plan and a flood
map. Of the 28,085 dams listed in the 2024/2025 national dam safety report,
1,308 are classified as high
risk and high associated potential damage, and only 128 of these report an
Emergency Action Plan \citep{ANA2025RSB}.

Part of the reason is that dam-break mapping is costly, not only because it
requires advanced expertise but also because of its data requirements. Beyond
flood extent, a complete dam-break study must also map flow depth, velocity, and
flood hazard, the product of depth and velocity. These quantities determine
whether the flood water is unsafe for people and vehicles and whether
it can damage buildings \citep{AIDR2017}. Two-dimensional shallow-water models
are well suited to this problem, because they represent lateral flow spreading,
momentum exchange, and the interaction of the flood wave with complex
topography. High-resolution applications of these models support
emergency action planning by predicting the magnitude and arrival time of the
flood downstream of hypothetical dam failures \citep{FerrariEtAl2023}. However, each
model requires detailed terrain, a breach hydrograph, and boundary conditions
for its own dam, and its computational cost grows with domain size, grid
resolution, simulated duration, and the number of scenarios. GPU solvers
solve the full equations faster \citep{MoralesHernandezEtAl2021}, yet every
dam still requires its own model setup and its own simulation.

Faster methods trade part of this physical detail for computational speed. The
simplified procedure of LNEC (the Portuguese National Laboratory for Civil
Engineering) and ANA (the Brazilian National Water and Sanitation Agency), here
called LNEC/ANA, estimates breach outflow, downstream attenuation, and flood levels from a limited set of dam and valley descriptors. It then
converts these estimates into a flood zone in a geographic information system
\citep{RoloEtAl2022}. Terrain-based methods simplify the problem further by using
digital elevation data to identify low-lying areas hydrologically connected to
the drainage network. The Height Above the Nearest Drainage (HAND) descriptor,
for example, gives the elevation of each cell above the channel to which it
drains \citep{NobreEtAl2011}. Workflows such as GeoFlood combine it with
discharge and stage estimates to produce inundation maps efficiently
\citep{ZhengEtAl2018}. These maps depend on the terrain data, the channel
network, and the rating-curve parameters, and their rating curves and flood
extents have been tested against hydraulic models and observed floods
\citep{GodboutEtAl2019,GarousiNejadEtAl2019,JohnsonEtAl2019}. Because they
require little hydraulic computation, terrain-based methods scale to large
domains, but their simplified representation of flow can fail where floodplain
storage, complex flow paths, backwater, or lateral momentum exchange control the
flood dynamics.

One-dimensional hydrodynamic models sit between these simplified methods and
full two-dimensional hydrodynamics. They solve the continuity and momentum
equations along a channel network, routing the translation and attenuation of a
dam-break wave with far fewer computational cells than a two-dimensional grid.
Their results become a flood map only when the water levels of the
cross-sections are projected onto the terrain, however, and this projection
limits how well they represent overbank flow that leaves the main channel or
follows several floodplain paths. Their skill relative to two-dimensional models
therefore depends on the reach and on the data available for calibration
\citep{HorrittBates2002}. A simplified method may suffice in a confined valley,
but on a wide floodplain a small error in water level produces a large error in
flooded area, which is why our benchmark uses a two-dimensional full-momentum
model as its ground truth.

Deep learning offers a way to avoid repeated numerical simulation altogether. A
surrogate model learns, from many runs of a numerical model, to map the model
inputs to its hydraulic outputs, and then predicts these outputs in seconds.
Convolutional networks have predicted maximum water-depth maps from topography
and rainfall in this way, including at locations and for events excluded from
training \citep{LoweEtAl2021}, and a conditional generative network has predicted
flood depth in urban catchments excluded from training \citep{DoLagoEtAl2023}. In
flood mapping, these models are generally much faster than numerical solvers,
and their generalization to cases outside the training data remains a key test
of their usefulness \citep{BentivoglioEtAl2022}. Recent graph-based models have
also moved beyond a fixed raster domain. The multi-scale
shallow-water-equations graph neural network of \citet{BentivoglioEtAl2025}
predicts time-varying depth and unit discharge on unseen meshes, topographies,
and boundary conditions, and a later application extended it to probabilistic
dike-breach mapping with different breach locations and hydraulic structures
\citep{BentivoglioEtAl2026}. These results show that neural surrogates can
generalize beyond the simulations they were trained on, although each new
architecture, output, region, and application still requires its own evaluation.

For large dam inventories, this leaves an open question. Neural surrogates are
usually evaluated only against the numerical model that generated their training
data, which measures how closely they reproduce that model but not whether they
outperform the rapid methods that flood-mapping standards often specify. A fair
evaluation therefore runs the neural model alongside these methods on whole dams
from basins withheld from training. It must also propagate the map errors into
population exposure, because exposure estimates depend on the resolution of
both the flood map and the population data \citep{SmithEtAl2019}. Two maps with similar
skill scores can therefore place different numbers of people in the flood.

This study makes that evaluation. We developed DamBreakNet, a
hydrograph-conditioned convolutional neural network trained on two-dimensional
full-momentum simulations, for rapid dam-break mapping across large dam
inventories. It requires only static inputs (terrain, land cover, and soil), the
location of the dam, and its breach hydrograph, which is derived from the dam
height, crest length, and reservoir volume through empirical breach relations.
From these inputs, DamBreakNet predicts the maximum flood extent, depth,
velocity, and hazard (the largest product of depth and velocity at one time).
Maps of maximum values do not resolve the timing of the flood, but they show
where the water reaches, how deep and fast it becomes, and where it is most
dangerous. They are also the standard product of dam-break studies, because they
are easier to interpret and to use in emergency planning than time-varying flood
animations. Such a method must be judged on both accuracy and computational
cost. A fast map has little value if it misses settlements on the
floodplain, whereas a small gain in accuracy may not justify much greater
computing when thousands of dams must be mapped.

We built this evaluation on 450 Brazilian dams with reservoirs of at least
0.5~hm$^3$, which include most of the dams of this size that the national register
classifies as high risk and high associated potential damage. Because these dam
failures are hypothetical, no observed flood exists against which to score the
maps, so HydroPol2D full-momentum simulations serve as the ground truth for every
method. We evaluate DamBreakNet separately on the training dams and on dams from
basins withheld from model development, and we run LNEC/ANA, HAND, and the
open-source one-dimensional model HydroHP on the same withheld dams, comparing
the methods wherever their outputs allow. The four methods are also compared on
232 external dams, whose reservoirs fall below the training range. The study
answers five questions:

\begin{enumerate}
  \item How closely does DamBreakNet reproduce the HydroPol2D maximum flood extent, depth, velocity, and hazard on training dams and on dams from withheld basins?
  \item How do DamBreakNet, LNEC/ANA, HAND, and HydroHP compare in flood extent and maximum depth and, where a method provides them, in maximum velocity and hazard?
  \item How do these methods trade accuracy against computational time, relative to HydroPol2D?
  \item Under which terrain and hydraulic conditions do the maps fail, and do these failure modes differ between training dams and dams from withheld basins?
  \item How do errors in the depth maps propagate into the population exposed to more than 0.05, 0.30, and 1.00~m of water?
\end{enumerate}

The paper is organized as follows. Section~\ref{sec:methods} describes the dams,
the inputs, the four mapping methods, and the HydroPol2D benchmark.
Section~\ref{sec:results} reports accuracy, computational time, and population
exposure on the test dams and on the external dams. Section~\ref{sec:discussion}
discusses where each method performs well and where it fails, and
Section~\ref{sec:conclusion} concludes.

\section{Data and methods}
\label{sec:methods}

\subsection{Study design}

\begin{figure}[!htbp]
  \centering
  \includegraphics[width=\textwidth]{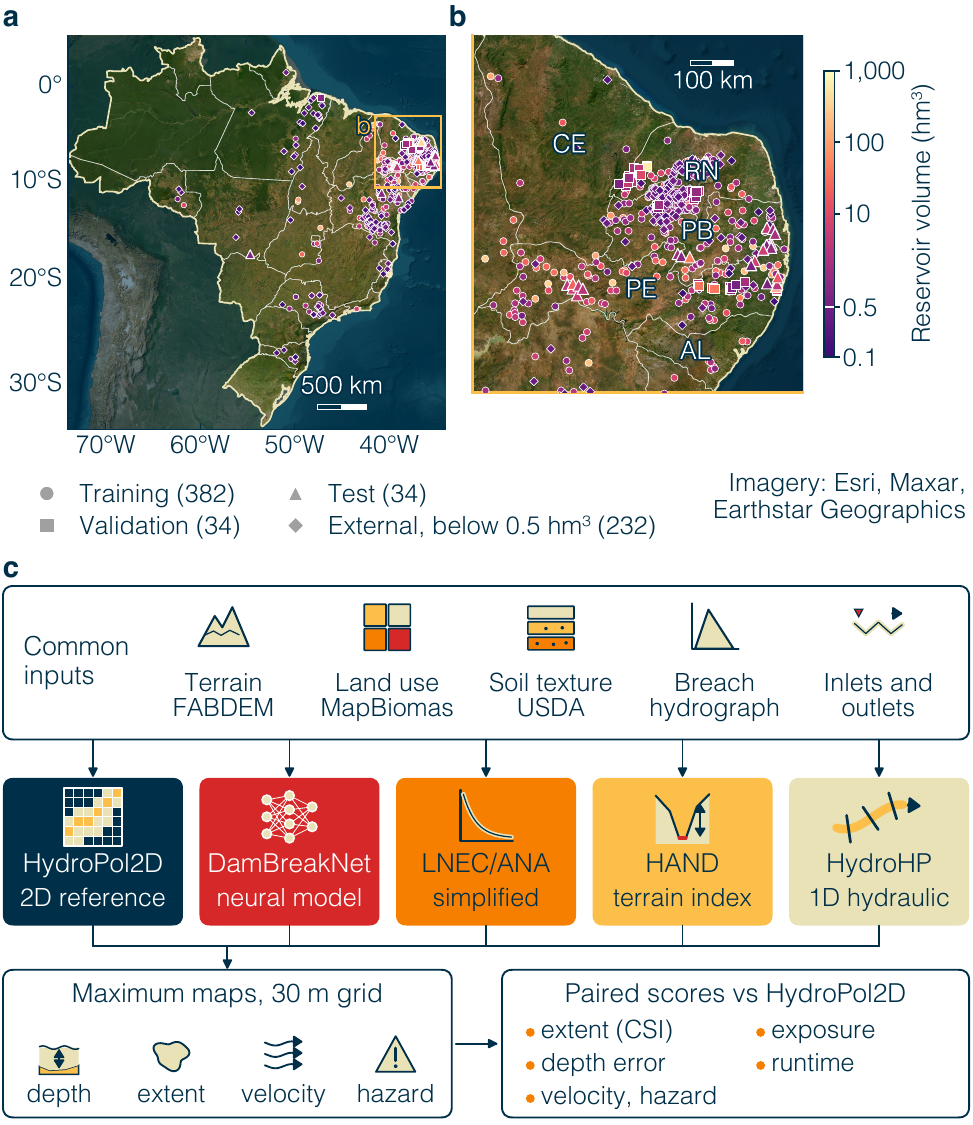}
  \caption{Study design. (a) The 450 primary dams and the 232 external dams
  (reservoirs below 0.5~hm$^3$) on satellite imagery. (b) The northeast of
  Brazil, where most validation and test dams are located. (c) Every method
  starts from the same inputs, and its maximum maps are evaluated against the
  HydroPol2D benchmark maps on the same 30~m grid. All methods ran on the 34
  test dams from 9 withheld basins and on the 232 external dams.}
  \label{fig:study-design}
\end{figure}

We compared four rapid methods with HydroPol2D, a two-dimensional hydrodynamic
model that served as the benchmark
\citep{GomesJuniorEtAl2023HydroPol2D,HydroPol2DDocs}, on the same dams. Three
are baseline methods, the LNEC/ANA procedure \citep{RoloEtAl2022}, a
terrain-based Height Above Nearest Drainage (HAND) method
\citep{NobreEtAl2011,ZhengEtAl2018}, and the one-dimensional hydrodynamic model
HydroHP \citep{GomesJuniorEtAl2023}. The fourth is DamBreakNet, the
convolutional neural network developed here. Every method received the same
dam locations, terrain grids, domains, and valid-cell masks, and all except
LNEC/ANA, which computes its own peak discharge, also received the same breach
hydrograph. Each method was then evaluated dam by dam against the HydroPol2D
benchmark, in both accuracy and run time (Fig.~\ref{fig:study-design}). All
methods produce maximum depth and flood extent, and a cell is defined as wet
when its maximum depth reaches 0.05~m. Only DamBreakNet and HydroHP also
produce maximum velocity and maximum hazard, so these two fields were compared
separately. The baselines used fixed settings, and no method was tuned to match
HydroPol2D on the dams used to evaluate it.

The primary dams are 450 Brazilian dams with reservoir volume
$V\geq0.5$~hm$^3$, and dams with smaller reservoirs were kept separate to test
the model on volumes below the training range. All 450 primary dams and the 232
external dams come from the inventory of the Brazilian National Dam Safety
Information System (SNISB), which classifies them as high risk and high
associated potential damage \citep{ANA2025RSB}. The inventory lists 578 dams
with this classification, a reservoir volume of at least 0.5~hm$^3$, and no
tailings. Of the 128 not used here, 126 lack the height, crest length, or
construction material needed to derive a breach hydrograph. Of the 450 primary
dams, only 43 report an Emergency Action Plan (238 report none, and 169 give no
information), and none of the 68 validation and test dams reports one. Among
the external dams, 12 of 232 report a plan.

The 450 primary dams were partitioned by level-8 HydroBASINS basin
\citep{LehnerGrill2013} into 382 training, 34 validation, and 34 test dams, so
that no basin occurs in more than one set. The training set contained 208
basins, the validation set 5, and the test set 9. Validation and test dams
therefore come from withheld basins, which contain no training dam, so the test
set measures transfer to terrain that was not used in training. The sets were
balanced in dam height, reservoir volume, and hydrograph peak and volume.
Because every domain reaches 20~km downstream, the domains of 6 test and 10
validation dams overlap the domain of a training dam, although no basin is
shared, so the test results are also given for the 28 test dams without such
an overlap. The validation dams served for
checkpoint selection, that is, to choose which saved training epoch of
DamBreakNet to keep, and for monitoring the model during development. The test
dams, in contrast, were not used to select the architecture, loss function,
training epoch, or any baseline parameter.

The 232 external dams, with $0.1\leq V<0.5$~hm$^3$, test extrapolation to
reservoirs smaller than any training dam. A further candidate was excluded
because terrain data were missing for its site, so it had no HydroPol2D run.
The external dams were not used for training, validation, calibration, or model
selection, and DamBreakNet mapped them with the same three trained models,
without retraining. Their inputs used the same fixed transformations as those
of the training dams, and land-cover and soil classes absent from the training
dams were assigned to the unknown class. For comparison with this
extrapolation, LNEC/ANA, HAND, and HydroHP were also run on the external dams
with the same fixed settings.

The common spatial inputs were the 30~m FABDEM digital elevation model (DEM)
\citep{HawkerEtAl2022}, the 2024 MapBiomas land-cover classes
\citep{SouzaEtAl2020}, and the OpenLandMap surface-soil texture class
\citep{Hengl2018}, defined in the texture system of the United States
Department of Agriculture (USDA). All rasters were reprojected to a local
Universal Transverse Mercator coordinate system and aligned to a common 30~m
grid for each dam, with categorical rasters resampled by nearest neighbour.
Because FABDEM and the soil texture map have global coverage, the same inputs
can be built for dams in other countries, where land cover would come from a
global product such as ESA WorldCover. Its 11 classes must then be matched to
the 27 MapBiomas classes. Some MapBiomas classes, such as individual crop types,
have no WorldCover counterpart, so the matched map is coarser than the one
DamBreakNet was trained on, and classes that cannot be matched enter as the
unknown class. The effect of this class matching on the maps was not tested.

The dam attributes came from the SNISB inventory, which gives dam height, crest
length, reservoir volume, construction material, and use. Dam height and
reservoir volume are also listed for many dams in other national registers and in global
databases such as Global Dam Watch \citep{LehnerEtAl2024}, so the breach
hydrographs can be built outside Brazil wherever the crest length is also known.
Tailings and residue dams were excluded, because their failures can release
mudflows with non-Newtonian rheology \citep{LumbrosoEtAl2021}, which a
clear-water hydrodynamic model does not represent. Records without the attributes
needed to derive a breach hydrograph were also excluded.

Table~\ref{tab:cohort-characteristics} summarizes the dam dimensions and the
resulting breach hydrographs. To derive these hydrographs, the six construction
materials in the inventory were grouped into two breach classes, with a piping
breach scenario for embankment dams and a rapid structural breach scenario for
concrete and masonry dams (Table~\ref{tab:breach-classes}). The equations use
only the inventory geometry and reservoir volume, none of them was calibrated
against HydroPol2D, and every quantity in
Table~\ref{tab:cohort-characteristics} was available for all 450 dams.

\begin{table}[!htbp]
  \caption{Dam dimensions and breach hydrographs. Values are medians, with the
  interquartile range in brackets.}
  \label{tab:cohort-characteristics}
  \centering
  \small
  \setlength{\tabcolsep}{5pt}
  \renewcommand{\arraystretch}{1.12}
  \begin{tabularx}{\textwidth}{@{}Xccc@{}}
    \toprule
    Characteristic & All dams ($n=450$) & Embankment ($n=404$) & Concrete/masonry ($n=46$) \\
    \midrule
    \multicolumn{4}{@{}l}{\textit{Inventory geometry}} \\
    Dam height, $H$ (m) & 10.1 [7.8, 16.0] & 10.0 [7.7, 15.4] & 14.8 [10.6, 27.0] \\
    Crest length, $L$ (m) & 287 [195, 435] & 299 [205, 447] & 160 [107, 385] \\
    Reservoir volume, $V$ (hm$^3$) & 1.50 [0.85, 5.83] & 1.35 [0.83, 4.54] & 5.45 [1.63, 35.56] \\
    \addlinespace[2pt]
    \multicolumn{4}{@{}l}{\textit{Derived breach and hydrograph}} \\
    Average breach width, $B_{\mathrm{avg}}$ (m) & 30.0 [30.0, 45.6] & 30.0 [30.0, 39.8] & 56.0 [37.5, 134.8] \\
    Formation time, $t_f$ (min) & 39.6 [29.0, 61.3] & 42.5 [32.6, 65.6] & 5.0 [5.0, 5.0] \\
    Applied hydrograph peak, $Q_p$ (m$^3$~s$^{-1}$) & 795.8 [463.1, 1843.9] & 701.8 [439.8, 1555.1] & 1991.3 [1222.7, 8382.5] \\
    Applied hydrograph duration, $D$ (h) & 1.26 [0.87, 2.50] & 1.22 [0.86, 2.31] & 1.56 [0.89, 2.64] \\
    \bottomrule
  \end{tabularx}
\end{table}

\begin{table}[!htbp]
  \caption{Breach and inflow-hydrograph equations used for the two dam classes.}
  \label{tab:breach-classes}
  \centering
  \footnotesize
  \setlength{\tabcolsep}{5pt}
  \renewcommand{\arraystretch}{1.22}
  \begin{tabularx}{\textwidth}{@{}p{0.22\textwidth}XX@{}}
    \toprule
    Quantity or assumption & Embankment & Concrete or masonry \\
    \midrule
    Inventory materials, $n$
      & Earthfill, 399; earth-rockfill, 5
      & Masonry, 22; roller-compacted concrete, 12; conventional concrete, 7; cyclopean concrete, 5 \\
    Cases, $n$ (training/validation/test)
      & 404 (346/29/29)
      & 46 (36/5/5) \\
    Failure representation
      & Piping breach with side parameter $z=0.7$
      & Rapid structural breach with vertical sides ($z=0$) \\
    Average breach width, $B_{\mathrm{avg}}$
      & $\max\!\left[30,\min\!\left(0.27V^{0.32}H^{0.04},0.95L\right)\right]$
      & $\max\!\left[30,\min\!\left(0.35L,L\right)\right]$ \\
    Bottom breach width, $B_b$
      & $\max\!\left(1,B_{\mathrm{avg}}-0.7H\right)$
      & $B_{\mathrm{avg}}$ \\
    Formation time, $t_f$
      & $63.2\sqrt{V/(gH^2)}$
      & $\max(300,10H)$ \\
    Nominal peak estimate, $Q_F$
      & $0.607V^{0.295}H^{1.24}$
      & $1.4\left(0.607V^{0.295}H^{1.24}\right)$ \\
    \midrule
    Hydrograph duration, $D$
      & \multicolumn{2}{c}{$\displaystyle \max\!\left(\frac{2V}{Q_F},1.05t_f\right)$} \\
    Time to peak, $t_p$
      & \multicolumn{2}{c}{$\displaystyle \min(t_f,0.8D)$} \\
    Applied peak, $Q_p$
      & \multicolumn{2}{c}{$\displaystyle 2V/D$} \\
    Applied inflow, $Q(t)$
      & \multicolumn{2}{p{0.66\textwidth}}{Linear rise from $(0,0)$ to $(t_p,Q_p)$, followed by linear recession to $(D,0)$. The discretized ordinates were rescaled so that their trapezoidal integral equalled $V$.} \\
    \bottomrule
  \end{tabularx}
  \par\medskip
  \begin{minipage}{\textwidth}
    \raggedright\footnotesize
    $V$ is reservoir volume (m$^3$), $H$ is dam height (m), $L$ is crest length
    (m), and $g$ is gravitational acceleration. Widths are in m, times are in
    s, and discharges are in m$^3$~s$^{-1}$. The embankment breach width and formation
    time follow \citet{Froehlich2008}, and the nominal peak follows
    \citet{Froehlich1995}. The concrete and masonry relations are simple
    fixed assumptions.
  \end{minipage}
\end{table}

Each dam has its own model domain, which follows the valley downstream of the
dam, because a basin polygon would include upstream land that a dam-break flood
does not reach and could truncate the flood extent downstream. The domain
follows the main downstream reach for 20~km, a length that covers the reach
with the shortest flood arrival times, and hence the least warning time, while
keeping the 30~m simulations computationally tractable. Every domain reaches
20~km downstream of the dam, or the coast where the river reaches the sea
first, which was the case for 9 of the 450 primary dams and 5 of the 232
external dams. Laterally, the domain includes land up to twice the dam height above the
reach at the dam, and this limit decreases to one dam height beyond 1.5~km, so
the domain is widest where flood stages are highest. HAND, an input of
DamBreakNet and of the HAND method, was computed relative to this reach.
Supplementary Section S14 gives the full rule, including the inlet and outlet
cells.

\subsection{HydroPol2D numerical benchmark}

HydroPol2D \citep{GomesJuniorEtAl2023HydroPol2D}, run with its full-momentum
solver \citep{HydroPol2DDocs}, solved the conservative form of the depth-averaged shallow-water equations on the 30~m
grid. With the unit discharges $q_x=hu$ and $q_y=hv$ and bed elevation $z$, the
equations solved were
\begin{align}
  \frac{\partial h}{\partial t}
  +\frac{\partial q_x}{\partial x}
  +\frac{\partial q_y}{\partial y}
  &= r-f+s_q-s_o,                                                   \\
  \frac{\partial q_x}{\partial t}
  +\frac{\partial}{\partial x}\left(\frac{q_x^2}{h}+\frac{gh^2}{2}\right)
  +\frac{\partial}{\partial y}\left(\frac{q_xq_y}{h}\right)
  &= -gh\frac{\partial z}{\partial x}
  -\frac{gn^2q_x\sqrt{q_x^2+q_y^2}}{h^{7/3}},                       \\
  \frac{\partial q_y}{\partial t}
  +\frac{\partial}{\partial x}\left(\frac{q_xq_y}{h}\right)
  +\frac{\partial}{\partial y}\left(\frac{q_y^2}{h}+\frac{gh^2}{2}\right)
  &= -gh\frac{\partial z}{\partial y}
  -\frac{gn^2q_y\sqrt{q_x^2+q_y^2}}{h^{7/3}},
  \label{eq:hydropol2d-swe}
\end{align}
where $r$ is rainfall, $f$ is infiltration, $s_q$ is prescribed inflow, $s_o$
is the outlet sink, and $n$ is the Manning roughness coefficient. Rainfall and
infiltration were set to zero, so that each run resolves the hydraulics of the
breach flood alone. The breach hydrograph entered as a mass source on inlet
cells at the toe of the embankment, on the main channel within the embankment
footprint, and was shared among these cells in proportion to their critical
discharge at the peak water level. The rapid methods received the inlet cells
of the dam section, which lie on the same channel at most 115~m upstream of
the toe. Manning roughness was assigned from the MapBiomas land-cover class of
each cell and ranged from 0.030~s~m$^{-1/3}$ for urban areas to
0.150~s~m$^{-1/3}$ for mangrove (Supplementary Section S4), with no
case-specific calibration.

The full-momentum solver used a first-order finite-volume scheme with
Harten-Lax-van Leer (HLL) fluxes \citep{HartenEtAl1983}, hydrostatic
reconstruction of the bed \citep{AudusseEtAl2004}, which keeps depths
non-negative and a lake at rest, and a conservative update of momentum. The
time step was adaptive, with a Courant number of 0.5 and limits of 0.001 and
10~s, and cells shallower than 1~mm were treated as dry. Domain boundaries were
closed walls except at the outlet cells, where a normal-flow condition with a
slope of 0.02 removed water. Each simulation started from a dry domain, and no
limit was placed on velocity. Every run passed a mass-balance check, with a
water-balance residual below $10^{-6}$ of the inflow volume.

Every run covered 48~h, and each map records the maxima reached within that
horizon. Two hydrographs lasted longer than 48~h, those of A\c{c}ude Grande
(test set, 105~h) and Barragem do Rio Pequeno (training set, 101~h). At 48~h,
the inflow was still 65\% of the peak at A\c{c}ude Grande and 63\% at Barragem
do Rio Pequeno, but both dams were kept so that every dam followed the same
simulation protocol. DamBreakNet therefore predicts the maximum fields over
48~h. For all other dams, the inflow ended before that horizon, so the maps
record the maxima of the entire flood. Because HydroPol2D is a
numerical benchmark, accuracy throughout the paper means agreement with the
HydroPol2D benchmark maps, on the assumption that the full-momentum
shallow-water equations represent these floods adequately.

\subsection{DamBreakNet}

\begin{figure}[p]
  \centering
  \includegraphics[width=\textwidth]{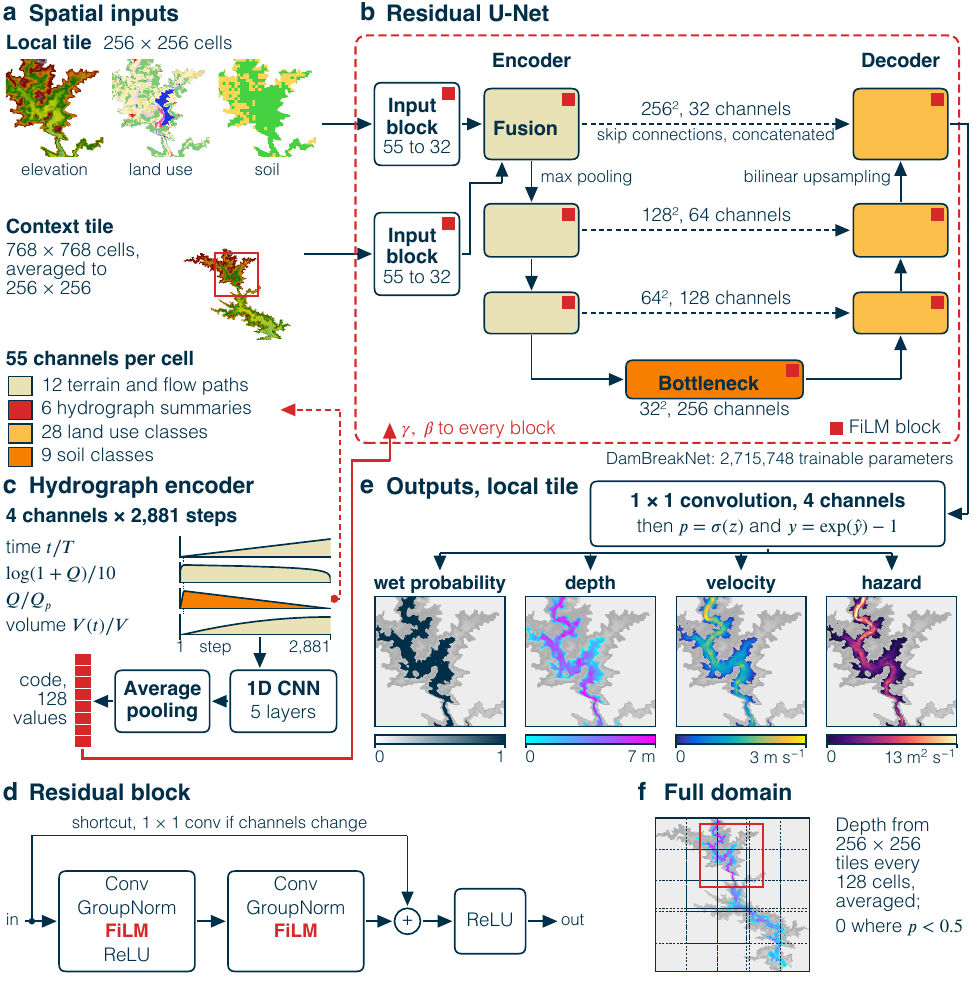}
  \caption{DamBreakNet, shown for the test dam Nilo Coelho. (a) Spatial
  inputs. Each cell has 55 channels, with 12 terrain and flow-path channels, 6
  hydrograph summaries with the same value in every cell, and one-hot channels
  for 28 land-use and 9 soil classes. The local tile covers $256\times256$ cells
  and is shown by its elevation, land use, and soil inside the model domain.
  The context tile covers $768\times768$ cells block-averaged to $256\times256$,
  and it is shown by its elevation, with the red square marking the local tile.
  (b) The residual U-Net. Each tile passes through its own input block, which
  maps 55 channels to 32, and the first encoder level fuses the two. Two more
  encoder levels and a bottleneck follow, with max pooling between encoder
  levels, bilinear upsampling between decoder levels, and skip connections
  concatenated in the decoder. Every block in the red frame (red squares) is
  modulated by the hydrograph embedding through feature-wise linear modulation
  (FiLM), which gives each block a scale $\gamma$ and a shift $\beta$. (c) The
  inflow hydrograph is resampled to 2,881 steps as the four channels shown. It
  passes through five one-dimensional convolutional layers and average pooling
  into an embedding of 128 values. The dashed red line links it to the six
  summary channels in (a). (d) A residual block, with FiLM after each group
  normalization. (e) A $1\times1$ convolution gives the wetness logit $z$ and
  three maps $\hat{y}=\log(1+y)$. They become the wet probability $p=\sigma(z)$
  and the maximum depth, velocity, and hazard, shown for seed 11 over the local
  tile of (a). (f) The full domain is predicted with $256\times256$ tiles at a
  stride of 128 cells, averaged where they overlap, and the maps are set to
  zero where the mean $p$ is below 0.5.}
  \label{fig:neural-architecture}
\end{figure}

The maximum flood fields depend on the valley topography and on the outflow
hydrograph of the breach, so DamBreakNet couples a convolutional
encoder-decoder for the spatial predictors with a one-dimensional convolutional
encoder for the hydrograph. The spatial network has a U-Net architecture
\citep{RonnebergerEtAl2015}, whose encoder and decoder represent the terrain at
several scales, from single cells to the whole valley. Its skip connections
pass high-resolution encoder features to the decoder, which preserves the fine
spatial detail of flood extent and depth maps. The hydrograph encoder embeds
the inflow in a latent vector that scales and shifts the spatial features of
every block through feature-wise linear modulation (FiLM) \citep{PerezEtAl2018},
so that the same valley can produce floods of different magnitude. The network
predicts the maximum fields in a single forward pass, without time stepping,
which is the source of its speed. DamBreakNet learned the mapping
\begin{equation}
  \mathcal{F}_{\theta}:\{\mathbf{X}_i(x,y),\mathbf{G}_i(t)\}
  \longrightarrow
  \{p_i,h_{\max,i},v_{\max,i},\mathcal{H}_{\max,i}\},
  \label{eq:neural-mapping}
\end{equation}
where $p_i$ is the predicted probability that the maximum depth reaches 0.05~m,
$\mathbf{X}_i$ contains the spatial predictors, $\mathbf{G}_i$ is the breach
hydrograph, and the other three outputs are the maximum depth, velocity, and
hazard fields. The model has 2,715,748 trainable parameters
(Fig.~\ref{fig:neural-architecture}).

The spatial input tensor had 55 channels, of which twelve described the terrain
and flow paths. These were relative elevation, slope,
HAND, log-transformed flow accumulation, channel position, distance to the
channel and to the inlet, along-path distance from the source, and the inlet,
outlet, downstream-path, and source-drainage masks. Six channels broadcast
hydrograph descriptors to every cell (transformed peak discharge, transformed
volume, duration, time-to-peak fraction, rising rate, and recession rate). The
remaining channels were one-hot encodings of 27 MapBiomas classes plus an
unknown class and of eight soil classes plus an unknown class, with the class
vocabularies taken from the training dams only. Continuous channels used fixed
transformations instead of normalization statistics fitted on the training
data, so preprocessing a new dam requires no information from the training set.
Relative elevation was centred on the domain median and, like HAND, divided by
100~m, and distances were expressed in km and clipped at 20~km.

The full hydrograph was resampled to 2,881 time steps over its own duration, so
that hydrographs of any length give an input of the same size. It was
represented by four channels (normalized time, $\log(1+Q)/10$, $Q/Q_p$, and
cumulative volume divided by total volume). A one-dimensional convolutional
encoder of five layers, with rectified linear activations and a final adaptive
average pooling, embedded it in a 128-dimensional latent vector. Its layers had
32, 64, 128, 128, and 128 channels and kernel sizes of 7, 7, 5, 5, and 3, with
stride two in layers two to four.

The spatial network, a multiscale residual U-Net \citep{RonnebergerEtAl2015},
received a local $256\times256$ tile and a context window three times wider,
block-averaged to $256\times256$ cells so that each tile also carries the
surrounding valley. Separate residual input blocks mapped the local and context
inputs from 55 to 32 channels, and the first encoder level fused them. The
network had three encoder levels with 32, 64, and 128 channels, a bottleneck
with 256 channels, and three decoder levels, with skip connections and group
normalization throughout. Max pooling halved the spatial dimensions between
encoder levels, and bilinear upsampling restored them in the decoder. The
hydrograph vector conditioned every residual block, including the input blocks,
through a residual form of FiLM \citep{PerezEtAl2018},
$\mathbf{a}'=\mathbf{a}(1+\boldsymbol{\gamma})+\boldsymbol{\beta}$, applied after each of the two normalization layers in a
block. A $1\times1$ convolution produced one wetness logit and three regression
maps $\hat{y}=\log(1+y)$, where $y$ is maximum depth, velocity, or hazard. The
log transform compresses the wide range of these values, so that the deepest
and fastest cells do not dominate the loss.

Training tiles were extracted at a stride of 128 cells, and additional tiles
per dam oversampled the hydraulic extremes, the flood boundary, and the inlet
and outlet. Up to 24 tiles were centred on cells in the top 10\% of depth, and
as many on the top 10\% of velocity and of hazard. As many again were centred
on the wet boundary and on the inlet, with up to 12 on the outlet. At most 64
completely dry tiles were kept per dam, so that dry land did not dominate the
training set, which had 31,938 tiles. A weighted sampler made boundary and peak
tiles 1.5 times as likely to be drawn. It also raised the sampling probability
by a factor of 1.3 for dams with a wet fraction below 0.02 and by a factor of 2
for a fixed list of hard training dams.

The regression loss was the smooth-L1 loss on the log-transformed targets over
the valid domain. Its per-cell weight was 5 on wet cells, 1 in a band within two
cells of them, and 0.15 on other dry cells. This small weight keeps dry cells in
the loss, so that false-positive depths are still penalized. The weight was
further multiplied by $1+c$, where $c$ was the largest tile-normalized
intensity among depth, velocity, and hazard. On wet cells and the band, it was
also multiplied by $1+0.5\exp(-d_s/2)$, where $d_s$ is distance from the source
path in km. The total loss was
\begin{equation}
  \mathcal{L}=\mathcal{L}_{\mathrm{reg}}
  +2\left(\mathcal{L}_{\mathrm{BCE}}+\mathcal{L}_{\mathrm{Tv}}
  +0.5\mathcal{L}_{\partial}\right)
  +0.5\mathcal{L}_{\mathrm{false\ dry}}
  +0.25\mathcal{L}_{\mathrm{false\ wet}},
  \label{eq:neural-loss}
\end{equation}
where $\mathcal{L}_{\mathrm{Tv}}$ is a Tversky loss with weights 0.3 on false
positives and 0.7 on false negatives. The binary cross-entropy weight was 5 on
wet cells and was multiplied by $1+2\exp(-|\phi|/0.20)$ near the signed wet
boundary $\phi$. The boundary term penalized wet probability outside the
boundary and dry probability inside it in proportion to $|\phi|$. The
false-dry term emphasized cells at least 0.25 normalized boundary-distance
units inside the inundation and wet cells on the source path. The objective
therefore penalized false negatives more heavily than false positives, because
a flood map that misses flooded land is more harmful than one that slightly
overpredicts the flood extent. The false-wet term limited this overprediction
by penalizing predictions outside the source drainage area, with a weight that
increased to its full value at 2~km from the source path.

To quantify how much the results depend on the random seed, three models were
trained with different random seeds (11, 22, and 33) and otherwise identical
settings. Each model was trained for the full 120 epochs with the Adam
optimizer, a batch size of 8, and a constant learning rate of $10^{-3}$. From
each run, the epoch with the highest validation score was kept, with the score
defined as
\begin{equation}
  S=\mathrm{CSI}_{0.05}-0.10\mathrm{FAR}_{0.05}
  -0.05|\ln B_{0.05}|+0.10\mathrm{POD}_{\mathrm{source}},
  \label{eq:checkpoint-score}
\end{equation}
where CSI is the critical success index, FAR the false alarm ratio, and $B$ the
wet-area ratio (Eq.~\eqref{eq:extent-metrics}). The term
$\mathrm{POD}_{\mathrm{source}}$ is the probability of detection (POD) on wet
source-path cells. The score thus rewards agreement in flood extent, penalizes
false-positive wet cells and a wet-area ratio different from one, and rewards
the detection of wet cells along the path from the dam.

For full-domain inference, the outputs and wet probabilities of overlapping
tiles were averaged. The inverse transform $y=\exp(\hat{y})-1$ was then
applied, negative values were set to zero, and all three continuous outputs
were set to zero where the mean wet probability was below 0.5. Instead of
ensembling the three seeds into one map, each seed's map was scored separately,
and the DamBreakNet score of a dam is the mean of its three seed scores. This
mean represents the accuracy of a single trained model, and the variation
across seeds is reported separately. Maps shown in figures are from seed 11,
chosen before the analysis.

\subsection{Baseline methods}

The three baseline methods test whether DamBreakNet improves on approaches that
require less computation or fewer hydraulic inputs. Each receives the same dam
location, common domain, terrain grid, main-reach trace, and breach hydrograph
whenever it needs them. Their governing equations are given below, and
Supplementary Sections S1 to S3 report the remaining coefficients,
cross-section construction, rating-curve procedures, and terrain-projection
algorithms. When a baseline run failed, the dam was recorded as having no map,
with the reason for the failure. Such a dam was not scored as a map with no
flooding, because a failed run does not predict a dry valley.

\paragraph{LNEC/ANA simplified procedure.}
The LNEC/ANA procedure \citep{RoloEtAl2022} takes the dam-break peak
discharge as the larger of two empirical estimates from reservoir volume $V$
(m$^3$) and dam height $H$ (m),
\begin{equation}
  Q_0=\max\left(0.0039\,V^{0.8122},\;0.607\,V^{0.295}H^{1.24}\right).
  \label{eq:lnec-peak}
\end{equation}
Empirical attenuation relations then reduce the peak with distance $x$ (m)
along the downstream reach,
\begin{equation}
  Q(x)=
  \begin{cases}
    Q_0\,10^{-0.01243\,x/1000}, & V\geq6.2~\mathrm{hm}^3,\\
    Q_0\,a\,e^{bx}, & V<6.2~\mathrm{hm}^3,
  \end{cases}
  \label{eq:lnec-attenuation}
\end{equation}
with $a=0.002\ln V+0.9626$ and $b=-0.20047\,(V+25000)^{-0.5979}$. At each of
21 cross-sections, the Manning-Strickler equation for uniform flow converts
$Q(x)$ to the stage $h$,
\begin{equation}
  Q(x)=K_s\,A(h)\,R(h)^{2/3}j^{1/2},\qquad K_s=15~\mathrm{m}^{1/3}\,\mathrm{s}^{-1},
  \label{eq:lnec-strickler}
\end{equation}
where $A$ is flow area and $R$ is hydraulic radius. The energy slope $j$ is
constant along the reach, and the Strickler coefficient $K_s$ is fixed in the
procedure, corresponding to a Manning coefficient
$n=1/K_s\approx0.067$~s~m$^{-1/3}$. Depth is then obtained by subtracting the
DEM from the water surface interpolated between the sections, and the flooded
area is restricted to the component connected to the breach. The method
requires basic dam attributes, a main-reach trace, and terrain cross-sections.
It assumes that the empirical attenuation relations and a constant Strickler
coefficient represent the downstream flood routing, and it produces maximum
depth and extent, but no time series, velocity, or hazard.

Our implementation follows the Python program published with the procedure
\citep{RoloEtAl2022}, including its 4~km section length, with three
modifications. First, where sections intersect, a deterministic rule rotates
them by the smallest angle that removes the intersection, in place of the
randomized correction of that program, so that every run gives the same map
(Supplementary Section S1). Second, the published program converts reservoir
volume with a factor that is inconsistent with the documented equations, so we
follow the documented units and describe the difference in
Supplementary Section S1. Third, the procedure's equation for the length of the affected
reach was omitted, because every method is evaluated on the same domain.

\paragraph{HAND-based synthetic-rating-curve mapping.}
HAND gives the elevation of each cell above the drainage cell into which it
flows \citep{NobreEtAl2011}, so that $\mathrm{HAND}=z-z_d$, where $z_d$ is the
elevation of that drainage cell. Our HAND method divides the main reach into
segments of equal length, at most 1.5~km each, so that no short remainder is
left at the downstream end. Following \citet{ZhengEtAl2018}, each segment is
assigned its local catchment and a synthetic rating curve derived from the
terrain. At stage $s$, a cell $c$ of the catchment is flooded to depth
$d_c(s)=\max(s-\mathrm{HAND}_c,0)$. The reach-averaged flow area $A_r(s)$ is
then the flooded volume of the catchment divided by the segment length. The
wetted perimeter $P_r(s)$ is likewise the wetted bed area of the catchment
divided by the segment length, and the hydraulic radius is $R_r=A_r/P_r$. The
synthetic
rating curve then follows from the Manning equation,
\begin{equation}
  Q_r(s)=\frac{1}{n}\,A_r(s)\,R_r(s)^{2/3}S_r^{1/2},
  \label{eq:hand-rating}
\end{equation}
where $S_r$ is the segment slope. Because HAND provides no discharge, the
dam-break peak $Q_p$ is attenuated to each segment midpoint $x$ with the
analytical diffusive-wave relation of \citet{PaivaLima2024},
\begin{equation}
  Q(x)=\frac{Q_p}{(1+\phi x)^{\beta/3}},\qquad \beta=\frac{5}{3},
  \label{eq:hand-attenuation}
\end{equation}
following its coupling to HAND-based dam-failure mapping by
\citet{BalachandranEtAl2026}. The attenuation rate $\phi$ follows from the
volume, rise time, and duration of the hydrograph, the channel and flooded
widths, the dam height, and the channel slope (Supplementary Section S2). The
local rating curve then converts the segment peak discharge to stage. The
implementation uses the common D8 flow routing, main reach, and 30~m terrain,
with one uniform roughness, $n=0.035$~s~m$^{-1/3}$, and no case-specific
calibration. The method produces maximum depth and extent, but does not
represent momentum exchange, backwater effects, or transverse flow.
Supplementary Section S2 gives the attenuation parameters and explains how this
version differs from the original GeoFlood and HAND-FIM workflows.

\paragraph{One-dimensional hydraulic model.}
The one-dimensional baseline was HydroHP \citep{GomesJuniorEtAl2023}, an
open MATLAB solver of the unsteady Saint-Venant equations, extended here to
non-prismatic reaches whose cross-sections vary along the channel. Along
chainage $x$, with no lateral inflow, it solves
\begin{align}
  \frac{\partial A}{\partial t}+\frac{\partial Q}{\partial x} &= 0, \\
  \frac{\partial Q}{\partial t}
  +\frac{\partial}{\partial x}\left(\frac{Q^2}{A}\right)
  +gA\frac{\partial \eta}{\partial x}
  &=-gA S_f,
  \qquad
  S_f=\frac{n^2Q|Q|}{A^2R^{4/3}},
  \label{eq:hydrohp-sv}
\end{align}
where $A$ is wetted area, $Q$ is discharge, $\eta$ is water-surface
elevation, $R$ is hydraulic radius, and $S_f$ is friction slope. It uses a
finite-volume scheme with HLL fluxes \citep{HartenEtAl1983} and hydrostatic
reconstruction \citep{AudusseEtAl2004}, which keeps depths non-negative on dry
beds. We derived 21 reach-normal cross-sections per dam from the common DEM
along the archived main channel. They are located at the 21 equally spaced
stations of the LNEC/ANA procedure, so that the two cross-section-based methods
describe the valley geometry at the same locations. Each section extends across
the water connected to the channel at a target stage and ends at the first dry
DEM cell beyond it. The target stage is 1~m above the larger of the critical
and normal stages of the peak inflow, or lower where that water would reach the
DEM edge. The normal stage makes each section wide enough to contain the flow
depth of the peak, and the 1~m freeboard provides a margin for the unsteady
flood wave. The reach starts dry, because a base flow would add volume that is
absent from the benchmark. The upstream boundary receives the breach hydrograph
up to the same horizon as HydroPol2D, so that both models are forced with the
same inflow volume. The inflow and outflow boundary conditions follow the local flow
regime, and the outlet rating uses the constant energy slope of the LNEC/ANA
procedure. Roughness is a uniform Manning coefficient, $n=0.035$~s~m$^{-1/3}$,
equal to the channel value of the HydroPol2D setup. Because HAND and HydroHP
route the flood along the channel, this channel value is the consistent single
choice, and no observed flood was available to calibrate it.

To project the results onto the 30~m grid, the maximum depth along the reach is
added to the DEM channel-bed elevation at the nearest channel position, and
only cells connected to the inlet are kept. HydroHP also gives velocity, as a
time series of the mean velocity at each cross-section, and its maximum is
assigned to every wet cell of that section. Supplementary Section S3 gives the
equations, boundary rules, and mapping. A dam has no HydroHP map when its
sections fail a geometry check or the computed water level rises above the top
of a section (Supplementary Section S3), which places the dam outside the range
of the model. For the dams whose flow extended beyond the cross-section limits,
a post hoc run raised the target stage in steps from 1~m to at most 5~m. This
run is reported only as a sensitivity test (Supplementary Section S6).

\subsection{Compared hydraulic quantities}

All methods were compared on the maximum fields of the flood. The maximum depth
of a cell is the largest depth it reaches during the simulation, and its
maximum velocity is the largest magnitude of its depth-averaged velocity. Its
maximum hazard is the largest product of depth and velocity at one time, which
is smaller than the product of the two maxima when they occur at different
times. HydroPol2D updates the maximum depth at every time step and takes the
maximum velocity and hazard from its maps saved every 5~min, which reached a
median of 99.5\% of the velocity maximum recorded at every time step on the
test dams (Supplementary Section S4). A cell counts as flooded at a threshold of 0.05,
0.30, or 1.00~m when its maximum depth reaches that threshold, so wet cells are
the cells flooded at the lowest threshold. The 0.30~m threshold is the deepest
still water that is generally safe for people, vehicles, and buildings
\citep{AIDR2017}. The 1.00~m threshold marks deep water, close to the 1.2~m
depth above which the same guideline treats the flood as unsafe for vehicles
and for all people.

Every map was projected to the HydroPol2D grid, without interpolation where two
rasters were already aligned, and clipped to the same valid domain, outside
which cells remained NoData. Inside it, cells without predicted water were
assigned zero depth. HydroPol2D writes no value where the maximum depth is
below 0.01~m, and these cells were also treated as dry in the benchmark maps,
so false-positive wet cells anywhere in the domain count against a method. For
DamBreakNet, a cell was wet at 0.05~m when its mean wet probability was at
least 0.5, the rule used for checkpoint selection, whereas at the deeper
thresholds DamBreakNet used predicted depth. Population exposure used predicted
depth at every threshold for every method. Each method was scored only on the
quantities it produces, so depth and extent include every method, and velocity
and hazard only DamBreakNet and HydroHP.

\subsection{Population-exposure calculation}

Population counts came from the WorldPop 2025 constrained population-count
raster for Brazil, at about 100~m resolution, release R2025A v1
\citep{WorldPopBrazil2025}. Because this raster gives people per cell rather
than density, each 30~m cell received the count of the source cell that
contains it, multiplied by the ratio of their geodesic areas. This area
weighting distributes each source count over the 30~m cells it contains,
instead of copying it whole into each of them, and it gives a population $P_c$
for each model cell $c$.

The population exposure $E$ of a map at a depth threshold is the sum of $P_c$
over its flooded cells, computed from the same maps that were scored for extent
and depth. The exposure error of a method is its exposure minus that of
HydroPol2D, $E-E_{\mathrm{ref}}$, and its absolute relative error is
$|E-E_{\mathrm{ref}}|/E_{\mathrm{ref}}$. The relative error was undefined when
the HydroPol2D exposure was zero, and for those dams we report the predicted
exposure and the absolute error. Because WorldPop is a modelled population
layer, these errors measure how differences between flood maps change the
exposed population on a common layer, not errors against the people exposed in
an observed flood.

A method can match the exposed population while placing the flood over
different populated cells, so we also computed the people CSI at 0.05~m, the
CSI of Eq.~\eqref{eq:extent-metrics} with each cell weighted by its population
count. The people CSI thus compares the people
flooded in both maps with the people flooded in only one. Like the exposure, it
used predicted depth for every method, and it was left undefined when neither
map flooded anyone.

Both the map CSI and the people CSI were computed on the training, validation,
test and external dams, to compare the dams DamBreakNet was trained on with
dams excluded from training. For this purpose, LNEC/ANA, HAND, and HydroHP were
run on every dam with the code, cross-section rule, and settings used on the
test dams, and DamBreakNet mapped every dam with its three trained models.
HydroHP mapped 324 training, 31 validation, and 224 external dams. On the
others, its sections failed the geometry check (25, 3, and 6 dams), the
section rule could not build sections that carry the peak (6, 0, and 1), or
the flood rose above the sections (27, 0, and 1).

\subsection{Evaluation and statistical analysis}

At each threshold, three kinds of cells were counted. Hits ($N_H$, true
positives) were cells flooded in both maps, and misses ($N_M$, false negatives)
were flooded only in the benchmark map. False alarms ($N_F$, false positives)
were flooded only in the map of the method. The extent scores were
\begin{align}
  \mathrm{CSI} &= \frac{N_H}{N_H+N_M+N_F}, &
  \mathrm{POD} &= \frac{N_H}{N_H+N_M}, \\
  \mathrm{FAR} &= \frac{N_F}{N_H+N_F}, &
  B &= \frac{N_H+N_F}{N_H+N_M}.
  \label{eq:extent-metrics}
\end{align}
The CSI is the fraction of cells flooded in either map that are flooded in
both. The POD is the fraction of the reference flood extent that a method also
predicts, and the FAR is the fraction of a method's flooded area that is dry in
the reference. The wet-area ratio $B$ is the ratio of a method's flooded area
to that of the reference, so values above one indicate an overpredicted flood
extent. Errors in the continuous fields were measured as the mean absolute
error over cells with HydroPol2D depth of at least 0.05~m, so false-positive
wet cells are counted by the extent scores, not by these errors.

If both maps were dry, the extent scores were undefined and the case entered a
separate both-dry count. If HydroPol2D was dry and the comparison map was wet,
the predicted and false-alarm areas were reported, while the CSI and the
wet-area ratio remained undefined. Failed runs and undefined quantities
remained missing and were never replaced by zero.

The dam was the independent statistical unit, and for each metric and dam set
we report the mean, median, 10th, 25th, 75th, and 90th percentiles and the
number of dams. Training and test results are kept separate, and validation
results are given as supporting information. Each comparison of DamBreakNet
with a baseline used every dam that both methods mapped, so the number of dams
differs between baselines. As a secondary comparison, all four methods were
also compared on the 25 test dams that every method mapped.

For each metric and baseline, the per-dam difference, DamBreakNet minus
baseline, was computed on every dam that both methods mapped, and the median of
these differences was reported. Because both methods map the same valleys and
floods, this matched comparison removes the large variability between dams.
The differences were skewed and included a few very large values, such as the
LNEC/ANA depth errors of 1,820 and 23~m, and with 27 to 34 dams a normal
distribution could not be assumed. They were therefore tested with the
two-sided Wilcoxon signed-rank test, which uses the ranks of the differences,
so it requires no normality assumption and is not dominated by a few extreme
values. The $p$-values were adjusted with the Holm method, because each
DamBreakNet result is tested against three baselines, and 95\% bootstrap
confidence intervals were computed for the medians. Test dams in the same
level-8 basin share terrain and land cover, so their errors may be correlated.
To account for this dependence, the tests were repeated in two ways, once with
an effective number of independent dams, which decreases as the differences
cluster more strongly by basin, and once with the basin as the unit.
Supplementary Section S12 gives the details of all these tests.

Three map-quality flags, with the same thresholds for every method, mark maps
that overpredict the flood extent, underpredict it, or are fragmented into
separate wet patches. The fragmentation flag rests on two connectivity measures
of each map, the number of separate wet patches and the share of the wet area
in patches connected to the dam inlet. Both measures count every cell that
holds water, including depths below 0.05~m, because a thin water layer still
connects two patches. They need no benchmark map, so the fragmentation flag can
warn a user about a fragmented map of a new dam, and Supplementary Section~S9
also counts the patches on the 0.05~m extent. The dams were also grouped by the
release time of the reservoir and by the planform of the HydroPol2D flood,
never by the error of a method. By planform, a flood was confined to the reach
just downstream of the dam, followed a single corridor, branched, or spread
over a broad floodplain. Supplementary Section S9 gives the rules for the flags
and the groups.

\subsection{Computational-time measurement}

Each method was timed end to end, from prepared inputs through its own
preprocessing, execution, and postprocessing to the written maps, excluding
data acquisition, manual setup, and queue waiting. The processors, GPU, and
memory of every run were recorded. LNEC/ANA, HAND, HydroHP, and DamBreakNet ran
on the same processor type, an AMD EPYC 8224P, and DamBreakNet was also timed on
a GPU (Table~\ref{tab:runtime}). The HydroPol2D time is the wall-clock time of
the 48~h simulation recorded by the model on two cores of an AMD EPYC 7543
processor. It excludes the post-processing that writes tables, figures, and
animations after the run, so it measures the computation of the maps.
Supplementary Section S4 gives the timing details.

For dam $i$ and rapid method $m$, the speedup was
\begin{equation}
  R_{m,i}=\frac{t_{\mathrm{HP2D},i}}{t_{m,i}}.
  \label{eq:speedup}
\end{equation}
The speedup was summarized by the median, 10th, and 90th percentiles of
$R_{m,i}$ on a logarithmic scale. Where it could be separated, the time of the
solver or the network alone is also reported. DamBreakNet training time is
reported separately and is not part of the speedup, because the model is
trained once and then reused for every new dam.

\section{Results}
\label{sec:results}


\subsection{Only DamBreakNet mapped every test dam}

The basin-based assignment of the 450 primary dams gave 382 training dams from
208 basins, 34 validation dams from 5 basins, and 34 test dams from 9 basins,
so every validation and test dam is from a withheld basin. Reservoir volume was
at least 1~hm$^3$ for 301 of these dams and between 0.5 and 1~hm$^3$ for the
other 149, and every dam has complete benchmark maps of maximum depth,
velocity, and hazard. All four rapid methods were run on the 34 test dams
(Fig.~\ref{fig:study-design}), and DamBreakNet was the only one to map all 34,
with each of its three seeds.

Each baseline failed on some test dams, for causes tied to its own geometric
and hydraulic procedures. LNEC/ANA mapped 31 dams, because on two dams its
mapped depth was not connected to the inlet and on a third its cross-sections
intersected at every rotation. HAND mapped 32 dams, failing on two dams whose
peak inflow exceeded the segment rating curve. HydroHP mapped 27 dams. Four
dams failed its section geometry check, and on one the water connected to the
channel reached the domain edge before the sections could carry the peak. On
two, the flood rose above the cross-sections, which places these dams outside
the range of our automatic cross-section rule. With raised sections, both of
these two dams completed, a sensitivity test reported apart from the main
comparison (Supplementary Section S6).

Three further tests, each changing one input or rule of a baseline, did not
change the comparison (Supplementary Section S10). Relaxing the rule that
stopped each failed baseline run gave five more maps, four of which
overpredicted the flood extent. Giving LNEC/ANA the peak of the applied
hydrograph, instead of the peak from its own formula, lowered its median
critical success index (CSI) from 0.36 to 0.33. Placing the LNEC/ANA
cross-sections about every 300~m instead of at 21 stations raised its CSI where
the sections could be built, but they crossed each other on more than half of
the test dams. The comparisons that follow therefore score each baseline on the
test dams it could map, and their outcome holds under all three baseline tests.

\subsection{DamBreakNet loses accuracy on withheld basins at the flood margin}

\begin{figure}[!htbp]
  \centering
  \includegraphics[width=\textwidth]{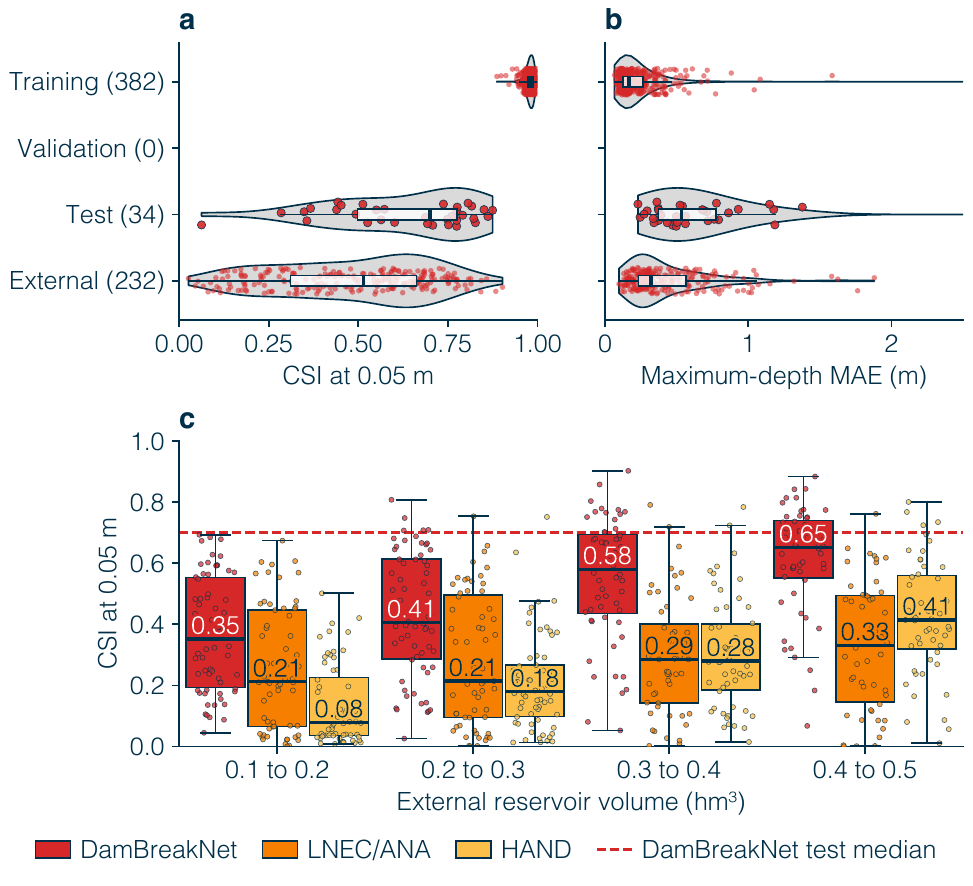}
  \caption{DamBreakNet accuracy on training, validation, test, and external dams. (a) CSI
  at 0.05~m. (b) Maximum-depth error. Each point is one dam (mean of the
  three DamBreakNet models). Violins show the spread of the dams. The box
  inside each violin spans the middle half of the dams, with a bar at the
  median and whiskers to 1.5 times the box length. (c) CSI at 0.05~m of the
  external dams by reservoir volume for DamBreakNet, LNEC/ANA, and HAND, with
  one point per dam and boxes drawn the same way. Numbers give the median of
  each box. The dashed line is the DamBreakNet test median.}
  \label{fig:neural-generalization}
\end{figure}

DamBreakNet reproduced the benchmark closely on its 382 training dams but lost
accuracy on dams from withheld basins (Table~\ref{tab:neural-splits},
Fig.~\ref{fig:neural-generalization}). On the training dams, its median CSI at
0.05~m was 0.98 (a DamBreakNet cell is wet at 0.05~m when its mean wet
probability is at least 0.5) and its median maximum-depth error was 0.17~m.
The median CSI at 0.05~m fell to 0.74 on the validation dams and 0.70 on the
test dams, and the median depth error rose to 0.45~m and 0.53~m. Velocity and
hazard errors rose in the same way, and the three seeds agreed closely, with a
median standard deviation of 0.016 in the test CSI of a dam across seeds and a
maximum of 0.14. On the 28 test dams whose domains do not overlap the domain of
a training dam, the median CSI was 0.65 and the median depth error 0.55~m.

The lost accuracy lay at the margin of the flood, in both missed and
false-positive wet cells. On the test dams, DamBreakNet detected a median of
88\% of the benchmark wet cells at 0.05~m, a probability of detection (POD) of
0.88, and 0.87 on the validation dams. A median of 18\% of its own wet cells
were dry in the benchmark, a false alarm ratio (FAR) of 0.18 against 0.02 on
the training dams. Its wet area was a median of 5\% larger than that of the
benchmark (wet-area ratio 1.05). On dams from withheld basins, DamBreakNet
therefore detected most of the benchmark flood and placed slightly more water
beyond the benchmark flood extent than it missed inside it.

\begin{table}[!htbp]
  \caption{DamBreakNet accuracy by dam set. Values are medians across dams of
  the three-seed mean.}
  \label{tab:neural-splits}
  \centering
  \small
  \begin{tabular}{@{}lccc@{}}
    \toprule
    Metric & Training ($n=382$) & Validation ($n=34$) & Test ($n=34$) \\
    \midrule
    CSI, 0.05 m & 0.98 & 0.74 & 0.70 \\
    CSI, 0.30 m & 0.93 & 0.70 & 0.64 \\
    CSI, 1.00 m & 0.87 & 0.62 & 0.57 \\
    Probability of detection, 0.05 m & 0.998 & 0.87 & 0.88 \\
    False alarm ratio, 0.05 m & 0.02 & 0.13 & 0.18 \\
    Wet-area ratio, 0.05 m & 1.02 & 0.99 & 1.05 \\
    Maximum-depth MAE (m) & 0.17 & 0.45 & 0.53 \\
    Maximum-velocity MAE (m\,s$^{-1}$) & 0.14 & 0.23 & 0.26 \\
    Maximum-hazard MAE (m$^2$\,s$^{-1}$) & 0.16 & 0.30 & 0.47 \\
    \bottomrule
  \end{tabular}
\end{table}

\subsection{DamBreakNet reproduces the benchmark more closely than each baseline}

\begin{figure}[!htbp]
  \centering
  \includegraphics[width=\textwidth]{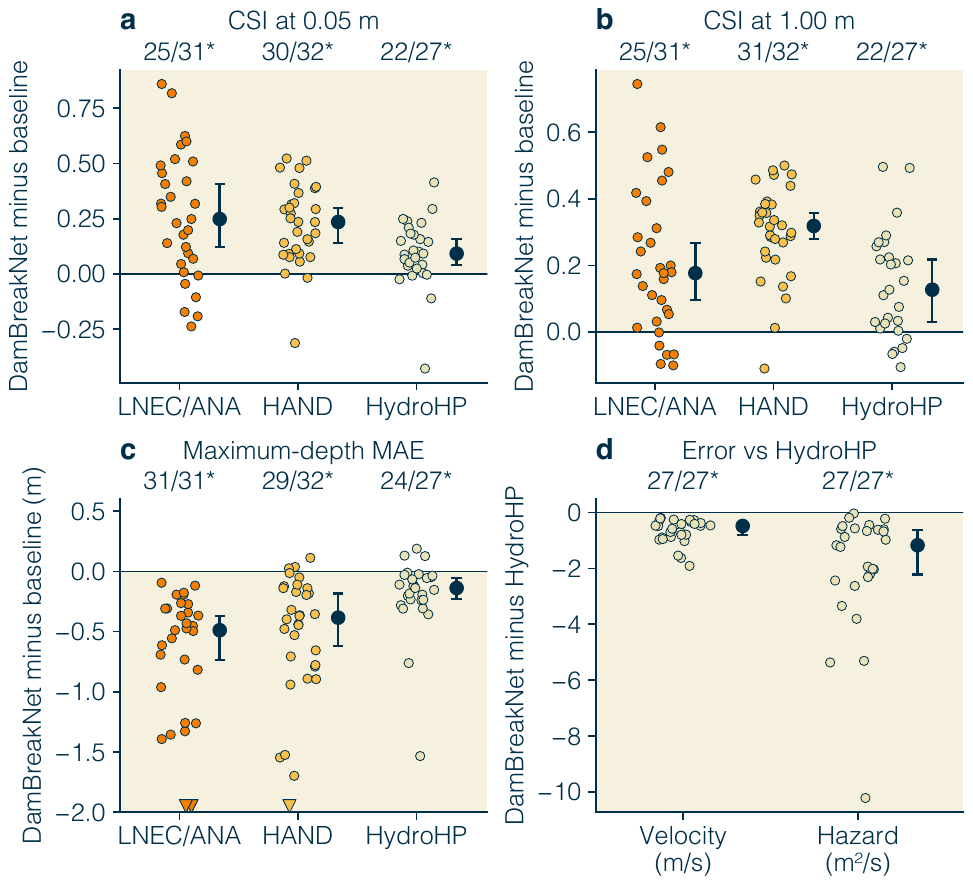}
  \caption{Differences between DamBreakNet and each baseline on the same test
  dams. Each point is one dam, and shading marks where DamBreakNet is better.
  Dark points and bars are the median difference and its 95\% bootstrap
  interval. Numbers above each group count the dams
  where DamBreakNet was better, and an asterisk marks $p<0.05$ (Holm
  corrected, except for velocity and hazard, which only HydroHP gives).
  (a, b) CSI at 0.05 and 1.00~m. (c) Maximum-depth error. Triangles mark
  the values below the axis, $-1{,}819$, $-23$, and $-4$~m for LNEC/ANA and
  $-3$~m for HAND. (d) Velocity and hazard error against HydroHP.}
  \label{fig:paired-accuracy}
\end{figure}

Despite this loss of accuracy, DamBreakNet came closest to the HydroPol2D
benchmark on the test dams that it and each baseline could map
(Table~\ref{tab:heldout-paired}, Fig.~\ref{fig:paired-accuracy}). Its flood
extent agreed with the benchmark better than that of every baseline at all
three depth thresholds. At 0.05~m, its CSI exceeded that of LNEC/ANA by a
median of 0.25, that of HAND by 0.24, and that of HydroHP by 0.09. Its CSI was
higher on 25 of 31 dams against LNEC/ANA, 30 of 32 against HAND, and 22 of 27
against HydroHP (81, 94, and 81\%). The difference was largest at 1.00~m,
where the DamBreakNet CSI exceeded that of LNEC/ANA by 0.18, that of HAND by
0.32, and that of HydroHP by 0.13.

The rapid methods also differed in the type and size of their extent errors.
HAND and HydroHP overpredicted the flood extent, with a median wet area at
0.05~m that was 71\% and 39\% larger than that of the benchmark, against 5\%
for DamBreakNet. A median of 55\% of the HAND wet area and 36\% of the HydroHP
wet area was dry in the benchmark (the FAR), against 17 to 19\% for DamBreakNet
on the dams shared with each baseline. LNEC/ANA, in contrast, underpredicted
the flood extent, with a wet-area ratio of 0.75, and detected only 51\% of the
benchmark wet cells, against 88\% for DamBreakNet on the same dams. HydroHP
detected the most, 93\%, but it also produced about twice the share of
false-positive wet cells.

\begin{figure}[!htbp]
  \centering
  \includegraphics[width=\textwidth]{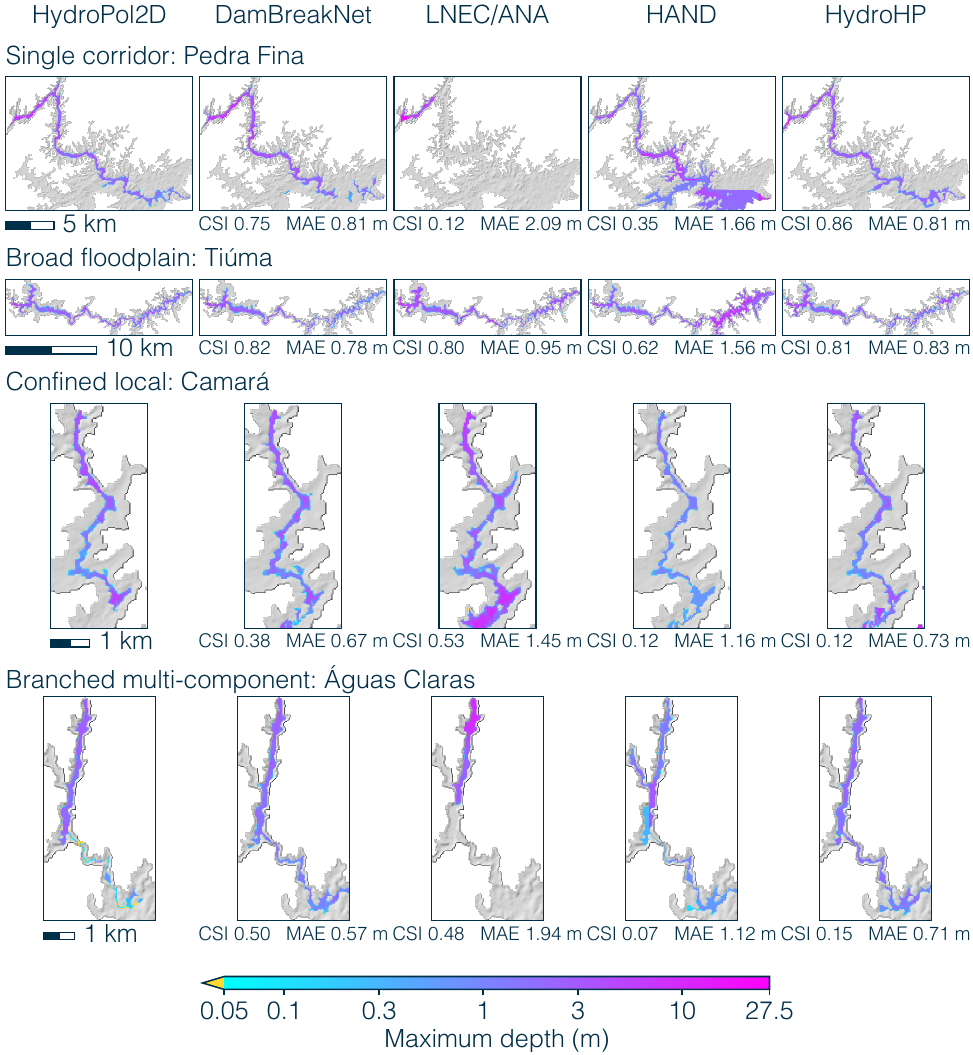}
  \caption{Maximum depth on one test dam from each HydroPol2D response class. In
  each class, the row shows the dam, among those that every method mapped, whose
  DamBreakNet CSI at 0.05~m (three-seed mean) is closest to the median of the
  class. The branched class has two test dams, and every method mapped one of
  them.
  Under each map are its CSI at 0.05~m and its maximum-depth MAE. The DamBreakNet
  column shows seed 11 and its scores. All rows share one log colour scale, and
  yellow marks wet cells shallower than 0.05~m. Each row is cropped to the
  HydroPol2D wet area plus 450~m and has its own scale bar. Water that a method
  places outside this view is not shown. Supplementary Section S8 shows the full
  domains.}
  \label{fig:spatial-examples}
\end{figure}

DamBreakNet also gave the most accurate maximum depth, with a depth error lower
than that of LNEC/ANA by a median of 0.49~m, that of HAND by 0.38~m, and that
of HydroHP by 0.14~m. Its depth error was lower on 31 of 31 dams against
LNEC/ANA, 29 of 32 against HAND, and 24 of 27 against HydroHP.
Fig.~\ref{fig:spatial-examples} shows the maps of one test dam from each
HydroPol2D response class, and Supplementary
Section S8 shows the inputs and the five maps for each of the 34 test dams.

Two of the LNEC/ANA depth maps had extreme errors, because on Açude Grande and
Boqueirão the peak discharge from the LNEC/ANA formula exceeded the conveyance
capacity of the sampled cross-sections. The procedure then extrapolates its
rating curve far beyond its range, which produced depth errors of 1,820 and
23~m. The released program has no check for this condition, so these two maps
mark dams where the method cannot be applied as it stands. Given the
peak of the applied hydrograph instead, its depth error on Açude Grande fell to
1.1~m (Supplementary Section S10). Both maps were kept so that every method is
scored on the same dams, and because the signed-rank tests compare ranks, these
two values do not drive the result.

For maximum velocity and hazard, DamBreakNet was more accurate than HydroHP,
the only baseline that computes velocity fields. Its median velocity error was
0.25~m\,s$^{-1}$ against 0.77~m\,s$^{-1}$ for HydroHP, and its hazard error was
0.36 against 1.50~m$^2$\,s$^{-1}$, both lower on all 27 dams. DamBreakNet
predicts a value for each cell, whereas HydroHP gives a time series of the mean
velocity at each cross-section, of which the maximum is scored.

Most of the HydroHP velocity error came from an overestimated section velocity
rather than from this one-dimensional representation. On cells that both
HydroHP and HydroPol2D flooded, the HydroHP velocity was higher by a median of
0.77~m\,s$^{-1}$. Part of this error is inherent to the HydroHP map, which
assigns the maximum section velocity to every wet cell of that section and so
cannot represent the lateral variation of velocity across the section. Even the
best single value per section, the mean of the HydroPol2D cell maxima, would
miss the cells by a median of 0.18~m\,s$^{-1}$, about a fifth of the
0.87~m\,s$^{-1}$ by which the HydroHP value missed them. The rest came from a
higher section velocity, since the HydroHP velocity exceeded the HydroPol2D
section mean by a median of 0.73~m\,s$^{-1}$ and was higher on 389 of 401
sections and on all 27 dams (Supplementary Section S13).

\begin{figure}[!htbp]
  \centering
  \includegraphics[width=\textwidth]{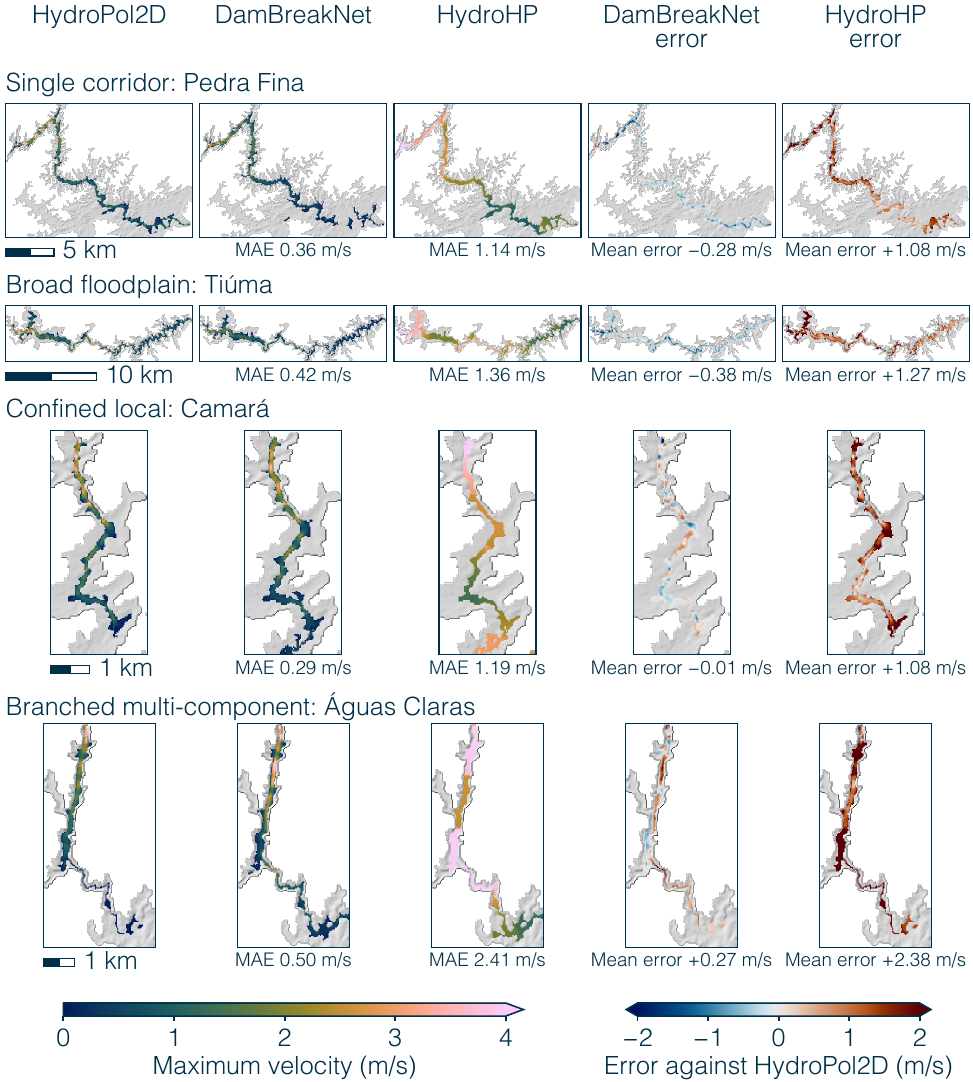}
  \caption{Maximum velocity on the four dams of Fig.~\ref{fig:spatial-examples},
  with the same crops. LNEC/ANA and HAND give no velocity. Each velocity map is
  drawn where that method is at least 0.05~m deep, and the DamBreakNet column
  shows seed 11. The error maps show the method minus HydroPol2D on the cells
  that HydroPol2D floods above 0.05~m, where a dry prediction counts as
  0~m\,s$^{-1}$. These are the cells used for the scores. Under each map are its
  maximum-velocity MAE and its mean error.}
  \label{fig:velocity-examples}
\end{figure}

The velocity error maps of the four example dams, one from each response class,
show that the two methods err in different ways (Fig.~\ref{fig:velocity-examples}).
HydroHP overestimated velocity on 85 to 97\% of the benchmark wet cells of each
dam, most of all on the low-velocity floodplain. DamBreakNet, by contrast,
overestimated velocity in some areas and underestimated it in others. Where the
benchmark velocity exceeded 2~m\,s$^{-1}$, it underestimated velocity on three
of the four dams, by a mean of 0.25 to 0.97~m\,s$^{-1}$, and overestimated it on
Águas Claras, by 0.38~m\,s$^{-1}$.

The CSI and depth-error advantages of DamBreakNet also remained significant
when dams of the same basin were treated as related. Dams of one basin can
share terrain and land cover, so their results may not be fully independent,
and the 34 test dams come from 9 basins. Within a basin, dams differed in
reservoir volume and median slope but shared most of their steepest terrain
and land cover (Supplementary Section S12). The depth-error advantage remained
significant against all three baselines ($p_{\mathrm{Holm}}\leq0.001$), and so
did the CSI advantage at 0.05~m, against LNEC/ANA and HAND ($p_{\mathrm{Holm}}$
0.006) and against HydroHP (0.042). The CSI differences against HAND and
HydroHP depended on the basin, so the 32 HAND dams count as about 15
independent dams and the 27 HydroHP dams as about 10. A test with the basin as
the unit also favoured DamBreakNet in CSI and depth against every baseline
($p_{\mathrm{Holm}}\leq0.043$). HydroHP detected more of the benchmark wet
cells than DamBreakNet, a difference that was significant dam by dam
($p_{\mathrm{Holm}}$ 0.015) but not when dams of the same basin were treated as
related (0.25). On the dams each method could map, DamBreakNet therefore had
the highest CSI and the lowest depth, velocity, and hazard errors of the rapid
methods, and its extent and depth advantages held against every baseline under
basin clustering.

\begin{table}[!htbp]
  \caption{DamBreakNet against each baseline on the same test dams.
  DamBreakNet values are the mean of its three trained models (seeds) on each
  dam. The difference is the median of DamBreakNet minus
  baseline, with a 95\% bootstrap interval. $p$ values are Wilcoxon
  signed-rank tests with Holm correction across the three baselines. The last
  column counts dams where DamBreakNet was better.
  $^{a}$Only HydroHP among the baselines gives velocity and hazard, so these
  $p$ values are not adjusted.}
  \label{tab:heldout-paired}
  \centering
  \footnotesize
  \setlength{\tabcolsep}{4pt}
  \resizebox{\textwidth}{!}{%
  \begin{tabular}{@{}lcccccc@{}}
    \toprule
    Metric & $n$ & DamBreakNet & Baseline & Difference [95\% CI] & $p$ & DamBreakNet better \\
    \midrule
    \multicolumn{7}{l}{\textit{DamBreakNet versus LNEC/ANA}} \\
    CSI, 0.05 m & 31 & 0.74 & 0.36 & $+0.25$ [$+0.12$, $+0.41$] & $1.8\times10^{-4}$ & 25/31 \\
    CSI, 0.30 m & 31 & 0.68 & 0.37 & $+0.18$ [$+0.12$, $+0.35$] & $2.7\times10^{-4}$ & 24/31 \\
    CSI, 1.00 m & 31 & 0.59 & 0.32 & $+0.18$ [$+0.10$, $+0.27$] & $1.0\times10^{-4}$ & 25/31 \\
    FAR, 0.05 m & 31 & 0.17 & 0.15 & $-0.01$ [$-0.05$, $+0.10$] & 0.570 & 16/31 \\
    Depth MAE (m) & 31 & 0.52 & 1.06 & $-0.49$ [$-0.73$, $-0.37$] & $3.5\times10^{-6}$ & 31/31 \\
    Exposure $|$rel.\ error$|$, 0.05 m & 30 & 0.20 & 0.70 & $-0.39$ [$-0.66$, $-0.26$] & 0.010 & 22/30 \\
    Exposure $|$rel.\ error$|$, 1.00 m & 30 & 0.22 & 0.95 & $-0.48$ [$-0.73$, $-0.10$] & 0.014 & 23/30 \\
    \multicolumn{7}{l}{\textit{DamBreakNet versus HAND}} \\
    CSI, 0.05 m & 32 & 0.70 & 0.40 & $+0.24$ [$+0.14$, $+0.30$] & $2.2\times10^{-5}$ & 30/32 \\
    CSI, 0.30 m & 32 & 0.64 & 0.34 & $+0.27$ [$+0.16$, $+0.32$] & $7.4\times10^{-6}$ & 30/32 \\
    CSI, 1.00 m & 32 & 0.57 & 0.23 & $+0.32$ [$+0.28$, $+0.36$] & $3.2\times10^{-6}$ & 31/32 \\
    FAR, 0.05 m & 32 & 0.18 & 0.55 & $-0.25$ [$-0.34$, $-0.15$] & $3.8\times10^{-6}$ & 31/32 \\
    Depth MAE (m) & 32 & 0.51 & 0.95 & $-0.38$ [$-0.62$, $-0.18$] & $4.5\times10^{-6}$ & 29/32 \\
    Exposure $|$rel.\ error$|$, 0.05 m & 31 & 0.22 & 0.44 & $-0.15$ [$-0.39$, $-0.00$] & 0.010 & 21/31 \\
    Exposure $|$rel.\ error$|$, 1.00 m & 31 & 0.23 & 0.71 & $-0.34$ [$-0.64$, $-0.17$] & 0.005 & 22/31 \\
    \multicolumn{7}{l}{\textit{DamBreakNet versus HydroHP}} \\
    CSI, 0.05 m & 27 & 0.74 & 0.59 & $+0.09$ [$+0.04$, $+0.16$] & $8.4\times10^{-4}$ & 22/27 \\
    CSI, 0.30 m & 27 & 0.68 & 0.55 & $+0.12$ [$+0.04$, $+0.19$] & $8.4\times10^{-4}$ & 21/27 \\
    CSI, 1.00 m & 27 & 0.59 & 0.43 & $+0.13$ [$+0.03$, $+0.22$] & $4.1\times10^{-4}$ & 22/27 \\
    FAR, 0.05 m & 27 & 0.17 & 0.36 & $-0.17$ [$-0.21$, $-0.09$] & $3.1\times10^{-5}$ & 25/27 \\
    Depth MAE (m) & 27 & 0.50 & 0.61 & $-0.14$ [$-0.23$, $-0.05$] & $3.1\times10^{-4}$ & 24/27 \\
    Velocity MAE (m\,s$^{-1}$)$^{a}$ & 27 & 0.25 & 0.77 & $-0.48$ [$-0.80$, $-0.41$] & $5.6\times10^{-6}$ & 27/27 \\
    Hazard MAE (m$^2$\,s$^{-1}$)$^{a}$ & 27 & 0.36 & 1.50 & $-1.17$ [$-2.22$, $-0.62$] & $5.6\times10^{-6}$ & 27/27 \\
    Exposure $|$rel.\ error$|$, 0.05 m & 26 & 0.20 & 0.24 & $-0.12$ [$-0.24$, $-0.07$] & 0.002 & 20/26 \\
    Exposure $|$rel.\ error$|$, 1.00 m & 26 & 0.26 & 0.40 & $-0.14$ [$-0.33$, $-0.08$] & 0.013 & 20/26 \\
    \bottomrule
  \end{tabular}}
\end{table}

\subsection{Runtime ranks the rapid methods differently from accuracy}

\begin{figure}[!htbp]
  \centering
  \includegraphics[width=\textwidth]{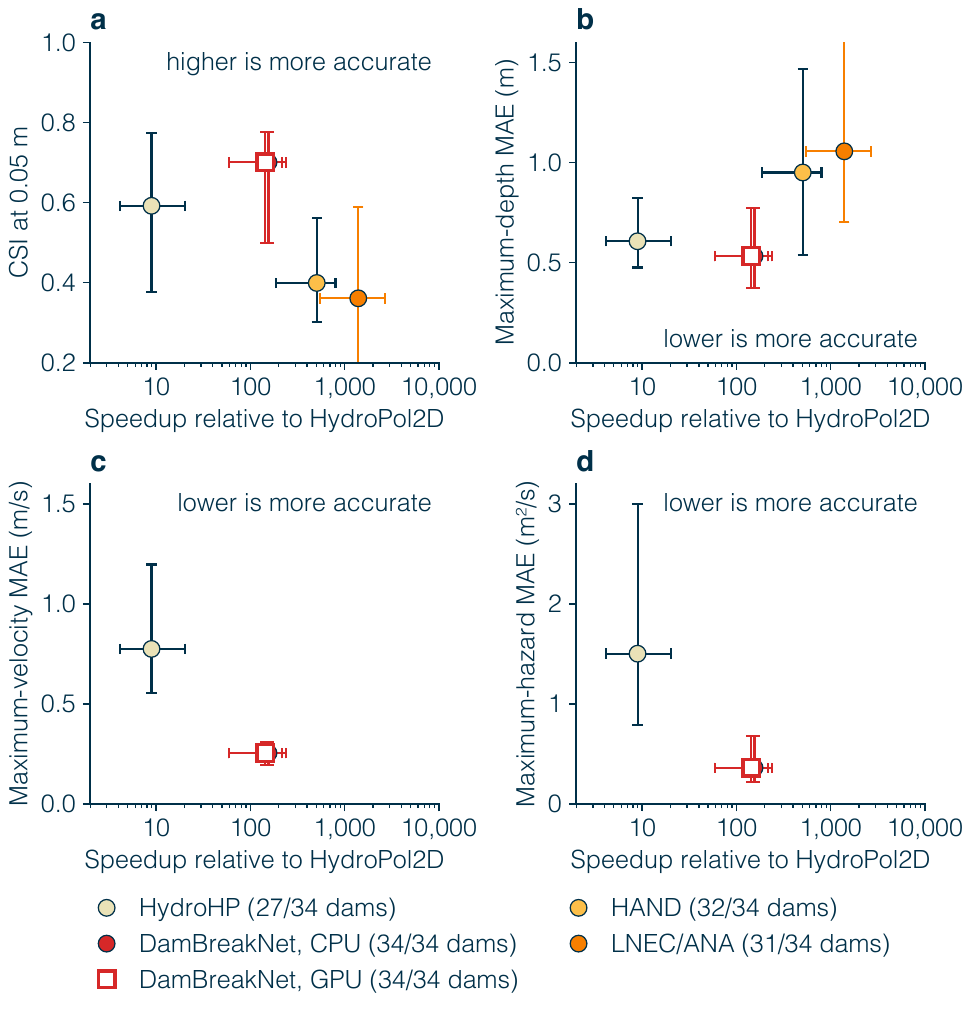}
  \caption{Accuracy against speed on the test dams. Points are medians. Vertical bars
  show the interquartile range of accuracy and horizontal bars the 10th to 90th
  percentile of speedup relative to HydroPol2D. The legend gives the number of
  dams each method could map. DamBreakNet times are for seed 11, on the CPU (filled
  circle) and the GPU (open square), which nearly coincide. (a) CSI at
  0.05~m. (b) Maximum-depth error. (c) Maximum-velocity error. (d)
  Maximum-hazard error. Only DamBreakNet and HydroHP give velocity and hazard,
  so panels c and d show these two methods on the 27 dams that HydroHP
  mapped.}
  \label{fig:accuracy-speed}
\end{figure}

The rapid methods ranked differently by runtime than by accuracy
(Table~\ref{tab:runtime}, Fig.~\ref{fig:accuracy-speed}). On the test dams,
HydroPol2D took a median of 25~min per dam, whereas on the same processor type
LNEC/ANA took 1.1~s, HAND 3.1~s, DamBreakNet 10.7~s, and HydroHP 122~s. DamBreakNet was
therefore about 140 times faster than HydroPol2D, and per dam its median
speedup was 156. The median speedups of LNEC/ANA, HAND, and HydroHP were about
1,400, 510, and 9. Loading the libraries took about 2.1~s of each DamBreakNet
run on the CPU, and inference alone took 7.2~s. On a GPU, inference took
5.3~s, but the slower processor of the GPU node lengthened the other steps, so
the whole run again took about 11~s. The three seeds differed in median runtime
by at most 0.2~s.

\begin{table}[!htbp]
  \caption{End-to-end runtime on the test dams and speedup relative to
  HydroPol2D. Values are medians [10th to 90th percentile] over the dams each
  method mapped. LNEC/ANA, HAND, HydroHP, and the DamBreakNet CPU runs used an
  AMD EPYC 8224P processor (five cores for LNEC/ANA and HAND, three for HydroHP
  and DamBreakNet), and the GPU runs an NVIDIA Tesla V100. HydroPol2D ran
  on two cores of an AMD EPYC 7543, and its time excludes post-processing.}
  \label{tab:runtime}
  \centering
  \small
  \begin{tabular}{@{}lccc@{}}
    \toprule
    Method & Dams & Runtime (s) & Speedup \\
    \midrule
    LNEC/ANA & 31 & 1.1 [1.0 to 1.5] & 1,397 [547 to 2,663] \\
    HAND & 32 & 3.1 [2.3 to 4.4] & 507 [186 to 801] \\
    DamBreakNet, CPU (seed 11) & 34 & 10.7 [8.1 to 16.9] & 156 [59 to 215] \\
    DamBreakNet, GPU (seed 11) & 34 & 10.8 [8.9 to 16.9] & 144 [59 to 237] \\
    HydroHP & 27 & 122 [98 to 172] & 9 [4 to 20] \\
    HydroPol2D & 34 & 1,512 [526 to 3,398] & 1 \\
    \bottomrule
  \end{tabular}
\end{table}

DamBreakNet was about 3.5 times slower than HAND and about 10 times slower than
LNEC/ANA, but about 11 times faster than HydroHP. Against HydroHP, the only
other method with velocity and hazard, it was both faster and more accurate,
with velocity errors about a third and hazard errors about a quarter of those
of HydroHP (Fig.~\ref{fig:accuracy-speed}c,d). The DamBreakNet runtime excludes
the one-time cost of training, which took about 31~h per seed on one GPU, or
94~h for the three seeds. Training also required the 382 training
simulations, 199~h of HydroPol2D run time. Of the four rapid methods,
DamBreakNet therefore ranked third in speed and first in accuracy, and it was
the fastest method that maps velocity and hazard.

\subsection{The rapid methods fail in different ways}

Each rapid method had its own failure mode (Supplementary Section S9).
LNEC/ANA produced no map on 3 test dams, HAND on 2, and HydroHP on 7, while
DamBreakNet produced one for every dam. Where they did produce maps, the
LNEC/ANA maps mostly missed wet cells, with 16 underpredicted maps, whereas the
HAND and HydroHP maps often overpredicted the flood extent, on 14 and 9 dams.
The DamBreakNet maps instead broke into disconnected wet patches on 22 of the
34 test dams, a failure that occurred on only 2 of the 382 training dams.
Counting every flag, the DamBreakNet maps were flagged on 23 test dams, which
left unflagged maps on 11 of the 34 test dams, against 13 for LNEC/ANA, 18 for
HAND, and 18 for HydroHP. The separate patches were partly real water, because
43\% of the cells outside the patches connected to the dam were wet in
HydroPol2D, and keeping only the connected patches changed the DamBreakNet
median CSI from 0.70 to 0.69.

The DamBreakNet wet area also followed the inflow, changing in the expected
direction on 91 of 102 maps (34 dams and three seeds) when the inflow was
halved and doubled. On 7 dams, however, it contracted as the inflow increased,
and on 15 dams the flood of a larger inflow did not fully contain that of a
smaller one (Supplementary Section S11). DamBreakNet, the only rapid method to
map every test dam, therefore failed mainly through fragmented maps rather
than through incomplete or overpredicted flood extents.

\subsection{DamBreakNet estimates population exposure more accurately than each baseline}

\begin{figure}[!htbp]
  \centering
  \includegraphics[width=\textwidth]{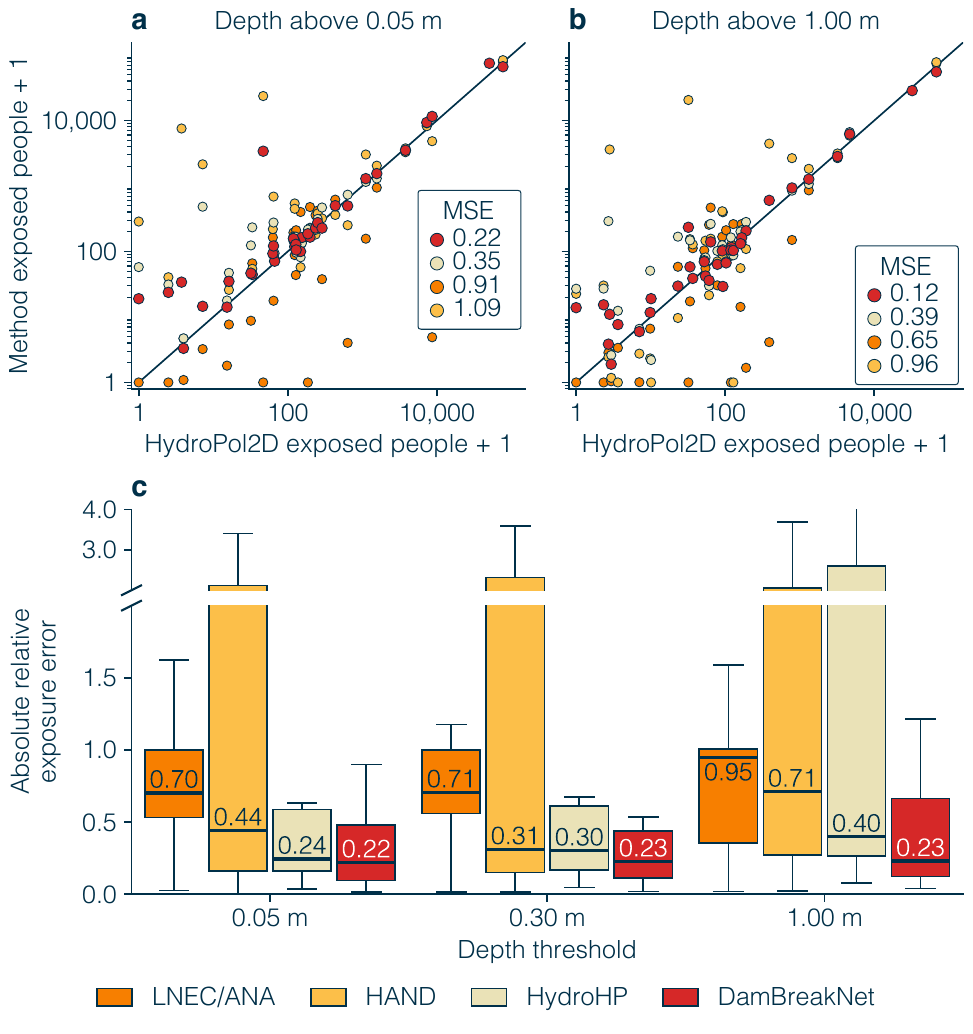}
  \caption{Population exposure on the test dams. (a, b) People in cells flooded above
  0.05 and 1.00~m by each method, against HydroPol2D. One is added so that
  zero can be shown on the log axes, and the line marks equality. The inset
  gives the mean squared error of $\log_{10}$(people + 1) of each method, with
  dots coloured as in the legend. It has no unit, and 0.22, the DamBreakNet value at 0.05~m, corresponds to a
  typical error of a factor of about 2.9 in the number of people. (c) Absolute
  relative exposure error by depth threshold. Numbers give the median of each box.
  The axis is broken at 2. DamBreakNet values are three-seed means.}
  \label{fig:exposure}
\end{figure}

The map errors carried into the exposed population, which DamBreakNet
estimated more accurately than every baseline
(Table~\ref{tab:heldout-paired}, Fig.~\ref{fig:exposure}). Exposure was small
for most test dams, with a median of 128 people in the cells that HydroPol2D
flooded above 0.05~m (range 0 to 77,124). On one dam the benchmark flood
reached nobody, so its relative error is undefined. At 0.05~m, the DamBreakNet
exposure differed from that of the benchmark by a median of 20 to 22\% on the
dams shared with each baseline, against medians of 70\% for LNEC/ANA, 44\% for
HAND, and 24\% for HydroHP. DamBreakNet was more accurate than each baseline at
all three depth thresholds ($p_{\mathrm{Holm}}\leq0.026$).

\begin{figure}[!htbp]
  \centering
  \includegraphics[width=\textwidth]{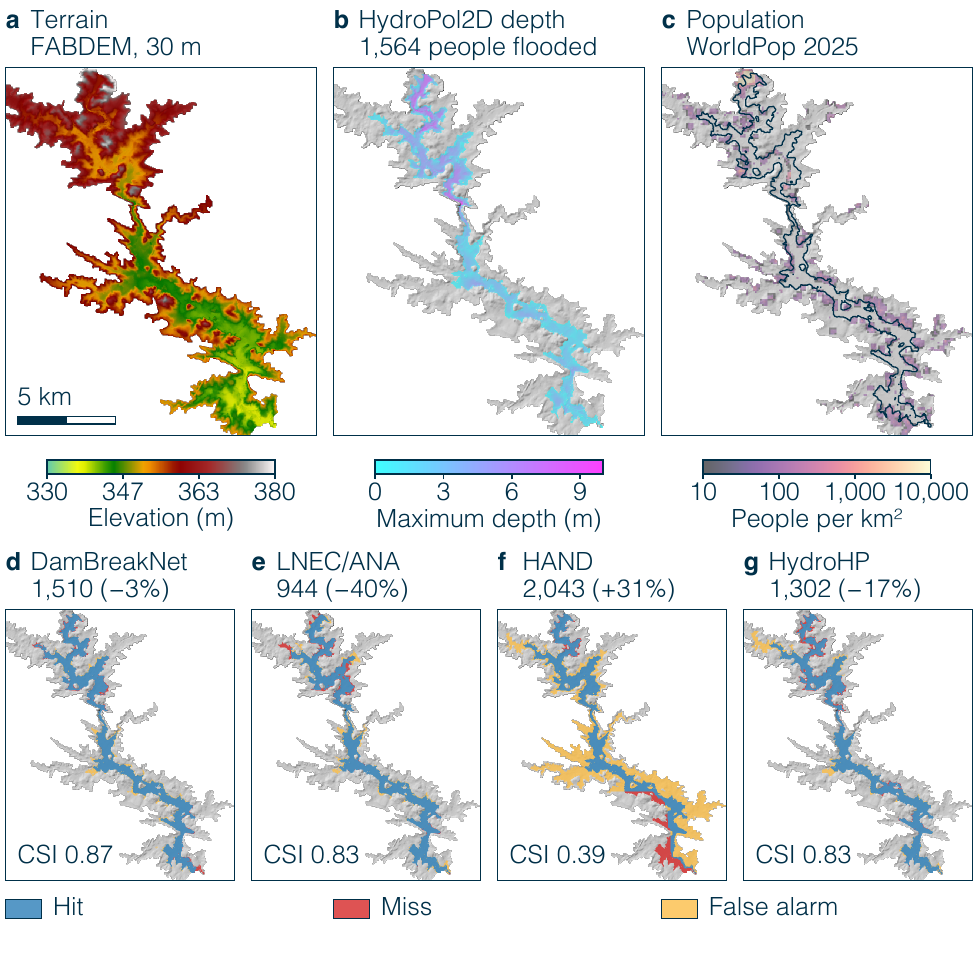}
  \caption{Flood maps and population of Nilo Coelho. Among the
  test dams with at least 1,000 people in the HydroPol2D flood, it is the one
  where the DamBreakNet exposure error was lowest relative to the best
  baseline. (a) Terrain in the HEC-RAS colour map, shaded by its
  hillshade.
  (b) HydroPol2D maximum depth on a linear scale, over the hillshade.
  (c) WorldPop 2025 population density over the hillshade, with the edge of the
  HydroPol2D flood in navy. (d to g) Cells flooded above 0.05~m by each method against
  HydroPol2D. Hits are flooded in both, misses only in HydroPol2D, and false
  alarms only in the method. The titles give the number of people in each
  flood and the difference from HydroPol2D, and the CSI is in the lower-left
  corner. The DamBreakNet map is seed 11.}
  \label{fig:population-example}
\end{figure}

Nilo Coelho shows how map errors become exposure errors
(Fig.~\ref{fig:population-example}). There, 1,564 people lived in the cells that
HydroPol2D flooded. DamBreakNet counted 1,510 of them, 3\% fewer, with a CSI of
0.87. LNEC/ANA left out part of the flooded valley and counted 40\% fewer
people, HydroHP counted 17\% fewer, and HAND spread water beyond the flood
across the floodplain and counted 31\% more. Over the 33 test dams with a
non-zero benchmark exposure, the median exposure error of DamBreakNet was 22\%.

On the 25 dams that all four methods mapped, DamBreakNet also ranked the dams
by exposure closest to the benchmark. The Spearman correlation between
predicted and benchmark exposure was 0.96 for DamBreakNet, 0.78 for HydroHP,
0.71 for LNEC/ANA, and 0.55 for HAND. Of the five dams with the largest
benchmark exposure, DamBreakNet and HydroHP placed all five in their own top
five, and LNEC/ANA and HAND three. Over all 34 dams, which only DamBreakNet
mapped, its correlation was 0.92 and it placed all five dams with the largest
exposure in its own top five.

\begin{figure}[!htbp]
  \centering
  \includegraphics[width=\textwidth]{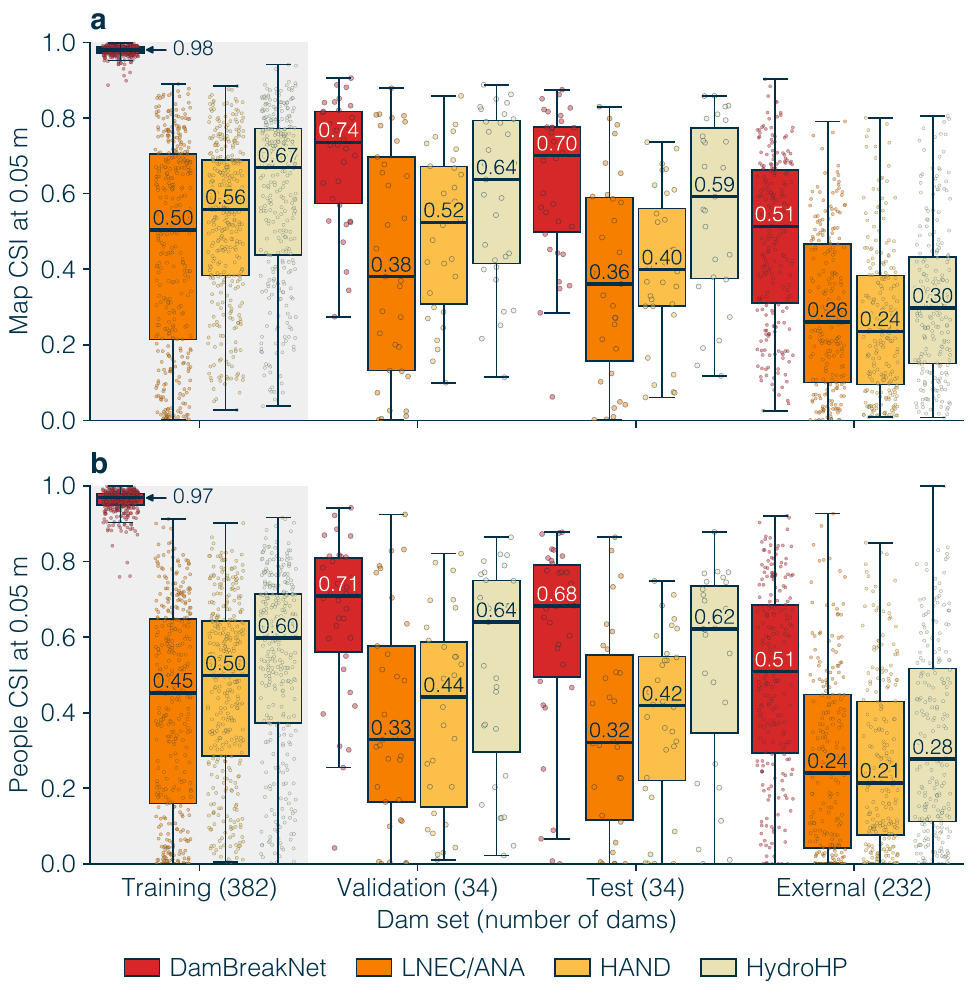}
  \caption{Map CSI (a) and people CSI (b) at 0.05~m of each method on the
  training, validation, test and external dams. The people CSI weights each cell
  by its population, so it compares people flooded in both maps with people
  flooded in only one. DamBreakNet values are the mean of its three trained
  models on each dam. Its map CSI counts a cell wet when its wet probability is
  at least 0.5, and its people CSI uses predicted depth, as the exposure does.
  The grey area marks the dams used for training. Boxes and points as
  in Fig.~\ref{fig:neural-generalization}c. Numbers give the median of each box. Dams where a method produced no map,
  or where neither map floods anyone, are left out.}
  \label{fig:people-csi}
\end{figure}

DamBreakNet also had the highest people CSI, which measures whether a method
floods the same people as the benchmark (Fig.~\ref{fig:people-csi}b). This
score separates a correct count from a correct location, because a close count
can still result from a flood placed on the wrong population. On the test
dams, the median people CSI was 0.68 for DamBreakNet, 0.32 for LNEC/ANA, 0.42
for HAND, and 0.62 for HydroHP. On the dams that both methods mapped,
DamBreakNet had the higher people CSI on 26 of 30 dams against LNEC/ANA, 29 of
32 against HAND, and 23 of 27 against HydroHP. It also led on most validation
dams, with 31 of 33 against LNEC/ANA, 30 of 30 against HAND, and 23 of 31
against HydroHP. On the external dams, it led on 171 of 219 against LNEC/ANA,
201 of 226 against HAND, and 184 of 223 against HydroHP. There its median was
0.51, against 0.24 for LNEC/ANA, 0.21 for HAND, and 0.28 for HydroHP.

The training dams were not easier to map, since the baselines had median
people CSIs there of 0.45 for LNEC/ANA, 0.50 for HAND, and 0.60 for HydroHP,
about as high as on the validation and test dams. The DamBreakNet value of
0.97 on these dams thus measures its fit to the data it was trained on rather
than its predictive skill. Over all maps, the people CSI followed the map CSI
closely (correlation 0.90; Fig.~\ref{fig:people-csi}a). DamBreakNet therefore
placed the exposed population more accurately than each baseline on most test,
validation, and external dams, and on the test dams its exposure error was
significantly lower than those of all three baselines.

\subsection{DamBreakNet keeps its lead on reservoirs below 0.5 hm\texorpdfstring{$^3$}{3}}

DamBreakNet mapped flood extent less accurately beyond its training range. The
232 external dams have reservoirs of 0.1 to 0.5~hm$^3$, smaller than that of
any training dam. Applied to them without retraining, DamBreakNet had a median
CSI at 0.05~m of 0.51, against 0.70 on the test dams
(Fig.~\ref{fig:neural-generalization}). Its median FAR rose to 0.42 and its
median wet-area ratio to 1.58, a stronger overprediction of the flood extent
than on the test dams. Its median depth error of 0.32~m was lower than the
0.53~m on the test dams, but these dams are lower and their floods shallower,
so their absolute depth errors are smaller. Their median height is 6.1~m
against 12.5~m, and their median peak depth 3.2~m against 6.4~m.

Extent accuracy depended strongly on reservoir volume, and the median CSI at
0.05~m rose with each 0.1~hm$^3$ band. It was 0.35 for 0.1 to 0.2~hm$^3$, 0.41
and 0.58 in the next two bands, and 0.65 for 0.4 to 0.5~hm$^3$, close to the
level of the test dams. Overprediction was flagged on 91 of 232 external dams,
and on 16 of the 27 dams with a low head or slow release. Floods confined to
the reach just downstream of the dam were also harder to map, with a median CSI
of 0.39 over 138 dams, against 0.68 for the 62 single corridors.

These smaller dams were harder for every rapid method, but DamBreakNet kept its
lead (Fig.~\ref{fig:neural-generalization}c). Relative to the test dams, its CSI
fell by about a quarter, and the CSI of LNEC/ANA by a similar share, whereas
the CSI of HAND fell by about 40\% and that of HydroHP by about half. Run on
the external dams with the same fixed settings (Supplementary Section S7),
LNEC/ANA produced maps for 222 dams and HAND for 227. On these dams,
DamBreakNet had a median CSI at 0.05~m of 0.51, against 0.26 for LNEC/ANA and
0.24 for HAND. Its CSI was higher on 173 of 222 dams against LNEC/ANA and 222
of 227 against HAND ($p_{\mathrm{Holm}}<10^{-16}$), and it was also higher at
0.30 and 1.00~m and in every volume band. Its median depth error was lower than
that of LNEC/ANA by 0.37~m and that of HAND by 0.09~m. HydroHP, run on these
dams for the people CSI, mapped 224 of them with a median CSI of 0.30, and
DamBreakNet was higher on 201 of them (Fig.~\ref{fig:people-csi}a).

Extent accuracy also depended on whether the basin of an external dam was used
in development, a grouping that does not control for volume or terrain. The
DamBreakNet median CSI at 0.05~m was 0.60 in basins with training dams (103
dams) and 0.59 in the basins of the validation and test dams (18 dams). It
fell to 0.39 in the other basins (111 dams), yet its median lead over HAND was
similar in all three groups (0.20 to 0.22). Its median lead over LNEC/ANA, by
contrast, was 0.28 and 0.33 in the first two groups but only 0.10 in the other
basins. Beyond its training range, DamBreakNet therefore mapped flood extent
more accurately than every baseline, although its accuracy declined toward the
smallest reservoirs and in basins with no primary dam.

\section{Discussion}
\label{sec:discussion}

\subsection{A learned surrogate of two-dimensional hydrodynamics}

Rapid dam-break mapping has relied on methods that simplify the flow to gain
speed, through empirical relations, terrain analysis, or one-dimensional
routing. Our results show that learning from full-momentum two-dimensional
simulations, rather than simplifying the flow, gives the most accurate rapid
maps. Of all the rapid methods, DamBreakNet gave the maps closest to the
HydroPol2D benchmark, with the best median score in every output, and it was
the only method that mapped all 34 test dams. On dams from withheld basins, it
matched the benchmark better than LNEC/ANA, HAND, and HydroHP in flood extent
at every depth threshold and in maximum depth. Its lead over LNEC/ANA and HAND
was large and held on most dams. Its extent lead over HydroHP was smaller, but
it held on 22 of 27 dams and remained significant when dams of the same basin
were treated as related. Against HydroHP, DamBreakNet also had the lower depth
error, and its velocity and maximum-hazard errors were a third and a quarter as
large.

These differences likely reflect how each baseline simplifies the flood hydraulics.
LNEC/ANA attenuates the breach peak with empirical relations and converts it to
stage with a uniform-flow formula at fixed cross-sections, whereas HAND floods
each reach segment through a terrain-derived synthetic rating curve of its local
catchment. Neither method resolves momentum exchange, backwater, or
transverse flow, and neither gives velocity or maximum hazard. Both run in a
few seconds, LNEC/ANA about 10 times faster than DamBreakNet and HAND about 3.5
times faster. Their depth errors, however, were about twice as large, with
LNEC/ANA missing about half of the benchmark wet cells and HAND overpredicting
the flood extent. LNEC/ANA scored lowest on long reaches. Its 21
cross-sections are spaced equally from the dam to the domain outlet, and on
domains that reach 20~km downstream the median reach was 28~km, so the sections
lay about 1.4~km apart. The water surface interpolated between such distant
sections can fall below the valley floor, and the mapped flood then breaks away
from the dam, as on Nossa Senhora de Lourdes, where the LNEC/ANA CSI was 0.002.
With a section about every 300~m, its CSI rose from 0.16 to 0.61 on the 14 test
dams where the denser sections could be built, but on most valleys they crossed
each other on river bends (Supplementary Section S10). HydroHP solves the one-dimensional Saint-Venant equations along the
channel and gives velocity, but it represents the valley only through
cross-sections, which must be wide enough to contain the flood, and it assigns
one velocity to each section. It could not map seven of the test dams, where
its sections failed the geometry check, could not carry the peak, or were
overtopped by the flood, whereas
LNEC/ANA failed on three dams and HAND on two. HydroHP also ran about 11 times slower
than DamBreakNet and had larger median errors in every output.

DamBreakNet prescribes none of these simplifications, because it learns the
maximum fields of the full-momentum two-dimensional solution, in which
floodplain storage, lateral momentum exchange, and backwater are resolved. Its
hydrograph encoder conditions the terrain features on the breach hydrograph,
so that the same valley can give a small or a large flood. When we scaled the
inflow, its maps responded in the expected direction on most dams
(Supplementary Section S11). The trade-off is a training set of
two-dimensional simulations, built once, after which DamBreakNet gives all four
outputs for any dam in about 11~s, under 1\% of the HydroPol2D run time.
For mapping many dams, it is therefore more accurate than the empirical and
terrain-based baselines in extent on most dams and in depth on nearly all, and
it is both more accurate and faster than the one-dimensional model.

\subsection{Generalization beyond the training dams}

The accuracy of DamBreakNet therefore depends on how well its training dams
cover the dams it maps. The model reproduced its training dams almost exactly
but lost part of that accuracy on dams from withheld basins, and this drop is
the main cost of a learned model. The lost accuracy lay at the margin of the
flood. On the test dams, DamBreakNet detected 88\% of the benchmark wet cells
(probability of detection, POD), while 18\% of its wet area was dry in
HydroPol2D (false alarm ratio, FAR). The training loss penalized false
negatives more than false positives, because a slightly overpredicted flood
extent does not leave people outside a warning zone, and this weighting
favours overprediction. Yet the FAR was only 0.02 on the training dams, so the
false-positive wet cells on dams from withheld basins are mainly a
generalization error. Six test dams have domains that overlap the domain of a
training dam, and without them the median CSI was 0.65 rather than 0.70, so
these shared valleys raised the test score slightly. The three seeds gave
similar scores, with a median standard deviation of 0.016 in the test critical
success index (CSI), so this behaviour belongs to the method and the data
rather than to one training run.

The external dams show how far the model reaches beyond its training range.
Its accuracy fell with reservoir volume, from close to the test level near
0.5~hm$^3$ to about half of it near 0.1~hm$^3$. Floods confined to the reach
just downstream of the dam were the hardest to map. This decline is partly a
property of small dams, because every baseline also lost accuracy on the same
dams, LNEC/ANA about a quarter, HAND about 40\%, and HydroHP about half.
DamBreakNet lost about a quarter and remained the most accurate rapid method. Its accuracy
was also lower in basins with no training, validation, or test dam. Both
results point to one remedy, adding smaller dams and more regions to the
training set, which is the most direct way to extend the model. Until then,
maps of dams below about 0.3~hm$^3$ are best compared with a second method, and
with a two-dimensional study where people are at risk.

\subsection{How the methods fail}
\label{sec:discussion-failures}

Each method also failed in its own way, and several of these failures are
visible in the map itself, so a user can detect them without a benchmark map.
DamBreakNet ran on every dam, but on 22 of the 34 test dams it broke the flood
into separate wet patches, and the map-quality flag for fragmented maps marks
these cases. Counting every flag, it therefore left fewer unflagged test maps
than the baselines. The patches were partly real water, and removing them did
not raise the CSI, so a better treatment of connectivity in training, rather
than a filter after it, is the most direct remedy. LNEC/ANA and HAND instead stopped when
the reach, the outlet, or the rating curve did not fit the dam, and HydroHP
stopped where the flow extended beyond its cross-section limits. Because these
failures fell on different dams, a dam whose map fails with one method can
often be mapped with another, and where no benchmark map exists, disagreement
between methods is a useful warning sign.

LNEC/ANA can also run to completion and still give unrealistic depths, as it
did on A\c{c}ude Grande and Boqueir\~ao, two low dams with large reservoirs. On
these dams its peak formula gave discharges far above the capacity of the
cross-sections at dam height. Its cubic rating curve, fitted only up to dam
height, was then extrapolated to stages of 31,880 and 443~m, and the depth
errors reached 1,820 and 23~m (Supplementary Section S1). The published program
of \citet{RoloEtAl2022} behaves in the same way, yet a simple check of the peak
discharge against the section capacity would flag these dams before mapping.

\subsection{Population exposure and emergency action planning}

These map errors carried into population exposure, so the more accurate maps
also gave the more accurate exposure estimates. The exposure error of
DamBreakNet was under a third of the LNEC/ANA error, half of the HAND error,
and lower than the HydroHP error, and all three differences were significant.
Relative errors are sensitive to a few cells, because most test floods reached
few people (a median of 128). DamBreakNet also ranked the test
dams by exposed population almost as HydroPol2D did (Spearman correlation
0.92), placing all five dams with the largest exposed population in its own top
five. Because all methods used one common population layer, these results
compare the methods rather than estimate exposure in a real flood.

For dam safety agencies, this ranking matters as much as the counts, because it
decides which dams need emergency plans, warning systems, and detailed studies
first. Every dam in our study is classified as high risk and high associated
potential damage, yet only 43 of the 450 primary dams report an Emergency
Action Plan. Brazilian law requires this plan to be based on a flood map
\citep{Brasil2020Lei14066}. For these dams, a first map in seconds can show
where people are at risk and set the order of the detailed studies. Such a map
guides the detailed study rather than replacing it, and it gives no grounds to
lower the classification of a dam.

\subsection{Dam-break maps for national dam inventories}

The same speed opens a practical route to dam-break flood maps for whole
national registers, such as the Brazilian register, which listed 28,085 dams in
the 2024/2025 dam safety report \citep{ANA2025RSB}. Once the inputs are prepared, DamBreakNet takes about
11~s per dam on three processor cores. At this rate, one computer could map
all of these dams in about three and a half days, wherever the height, crest length, and
volume needed for the breach hydrograph are known. The cost of the model comes
instead from its training, 199~h of HydroPol2D runs for the 382 training dams
plus 94~h of GPU time. In hours this equals the HydroPol2D time for roughly 700
new dams, so training pays off for inventories of many hundreds of dams or
more. Combined with population data, a model that ranks dams this well
can then estimate how many people live in dam-break flood zones across a
country. The maps are most reliable for dams like those the model learned
from, which were Brazilian dams of at least 0.5~hm$^3$, and they cover the
first 20~km below the dam. Tailings dams are outside the scope of the model,
and its accuracy is lower for smaller reservoirs and in basins with no
training, validation, or test dam.

\subsection{A QGIS plugin for rapid mapping}

Within the range of its training dams, we see DamBreakNet as the first tier of
a layered workflow, in which it maps depth, velocity, maximum hazard, and
exposed population for every dam. An empirical or terrain-based baseline then
gives a second, independent map, and dams with fragmented DamBreakNet maps or large
disagreement between methods go to a full two-dimensional simulation, whose
domain the DamBreakNet map can help set. This places detailed modelling where
it is needed most.

We built a plugin for QGIS around this layered workflow so that dam safety
agencies can use it. A user selects a dam from the SNISB register by name,
town, or code, or by clicking it on the map. A dam that is not in the register
can instead be added by drawing its crest on the map and entering its height,
reservoir volume, and construction material. The plugin then prepares the
inputs with the code of this study. It downloads the terrain and reads the
MapBiomas land cover through Google Earth Engine, which needs an Earth Engine
account, and it builds the domain, the inlet and outlet cells, and the breach
hydrograph. It then runs DamBreakNet with its three trained models and the
LNEC/ANA and HAND implementations of this paper, unchanged, and loads the
maximum depth, velocity, and hazard as map layers. The plugin does not run
HydroHP, which needs a hydrodynamic run along cross-sections.

\begin{figure}[!htbp]
  \centering
  \includegraphics[width=\textwidth]{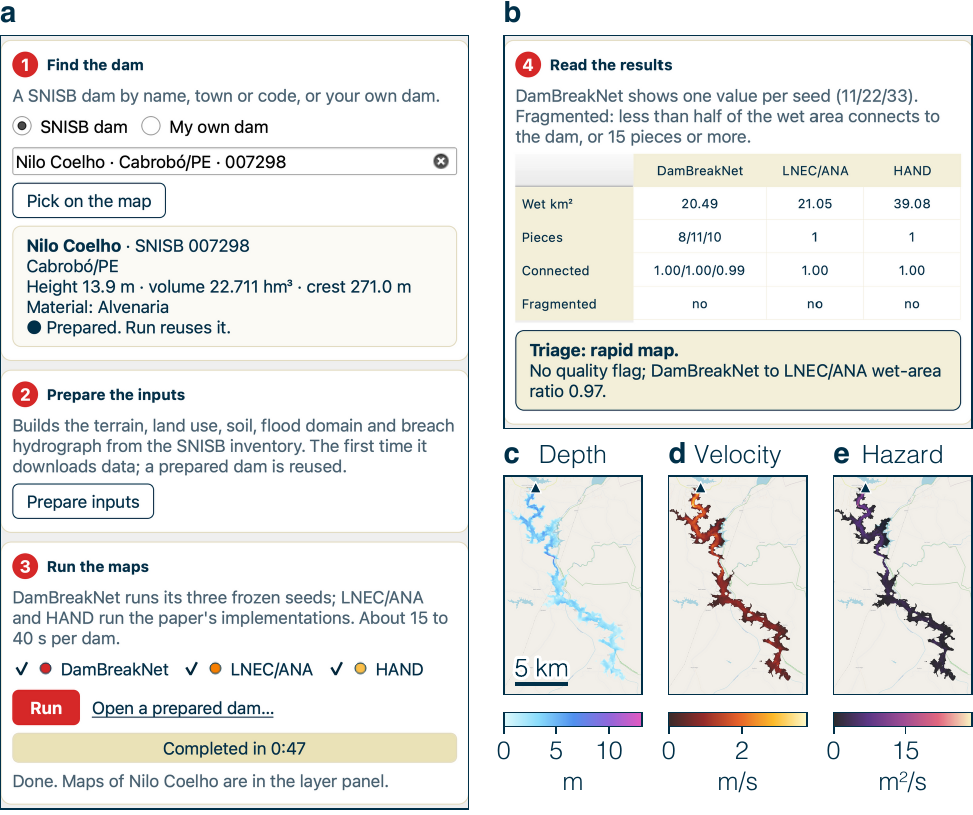}
  \caption{The DamBreakNet plugin in QGIS on Nilo Coelho dam (SNISB 007298). On
  this test dam, DamBreakNet reached a CSI of 0.87 against the HydroPol2D
  benchmark, above the test median of 0.70, and we chose it to show a dam that
  the plugin maps without a warning. (a) Steps 1 to 3 of the panel, in which
  the dam is found by name, its inputs are prepared, and the three methods run
  in 47~s. (b) Step 4, in which the panel gives, for each map and each
  DamBreakNet model, the wet area, the number of separate wet patches, and the
  fraction of the wet area connected to the dam. No map is fragmented, and the
  DamBreakNet wet area is 0.97 times that of LNEC/ANA, so the plugin marks the
  dam as a rapid map. (c to e) Maximum depth, velocity, and hazard of one
  DamBreakNet model in the QGIS map. Each colour scale runs from 0 to the
  largest value of the loaded maps, which for depth is the deepest cell of the
  three methods (13.2~m). For velocity (3.8~m~s$^{-1}$) and hazard
  (28.9~m$^2$~s$^{-1}$) this value comes from DamBreakNet, the only method in
  the plugin that gives them. Map data \copyright~OpenStreetMap contributors.
  The plugin can be downloaded from
  \url{https://github.com/marcusnobrega-eng/DamBreakNet-releases}.}
  \label{fig:qgis-plugin}
\end{figure}

On a laptop, the three methods ran on a prepared dam in 47~s. On Nilo Coelho,
the plugin reproduced the DamBreakNet and LNEC/ANA maps of this study to within
3~mm of depth and the HAND map to within 0.3\% of its wet area.
Fig.~\ref{fig:qgis-plugin} shows the plugin on Nilo Coelho dam, and both the
plugin and the trained weights can be downloaded from
\url{https://github.com/marcusnobrega-eng/DamBreakNet-releases} (release
1.2.0, \url{https://doi.org/10.5281/zenodo.25454528}).

The plugin also applies the warning signs of
Section~\ref{sec:discussion-failures} without a benchmark map. It labels a dam
``check with a 2D model'' when the DamBreakNet map breaks into separate patches
in at least two of its three models. It gives the same label when the
DamBreakNet wet area is more than twice or less than 0.7 times that of
LNEC/ANA, and it labels all other dams ``rapid map''. It also warns when the
dam falls outside the height and volume range of the training dams. Outside
Brazil, it translates ESA WorldCover 2021 land cover to the MapBiomas classes
and warns that DamBreakNet was not tested there.

\subsection{Scope and outlook}

The plugin and its maps inherit the scope of the comparison behind them. Every
score measures agreement with the HydroPol2D benchmark, a numerical model
rather than observed floods, under one breach scenario per dam, one land-cover
roughness map, and a 48~h window. The errors of HydroPol2D itself are
therefore outside the scores, as is the uncertainty of breach width, formation
time, and peak outflow, for which the empirical relations have wide prediction
intervals \citep{Wahl2004,Froehlich2008}. HAND and HydroHP used
one uniform roughness instead of the land-cover values, so part of their
difference from HydroPol2D may come from friction. LNEC/ANA and HAND are also
our implementations on a common domain rather than the original workflows, and
HydroHP gives one velocity per cross-section. The breach hydrograph enters
HydroPol2D as an imposed inflow, so it does not respond to the water level
below the dam, and the maximum hazard comes from maps saved every 5~min. The
maps are static maxima without arrival times, which emergency plans also need,
and they cover the first 20~km below the dam, or the reach to the coast.

The test set defines the geographic scope of the results in the same way. It has
34 dams from nine basins, 66 of the 68 validation and test dams are in
northeastern states, and the model has not yet been tested in other countries.
Because dams of one basin shared their steepest terrain and their land cover,
the effective number of independent dams was 10 to 15 for some comparisons
(Supplementary Section S12). The results come from three seeds of one
architecture, and other architectures, loss weights, training sets, and a
model without the hydrograph encoder remain to be tested. DamBreakNet maps were
flagged on 23 of the 34 test dams and did not always respond consistently to
scaled inflow (Supplementary Section S11). Reusing the trained model for new
breach scenarios of the same dams, which we have not tested, is therefore a
first direction for future work. A second is to compare DamBreakNet with GPU
solvers of the full equations \citep{MoralesHernandezEtAl2021}, which would
show how much of its speed advantage remains against the fastest
two-dimensional physics, and which would also make the training set cheaper to
build.

For large dam inventories, the usual choice has been between two-dimensional
hydrodynamics for a few dams and simplified hydraulics for the rest. Our results
show that learning can carry much of the hydraulic detail of the first to the
second. A surrogate trained once on full-momentum two-dimensional simulations
reproduced their maximum fields on dams from withheld basins more closely than
the empirical, terrain-based, and one-dimensional methods did on the dams they
could map, in seconds per dam. Its errors come mainly from the coverage of its
training set rather than from fixed assumptions about the flow, so its accuracy
is likely to grow as more dams are simulated. For dam safety, this makes the
flood map the first step in the assessment of a dam rather than the last,
available before a detailed study begins and able to guide it.

\section{Conclusions}
\label{sec:conclusion}

Many of the dams that most need a dam-break flood map do not have one. To help
close this gap, we developed DamBreakNet, a convolutional neural network trained
on full-momentum two-dimensional simulations of 382 Brazilian dams.
From terrain, land cover, soil, and the breach hydrograph, it predicts the
maximum flood extent, depth, velocity, and hazard of a dam failure. We compared
it with three baseline methods in use today, the empirical LNEC/ANA procedure,
the terrain-based HAND method, and the one-dimensional model HydroHP. The
comparison used the 34 test dams, from basins withheld from training, and the
232 external dams, whose reservoirs are smaller than any training reservoir.
Every method received the same inputs and was scored against the same
HydroPol2D benchmark. DamBreakNet came closest to the benchmark in extent, depth,
velocity, hazard, and exposed population, and it mapped every dam at about
11~s per dam. The answers to the five research questions follow.

\begin{enumerate}
  \item DamBreakNet reproduced its training dams almost exactly, with a median
  critical success index (CSI) at 0.05~m of 0.98 and a median maximum-depth
  error of 0.17~m. On the 34 test dams, from withheld basins, its median CSI at
  0.05~m fell to 0.70 and its median depth error rose to 0.53~m, through missed
  and false-positive wet cells at the flood margin. On the 232 external dams, its CSI fell to 0.51,
  yet it stayed well ahead of the three baselines, whose CSI fell to 0.26 for
  LNEC/ANA, 0.24 for HAND, and 0.30 for HydroHP. Its depth error on these dams
  also remained lower than those of LNEC/ANA and HAND.
  \item DamBreakNet matched the HydroPol2D benchmark better than LNEC/ANA,
  HAND, and HydroHP in flood extent at every depth threshold and in maximum
  depth. LNEC/ANA and HAND give only extent and depth, with depth errors about
  twice those of DamBreakNet. Of the baselines, only HydroHP, which solves the
  one-dimensional Saint-Venant equations, gives velocity and hazard, with a
  single velocity per cross-section, and DamBreakNet matched the benchmark
  better than HydroHP in both.
  \item LNEC/ANA and HAND, which need only the terrain and a few dam and
  hydrograph attributes, were the fastest, at 1~s and 3~s per dam, or a median
  of about 1,400 and 510 times faster than HydroPol2D, which took a median of
  25~min. HydroHP took about 2~min per dam and was about 9 times faster.
  DamBreakNet fell between them, at about 11~s per dam on a CPU, or about 140
  times faster than HydroPol2D, yet it was closer to the benchmark than any of
  them. In exchange, its
  training required a large set of two-dimensional simulations, computed once.
  \item We applied the same map-quality flags to every method. DamBreakNet
  mapped every dam, but its maps were fragmented on 22 of the 34 test dams and
  on only 2 of the 382 training dams. Each baseline failed or was flagged on
  its own set of dams, often because the reach or cross-sections did not fit
  the valley. LNEC/ANA gave unrealistic depths on two dams where its rating
  curve was extrapolated, and HydroHP mapped only 27 of the 34 test dams,
  because its cross-sections must fit the valley and contain the flood.
  Counting unflagged maps, DamBreakNet had 11 of the 34 test dams, against 13
  to 18 for the baselines, mainly because of its fragmented maps.
  \item Population exposure from the DamBreakNet maps was closer to HydroPol2D
  than that from every baseline. At 0.05~m, the median error in the exposed
  population was 22\% for DamBreakNet, against 70\% for LNEC/ANA, 44\% for
  HAND, and 24\% for HydroHP on the dams each mapped, and every difference was
  significant. On the 232 external dams, DamBreakNet also kept the
  highest people CSI, which weights each cell by its population.
\end{enumerate}

DamBreakNet does not replace two-dimensional modelling for a specific dam, but
it can bring dam-break flood maps to entire national registers and focus
detailed studies on the dams where the risk is highest. Its speed also opens
new studies, such as running many breach scenarios per dam to give uncertainty
bands for emergency plans. Beyond Brazil, DamBreakNet could be trained and
tested with global land-cover maps in other countries and extended to flood
arrival times, and comparisons with observed dam-break floods would test it
beyond numerical benchmarks. These steps could bring a rapid flood map of known
accuracy, with depth, velocity, and hazard, to every dam that needs one.

\section*{Data availability}

All inputs are public. Dam locations, heights, volumes, and classifications
come from the SNISB register \citep{ANA2025RSB}. Terrain is FABDEM
\citep{HawkerEtAl2022}, land cover is MapBiomas \citep{SouzaEtAl2020}, soil
texture is from \citet{Hengl2018}, population is from WorldPop
\citep{WorldPopBrazil2025}, and basins are level-8 HydroBASINS
\citep{LehnerGrill2013}. The HydroPol2D reference maps, the maps of every
method on the test and external dams, and the tables behind every number in the
paper will be deposited on Zenodo before publication, and the DOI will be given
here. The satellite imagery in the
Supplementary figures is Esri World Imagery and is not redistributed.

\section*{Code availability}

HydroPol2D is described by \citet{GomesJuniorEtAl2023HydroPol2D} and HydroHP
by \citet{GomesJuniorEtAl2023}. The HydroPol2D-Python version used for the
reference runs (commit bddab8a) will be released when the paper is published.
The DamBreakNet QGIS plugin is available for non-commercial use at
\url{https://github.com/marcusnobrega-eng/DamBreakNet-releases} from release
1.2.0, and its releases are archived on Zenodo
(\url{https://doi.org/10.5281/zenodo.24128809}; release 1.2.0,
\url{https://doi.org/10.5281/zenodo.25454528}). It contains the three trained
models of this study, the inference code, the input preparation, and the
LNEC/ANA and HAND implementations used in this study. The training and analysis
code is not publicly released.

\section*{Declaration of competing interest}

The author declares no known competing financial interests or personal
relationships that could have appeared to influence the work reported
in this paper.

\section*{Acknowledgements}

Some of the computing for this project was performed on the Sherlock cluster.
The author thanks Stanford University and the Stanford Research Computing
Center for providing computational resources and support that contributed to
these research results. This research did not receive any specific grant from
funding agencies in the public, commercial, or not-for-profit sectors.

\section*{Declaration of generative AI and AI-assisted technologies in the writing process}

During the preparation of this work the author used Claude (Anthropic) to
write and check analysis code and to edit the text. After using this tool, the
author reviewed and edited the content as needed and takes full responsibility
for the content of the published article.

\bibliographystyle{plainnat}
\bibliography{references}

\clearpage
\fancyfoot[R]{\footnotesize Supplementary Information}
\section*{Supplementary Information}
\addcontentsline{toc}{section}{Supplementary Information}
The sections below are the Supplementary Information of the paper, numbered S1 to S14 as cited in the
main text.

\setcounter{section}{0}
\setcounter{figure}{0}
\setcounter{table}{0}
\setcounter{equation}{0}
\renewcommand{\thesection}{S\arabic{section}}
\renewcommand{\thefigure}{S\arabic{figure}}
\renewcommand{\thetable}{S\arabic{table}}
\renewcommand{\theequation}{S\arabic{equation}}
\renewcommand{\theHsection}{S\arabic{section}}
\renewcommand{\theHfigure}{S\arabic{figure}}
\renewcommand{\theHtable}{S\arabic{table}}
\renewcommand{\theHequation}{S\arabic{equation}}

The main text describes the inputs, operation, outputs, and assumptions of the
three rapid benchmark methods. Sections S1 to S3 give the equations and
spatial implementation used to produce maps on the common 30~m domains.
Section S4 gives the HydroPol2D roughness, the depth spikes removed from its
maps, and its runtime records. As in the main text, DEM is the digital elevation
model and HAND the height above nearest drainage. CSI is the critical success
index, POD the probability of detection, and FAR the false alarm ratio.

\section{LNEC/ANA simplified procedure}
\label{sec:supplementary-lnec}

The LNEC/ANA benchmark follows the simplified Brazilian procedure documented
and released in Python by \citet{RoloEtAl2022}. Its dam-break peak discharge is
the larger of
the Mapping, Modeling, and Consequences estimate and the Froehlich estimate,
\begin{equation}
  Q_0=\max\left(0.0039V^{0.8122},
                 0.607V^{0.295}H^{1.24}\right),
  \label{eq:supp-lnec-peak}
\end{equation}
with $V$ in m$^3$ and $H$ in m. For $V\geq6.2$~hm$^3$, attenuation at distance
$x_{\mathrm{km}}$ in km is
\begin{equation}
  Q(x)=Q_0\,10^{-0.01243x_{\mathrm{km}}}.
  \label{eq:supp-lnec-attenuation-large}
\end{equation}
For smaller reservoirs, with $x$ in m and $V$ in m$^3$, attenuation is
\begin{equation}
  \frac{Q(x)}{Q_0}=a\exp(bx),\qquad
  a=0.002\ln V+0.9626,\qquad
  b=-0.20047(V+25000)^{-0.5979}.
  \label{eq:supp-lnec-attenuation-small}
\end{equation}
Equation~\ref{eq:supp-lnec-attenuation-large} is equivalent to the coefficient
$-0.02x/1609$ of the released program when $x$ is in m. It avoids the
distance-unit ambiguity in the printed equation. The released program multiplies
the input volume by $10^{-5}$ before applying the 6.2~hm$^3$ branch and the
small-reservoir coefficients. This conflicts with the documentary sources,
which specify a $10^{-6}$ conversion for the branch and retain $V$ in m$^3$ in
$a$ and $b$. Our maps follow the documented units. Our implementation also
writes a second map with the released-program conversion, which no result uses.

Twenty-one cross-section centers, including the two endpoints, are placed at
equal distances along the archived main channel. The nominal orientation is
normal to the chord between neighboring section centers. Following the
released program, section length is set to 4~km and clipped to the
contiguous valid portion of the common DEM around its fixed center. The
released program rotates intersecting sections randomly. We instead test
center-fixed rotations in the deterministic order $0,+1,-1,\ldots,+90,-90$
degrees. We retain the first valid section that does not intersect an earlier
section. A case fails if no candidate exists or every candidate intersects an
earlier section. The 30~m DEM is
sampled at 81 equidistant points along each retained section. At each section,
water depth is obtained from the Manning--Strickler relation
\begin{equation}
  Q(x)=K_s A(h)R(h)^{2/3}j^{1/2},\qquad
  K_s=15\ \mathrm{m}^{1/3}\mathrm{s}^{-1},
  \label{eq:supp-lnec-manning}
\end{equation}
where $A$ is flow area, $R$ is hydraulic radius, and $j$ is the constant
energy slope. This slope is taken between the inlet water-surface elevation and
the downstream thalweg.
A nonpositive or nonfinite $j$ is recorded as a failure. Rating
curves use 11 stages between zero and $H$, with the fixed correction factor
$f_c=1$ used by the released program. A cubic polynomial gives the stage
corresponding to $Q(x)$. The water-surface elevations are triangulated between
sections, and depth is the positive difference between this surface and the
DEM. Only the source-connected component is retained. The empirical
affected-length equation is not used because the experiment requires a common
domain for every method.

The rating curve covers only stages up to $H$. We write $Q_H$ for the discharge
at stage $H$. When the attenuated discharge exceeds $Q_H$, the cubic is
evaluated outside its fitted range. The term of order $k$ then equals its value
at $Q_H$ times $(Q/Q_H)^k$, so the cubic term grows fastest. The released
program applies no check to the fitted stage, and neither does our
implementation. Among the 31 test dams with an LNEC/ANA map, the attenuated
discharge exceeded $Q_H$ on two. On Açude Grande, with $V=368$~hm$^3$ and $H=6.15$~m, the volume-only term
of Eq.~\ref{eq:supp-lnec-peak} gave 35,338~m$^3$~s$^{-1}$, 18 times the
Froehlich value. All 21 sections were outside their range, with $Q/Q_H$ up to
19.1. At the dam section, the four terms of the cubic were 0.4, 219, $-3{,}931$,
and 35,591~m. These terms give a stage of 31,880~m. A power law $h=aQ^b$ fitted to
the same rating points gives 28~m there, so the extreme value comes from the
polynomial form. On Boqueirão, with $H=3$~m, the peak was 4.7 times the
Froehlich value. Eight of 21 sections were outside their range, with $Q/Q_H$
up to 4.6 and stages up to 443~m. On the other 29 dams, the attenuated
discharge stayed below $Q_H$ at every section, with $Q/Q_H$ at most 0.93.

\section{HAND-based synthetic-rating-curve mapping}
\label{sec:supplementary-hand}

HAND measures local elevation above the drainage cell to which a raster cell
flows \citep{NobreEtAl2011},
\begin{equation}
  \mathrm{HAND}(x,y)=z(x,y)-z_d(x,y).
  \label{eq:supp-hand}
\end{equation}
Our HAND method uses the D8 drainage directions and main reach constructed for
the common domain, rather than GeoFlood's GeoNet channel network and D-infinity
flow directions. A reach of length
$L$ is divided into $N=\lceil L/(1500\ \mathrm{m})\rceil$ equal segments. This
preserves the nominal 1.5~km scale of \citet{ZhengEtAl2018} without creating an
arbitrarily short terminal segment. A local catchment is assigned to each
segment. For a trial stage $s$, cell depth is
\begin{equation}
  d_c(s)=\max\left[s-\mathrm{HAND}_c,0\right].
  \label{eq:supp-hand-depth}
\end{equation}
We follow the synthetic rating-curve construction of \citet{ZhengEtAl2018}.
In each segment catchment, the inundated volume, plan area, and terrain-adjusted
bed area are summed from the 30~m cells and divided by segment length. These
quantities give cross-sectional area $A_r(s)$, top width, wetted perimeter
$P_r(s)$, and $R_r(s)=A_r(s)/P_r(s)$. The rating curve is
\begin{equation}
  Q_r(s)=\frac{1}{n_r}A_r(s)R_r(s)^{2/3}S_r^{1/2},
  \label{eq:supp-hand-rating}
\end{equation}
where $S_r$ is the positive segment slope. The roughness of every segment
is fixed at $n_r=0.035$. The segment peak flow is obtained from the
analytical attenuation model of \citet{PaivaLima2024}, as in the dam-failure
application of \citet{BalachandranEtAl2026}. The model is
\begin{equation}
  Q(x)=\frac{Q_p}{(1+\phi x)^{\beta/3}}, \qquad \beta=5/3,
  \label{eq:supp-hand-attenuation}
\end{equation}
where $Q_p$ is the aggregated inlet-hydrograph peak and $x$ is the segment
midpoint distance. Hydrograph volume $V_h$, rise time $t_r$, and duration $T$
are calculated directly from the same inlet hydrograph. With active-channel
width $w$, total flooded width $w_t$, source depth $h_0$, and source-segment
slope $S_0$, the implemented attenuation factor is
\begin{align}
  r &= \frac{w_t}{w}, &
  s_h &= \frac{2t_r}{T}, &
  C' &= 5.78s_h^{-0.33}, \\
  U &= \frac{Q_p}{wh_0}, &
  c_0 &= \beta U, &
  c_0^* &= c_0\left[1+\frac{h_0}{(c_0^*/r)t_rS_0}\right]^{1/2}, \\
  \nu &= \frac{2}{5}\frac{c_0^*/r}{\sqrt{gh_0}}, &
  D_{h0} &= \frac{Q_p(1-\nu^2)}{2wS_0}, &
  \phi &= \frac{3}{\beta}\frac{D_{h0}}{(c_0^*)^3}
           r^2 C'\frac{Q_p^2}{V_h^2}.
  \label{eq:supp-hand-attenuation-parameters}
\end{align}
The implicit corrected celerity $c_0^*$ is solved iteratively. A case fails
if $\nu\notin[0,1)$ or any parameter is nonfinite. The source depth $h_0$ is
the inventory dam height. The active-channel width $w$ is the rasterized
source-reach area divided by source-segment length, but no less than one cell
width. The total flooded width $w_t$ is the top width of the source HAND rating
curve at $Q_p$. All attenuation inputs are therefore inventory,
hydrograph, or terrain quantities, and none is fitted to HydroPol2D.

Equation~\ref{eq:supp-hand-rating} is inverted at $Q(x)$ up to a maximum stage
equal to dam height. Cell gradients use central differences in the raster
interior and one-sided differences next to NoData. Segment depths from
Equation~\ref{eq:supp-hand-depth} are mosaicked on the common grid, and only
the inlet-connected wet component is retained. The method returns depth and
extent only. It is a HAND-based synthetic-rating-curve method with analytical
peak attenuation. It does not copy the GeoFlood or NOAA Office of Water
Prediction HAND-FIM preprocessing and hydrofabric.

\section{One-dimensional HydroHP model}
\label{sec:supplementary-hydrohp}

\paragraph{Model and equations.}
HydroHP \citep{GomesJuniorEtAl2023} solves the one-dimensional Saint-Venant
equations along the main reach. We extended it for cross-sections that vary
along the reach and used commit \texttt{27c25ec} for every dam. Along
chainage $x$, with no lateral inflow,
\begin{align}
  \frac{\partial A}{\partial t}+\frac{\partial Q}{\partial x} &= 0, \\
  \frac{\partial Q}{\partial t}
  +\frac{\partial}{\partial x}\left(\frac{Q^2}{A}\right)
  +gA\frac{\partial \eta}{\partial x}
  &=-gA S_f,
  \qquad
  S_f=\frac{n^2Q|Q|}{A^2R^{4/3}},
  \label{eq:supp-hydrohp}
\end{align}
where $A$ is wetted area, $Q$ is discharge, $\eta$ is water-surface elevation,
$R$ is hydraulic radius, and $S_f$ is friction slope. Area, top width, wetted
perimeter, and conveyance of each section are tabulated every 0.02~m of depth
and treated as one channel. The finite-volume scheme uses Harten--Lax--van Leer
fluxes \citep{HartenEtAl1983} on cells of about 30~m. It uses a Courant number
of 0.7 and time steps between $10^{-4}$ and 5~s. Hydrostatic reconstruction
\citep{AudusseEtAl2004} keeps depths nonnegative at wet and dry fronts. On the
pilot dam, the volume balance closed to machine precision, and no wet or dry
volume adjustment was needed.

\paragraph{Cross-sections.}
Each dam has 21 reach-normal sections along the archived main channel, sampled
from the common 30~m DEM. For each section, a target stage is set 1~m above
the larger of the critical stage and the Manning normal stage of the
unattenuated peak inflow. The normal stage uses $n=0.035$ and the milder of
the two bed slopes to the neighbouring sections. Where that slope is not
positive, it uses the reach-average slope. The section ends on each side at the first
dry DEM sample beyond the water connected to the channel at the target stage.
Where that water reaches the DEM edge, the target is lowered to the highest
stage that stays inside the domain. No vertical walls are added and nothing is
set per dam.

\paragraph{Initial and boundary conditions.}
The reach starts dry, as in HydroPol2D. The upstream boundary receives the breach
hydrograph up to the same 48~h horizon as HydroPol2D. A hydrograph that
lasts longer is cut at the horizon. Both boundaries
follow the local flow regime. Upstream, supercritical inflow imposes the
discharge and its normal-depth area. Subcritical inflow imposes the discharge
and takes the area from the outgoing characteristic. Inflow that no
subcritical state can admit enters at critical depth. Downstream, supercritical,
dry, or nearly dry outlets drain freely. Subcritical outlets follow a
normal-depth rating. Its slope is the constant energy slope of the LNEC/ANA
procedure. This slope is the channel elevation at the first section plus dam
height, minus the channel elevation at the last section, divided by reach
length. Supercritical flow back into
the reach is reflected.

\paragraph{Where the model applies.}
A dam fails the geometry check if any two sections intersect or a section
crosses the channel more than once. It also fails if the water at a section's
base stage already reaches the DEM edge. Three test dams failed it. A run stops if
the water level rises above the top of a section, because the flood has then
left the one-dimensional geometry. Six test dams stopped this way and are
reported as outside the range of the model. Four of them completed when the
target stage was raised from 1~m to 2 or 4~m. They are reported as a
sensitivity test, apart from the main results.

\paragraph{Mapping.}
Each DEM cell takes the chainage of its nearest point on the main channel. Its
water level is the DEM channel bed at that chainage plus the HydroHP maximum
depth there. Its depth is the positive difference between that level and the
cell elevation. Only cells eight-connected to an inlet cell are kept. We use
the DEM bed because HydroHP interpolates the bed linearly between sections.
This interpolated bed can differ from the true bed by several metres. Maximum
velocity and the maximum of depth times velocity are assigned to wet cells by
chainage in the same way. They are section means, not cell values. The
maximum-depth map is part of the timed run. The comparison with HydroPol2D is not.

\section{HydroPol2D roughness and runtime records}
\label{sec:supplementary-hp2d-runtime}

HydroPol2D took Manning roughness from the MapBiomas land-cover class of each
30~m cell (Table~\ref{tab:supp-hp2d-roughness}). The values were fixed in time
and were not calibrated. Every class present in the domains has a value in the
table, and a class missing from it would have stopped the case build.

\begin{table}[htbp]
  \caption{Manning roughness of each MapBiomas land-cover class in HydroPol2D.}
  \label{tab:supp-hp2d-roughness}
  \centering
  \small
  \begin{tabular}{@{}rlc@{\hspace{1.5em}}rlc@{}}
    \toprule
    Code & Class & $n$ & Code & Class & $n$ \\
    \midrule
    0 & Unclassified & 0.050 & 25 & Other non-vegetated & 0.035 \\
    3 & Forest formation & 0.120 & 29 & Rocky outcrop & 0.040 \\
    4 & Savanna formation & 0.080 & 30 & Mining & 0.035 \\
    5 & Mangrove & 0.150 & 31 & Aquaculture & 0.035 \\
    6 & Floodable forest & 0.120 & 32 & Salt flat & 0.035 \\
    9 & Forest plantation & 0.100 & 33 & River, lake, ocean & 0.035 \\
    11 & Wetland & 0.100 & 35 & Palm oil & 0.100 \\
    12 & Grassland & 0.055 & 39 & Soybean & 0.045 \\
    15 & Pasture & 0.050 & 40 & Rice & 0.060 \\
    18 & Agriculture & 0.045 & 41 & Other temporary crops & 0.045 \\
    19 & Temporary crops & 0.045 & 46 & Coffee & 0.080 \\
    20 & Sugar cane & 0.060 & 47 & Citrus & 0.080 \\
    21 & Mosaic of uses & 0.055 & 48 & Other perennial crops & 0.080 \\
    23 & Beach, dune, sand & 0.030 & 49 & Wooded sandbank & 0.100 \\
    24 & Urban area & 0.030 & 50 & Herbaceous sandbank & 0.080 \\
       &            &       & 62 & Cotton & 0.045 \\
       &            &       & 75 & Photovoltaic & 0.030 \\
    \bottomrule
  \end{tabular}
\end{table}

The maximum depth of each cell was updated at every time step. The maximum
velocity and hazard are the largest values on the maps that HydroPol2D saved
every 5~min, so they can miss a short peak between two saved maps. On the 27
test dams with a HydroHP map, the 5-min velocity maximum reached a median of
99.5\% of the maximum recorded at every time step (dam medians 97.5 to
99.98\%), and the largest velocity recorded at every step was 8.5~m\,s$^{-1}$. The maps were used as written, and no cell was edited before
training or evaluation.

The HydroPol2D run time is the wall-clock time of the 48~h simulation that
the model records in each run. Every run used two cores of an AMD EPYC 7543 processor and
16~GB of memory, and all 682 runs completed, one of them after a restart from
its checkpoint. The time excludes building the case and the post-processing
that writes tables, figures, and animations, which took a median of 6~min per
dam. The median run time was 0.26~h over all 682 dams, 90\% of the runs took
less than 0.72~h, and the longest took 7.8~h. The CPU time was 1.57 times the
wall-clock time. In a scaling test on three dams, 16 cores were at most 10\%
faster than two, so the solver is close to single-threaded and two cores do not
put it at a disadvantage against the rapid methods. On the 34 test dams, the median run time
was 0.42~h (25~min).


\section{DamBreakNet training and epoch selection}
\label{sec:supplementary-training}

Each seed trained for 120 epochs on one NVIDIA H100 GPU with 4~CPU cores and
32~GB of memory. We kept the epoch with the highest validation
score defined in the Methods. The scores in
Table~\ref{tab:supp-training} were computed on validation tiles during
training. They were used only to choose the epoch. They are not the
full-domain results reported in the main text.

\begin{table}[htbp]
  \caption{Training runs and the chosen epoch. Validation values were
  computed on tiles during training.}
  \label{tab:supp-training}
  \centering
  \small
  \begin{tabular}{@{}lccc@{}}
    \toprule
    & Seed 11 & Seed 22 & Seed 33 \\
    \midrule
    Selected epoch & 102 & 69 & 107 \\
    Validation score & 0.875 & 0.866 & 0.866 \\
    Validation CSI, 0.05 m & 0.790 & 0.781 & 0.782 \\
    Validation false alarm ratio, 0.05 m & 0.125 & 0.129 & 0.133 \\
    Validation probability of detection, 0.05 m & 0.890 & 0.883 & 0.890 \\
    Validation wet-area ratio, 0.05 m & 1.016 & 1.013 & 1.027 \\
    Validation source-path detection & 0.985 & 0.989 & 0.984 \\
    Training time (h) & 31.6 & 31.5 & 30.7 \\
    \bottomrule
  \end{tabular}
\end{table}

\section{HydroHP with raised cross-sections}
\label{sec:supplementary-hydrohp-sensitivity}

Two test dams stopped because the flood rose above the HydroHP
cross-sections, and with raised sections both completed
(Table~\ref{tab:supp-hydrohp-raised}). For these dams only, we raised the
target stage of the section rule from 1~m to 2, 3, 4, and 5~m in turn and kept
the first height at which the run completed. The search would have stopped if
the raised sections had failed the geometry check. Manoel Rodrigues completed
at 2~m, and Sumé overflowed at 2 and 3~m and completed at 4~m. Two other test
dams were not raised, because their failure was not an overflow. The 2~m
sections of Cafundó also crossed each other, and those of Duas Unas still
reached the domain edge before they could carry the peak.

\begin{table}[htbp]
  \caption{HydroHP results for the two dams that completed with raised
  cross-sections, with the DamBreakNet three-seed mean on the same dams.}
  \label{tab:supp-hydrohp-raised}
  \centering
  \small
  \begin{tabular}{@{}lccccc@{}}
    \toprule
    Dam & Raise (m) & \multicolumn{2}{c}{CSI, 0.05 m} & \multicolumn{2}{c}{Depth MAE (m)} \\
    \cmidrule(lr){3-4}\cmidrule(lr){5-6}
    & & HydroHP & DamBreakNet & HydroHP & DamBreakNet \\
    \midrule
    Manoel Rodrigues & 2 & 0.30 & 0.28 & 1.27 & 0.86 \\
    Sum\'e & 4 & 0.79 & 0.85 & 1.40 & 1.18 \\
    \bottomrule
  \end{tabular}
\end{table}

Adding these two dams to the 27 dams of the main comparison kept the sign and
significance of every extent and depth contrast between DamBreakNet and
HydroHP. On the 29 dams, DamBreakNet's CSI at 0.05~m was higher by 0.09 at the
median ($p_{\mathrm{Holm}}<0.001$), as on the 27 dams. Its depth error was
lower by 0.15~m on the 29 dams and by 0.14~m on the 27.

\section{LNEC/ANA and HAND on the external dams}
\label{sec:supplementary-external-baselines}

We ran LNEC/ANA and HAND on the 232 external dams with the same code and
settings as on the test dams. Each dam used its own archived main channel, inlet
and outlet cells, DEM, and HydroPol2D reference. For these dams the inventory
stores the exact peak of the triangular breach hydrograph. The hydrograph file
that HydroPol2D and DamBreakNet used samples this hydrograph on its time step.
The volumes agree exactly, but the sampled peak is lower by a median of 0.6\%
(at most 14\%). We therefore took the peak and release time from the
hydrograph file, which every other method saw. We kept the inventory values for
reference. As for every other comparison, we scored the maps on the DEM domain
and treated HydroPol2D cells without a value as dry.

LNEC/ANA produced 222 maps. All 10 of its failures were maps not connected to
the inlet. HAND produced 227 maps. Of its 5 failures, 3 were peaks that
exceeded the rating curve and 2 were reaches whose bed did not fall downstream.
Table~\ref{tab:supp-external} gives
the median CSI by volume band.

\begin{table}[htbp]
  \caption{Median CSI at 0.05~m on the external dams by reservoir volume.
  DamBreakNet values are the three-seed mean. The number of dams is in
  parentheses.}
  \label{tab:supp-external}
  \centering
  \small
  \begin{tabular}{@{}lccc@{}}
    \toprule
    Volume (hm$^3$) & DamBreakNet & LNEC/ANA & HAND \\
    \midrule
    0.1 to 0.2 & 0.35 (62) & 0.21 (61) & 0.08 (60) \\
    0.2 to 0.3 & 0.41 (62) & 0.21 (59) & 0.18 (62) \\
    0.3 to 0.4 & 0.58 (56) & 0.29 (52) & 0.28 (54) \\
    0.4 to 0.5 & 0.65 (52) & 0.33 (50) & 0.41 (51) \\
    All & 0.51 (232) & 0.26 (222) & 0.24 (227) \\
    \bottomrule
  \end{tabular}
\end{table}

\section{Inputs and maximum-depth maps for each test dam}
\label{sec:supplementary-dam-panels}

\begin{figure}[!htbp]
  \centering
  \makebox[\textwidth][c]{\includegraphics[width=185mm,height=0.66\textheight,keepaspectratio]{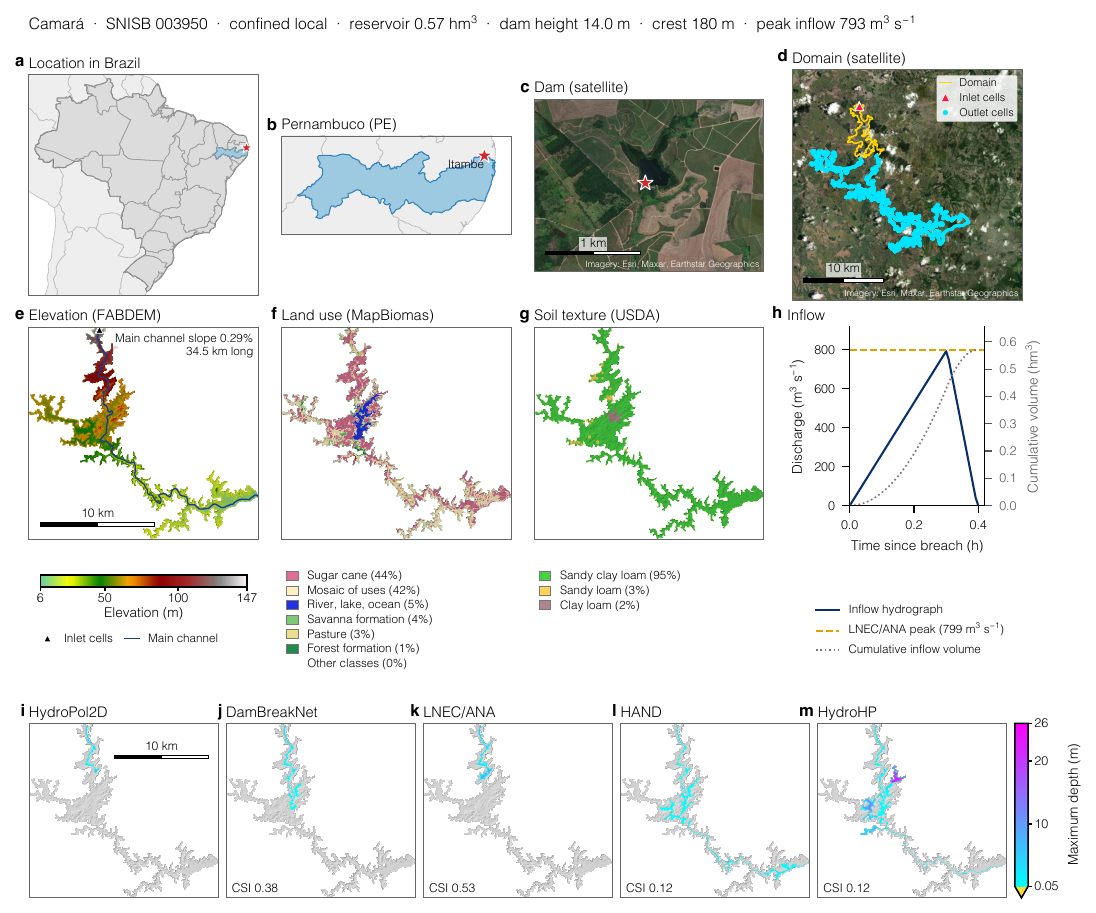}}
  \caption{Camará (SNISB 003950) in Itambé, Pernambuco. Panels as described in Section~\ref{sec:supplementary-dam-panels}.}
  \label{fig:dam-panel-first}
\end{figure}

\begin{figure}[p]
  \centering
  \makebox[\textwidth][c]{\includegraphics[width=185mm,height=0.92\textheight,keepaspectratio]{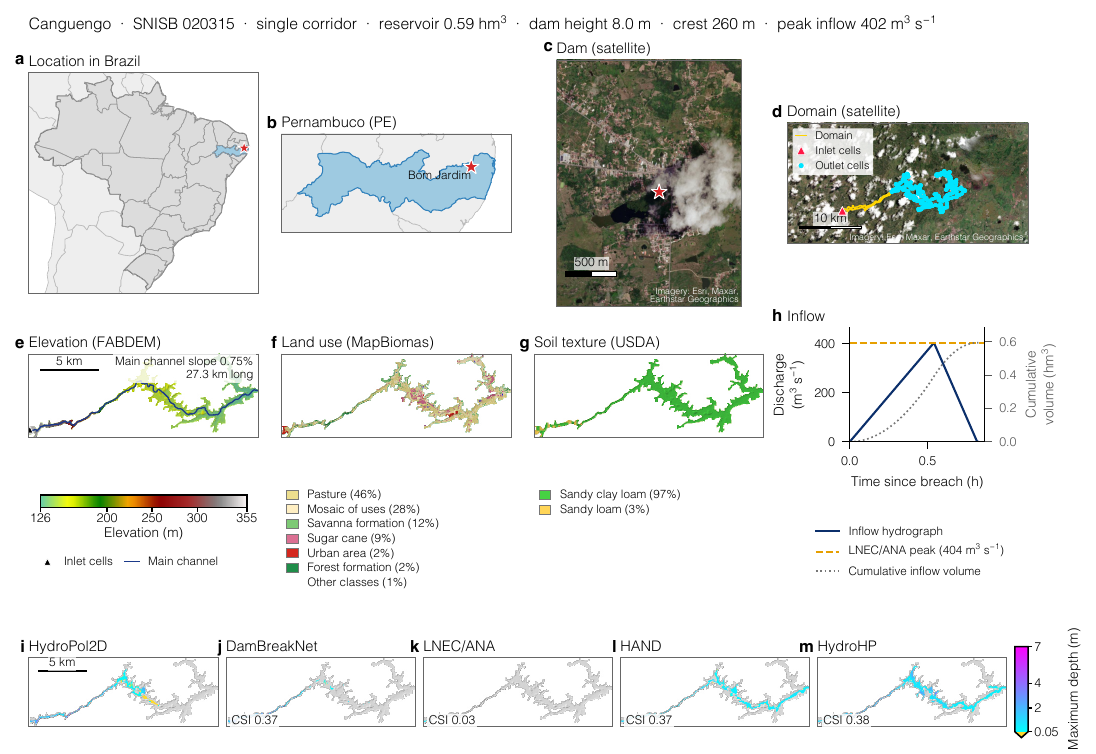}}
  \caption{Canguengo (SNISB 020315) in Bom Jardim, Pernambuco. Panels as described in Section~\ref{sec:supplementary-dam-panels}.}
  \label{fig:dam-panel-last}
\end{figure}

Figures~\ref{fig:dam-panel-first} to \ref{fig:dam-panel-last} show the 34 test
dams, ordered by SNISB code. Each figure has three rows.

The first row places the dam in Brazil (a) and in its state (b), and shows
satellite imagery of the dam (c) and of the model domain (d). The star marks
the SNISB coordinate of the dam. Panel d marks the domain outline, the inlet
cells where the breach hydrograph enters, and the outlet cells where water
leaves the domain.

The second row shows the FABDEM elevation (e), the MapBiomas land use (f), and
the USDA soil texture (g) over a hillshade. The legends list the classes that
cover at least 1\% of the domain. Panel e also gives the mean slope of the main
channel, which is the drop in elevation between its two ends divided by its
length. Each end elevation is the mean of the first or last 5\% of the profile.
Panel h shows the breach hydrograph, its cumulative volume, and the LNEC/ANA
peak discharge. An arrow marks an LNEC/ANA peak more than four times the
hydrograph peak, which is off the scale.

The third row shows the maximum depth from HydroPol2D (i), DamBreakNet seed 11
(j), LNEC/ANA (k), HAND (l), and HydroHP (m). The five maps share one colour
scale, from the 0.05~m wet threshold to the deepest cell of the five maps,
rounded up to 0.5~m. Wet cells shallower than 0.05~m are yellow, at the pointed
lower end of the colour bar, and dry cells show only the hillshade. The LNEC/ANA
maps of Açude Grande and Boqueirão have unrealistic depths from extrapolated
rating curves (main text, Results). They do not set the scale, and their deeper
cells take the top colour, at the pointed upper end of the colour bar. Each map
other than HydroPol2D gives its CSI at 0.05~m against HydroPol2D. When a method
produced no map, its panel says whether the run failed with an error or the
method was not applicable under its own rules. The caption gives the reason, for
example HydroHP cross-sections that cross each other or water above the end of a
cross-section.

The title of each figure gives the HydroPol2D response class defined in the
Methods, the reservoir volume, the dam height, the crest length from SNISB, and
the peak inflow. Satellite imagery is Esri World Imagery (Esri, Maxar, Earthstar
Geographics), and the boundaries are from Natural Earth.

\clearpage

\begin{figure}[p]
  \centering
  \makebox[\textwidth][c]{\includegraphics[width=185mm,height=0.92\textheight,keepaspectratio]{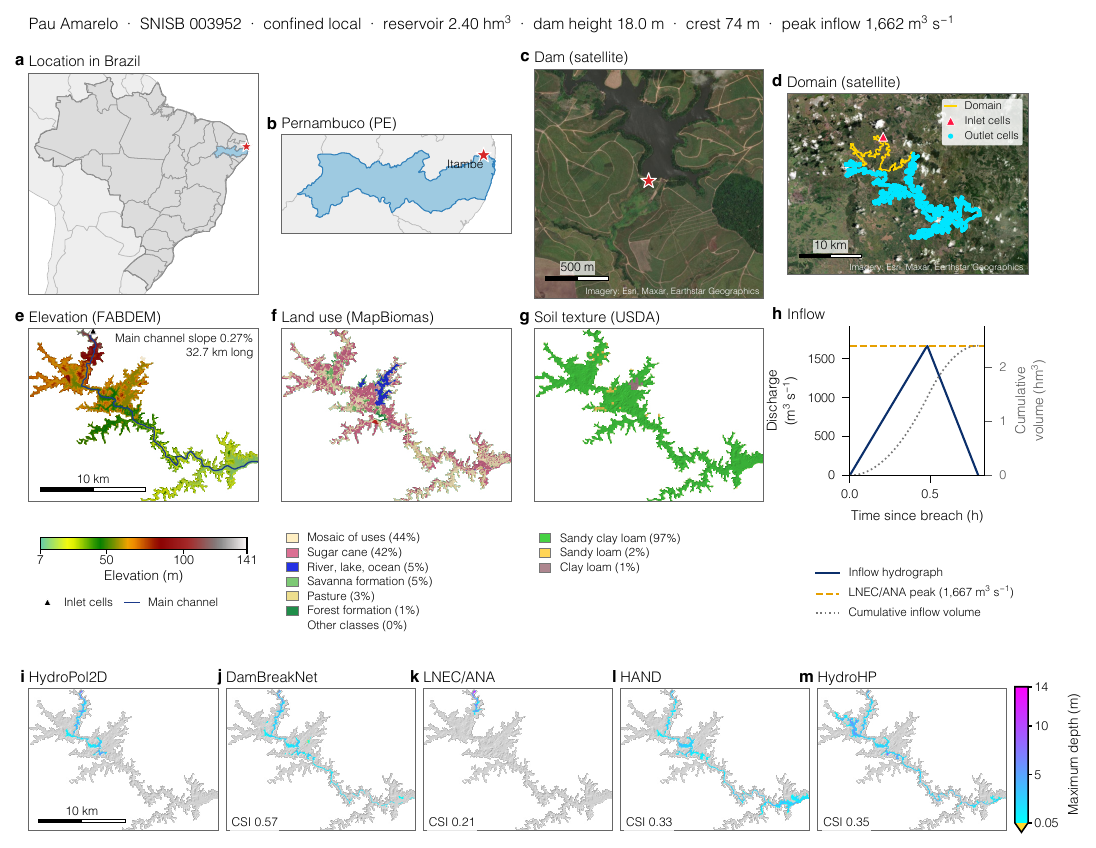}}
  \caption{Pau Amarelo (SNISB 003952) in Itambé, Pernambuco. Panels as described in Section~\ref{sec:supplementary-dam-panels}.}
\end{figure}
\clearpage

\begin{figure}[p]
  \centering
  \makebox[\textwidth][c]{\includegraphics[width=185mm,height=0.92\textheight,keepaspectratio]{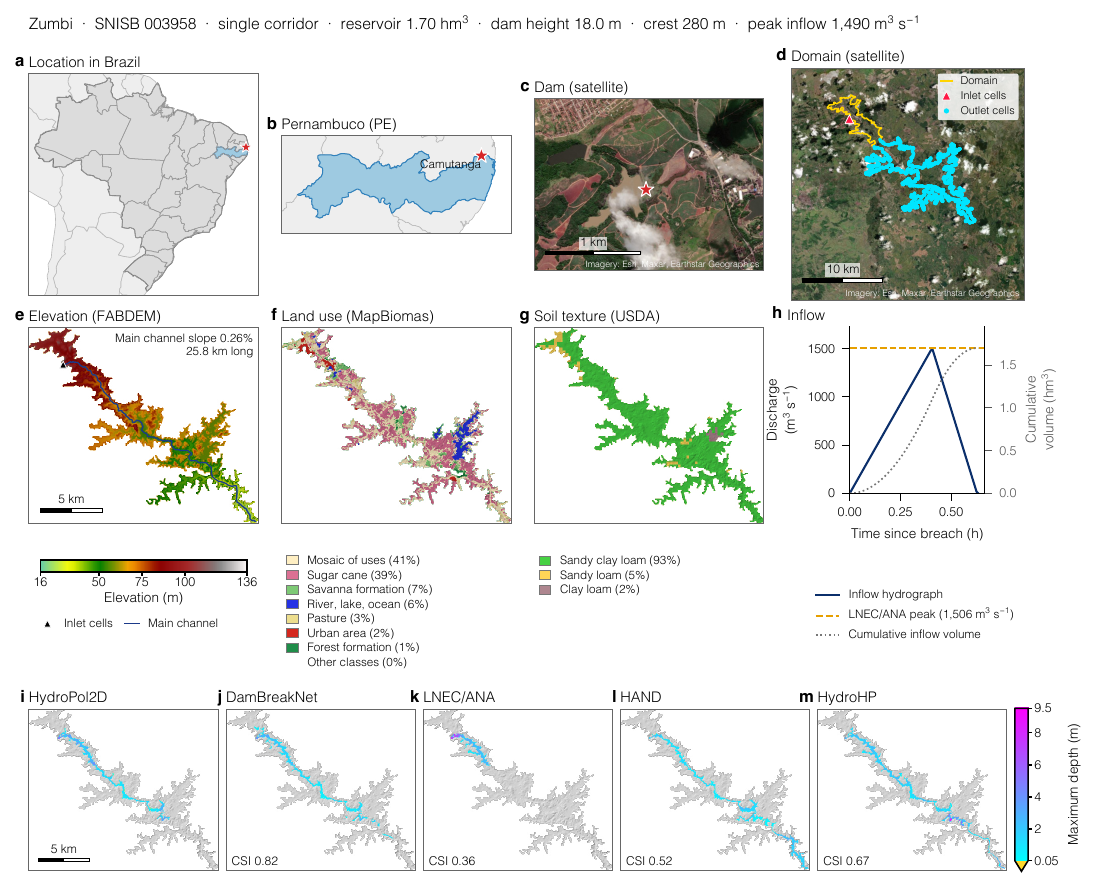}}
  \caption{Zumbi (SNISB 003958) in Camutanga, Pernambuco. Panels as described in Section~\ref{sec:supplementary-dam-panels}.}
\end{figure}
\clearpage

\begin{figure}[p]
  \centering
  \makebox[\textwidth][c]{\includegraphics[width=185mm,height=0.92\textheight,keepaspectratio]{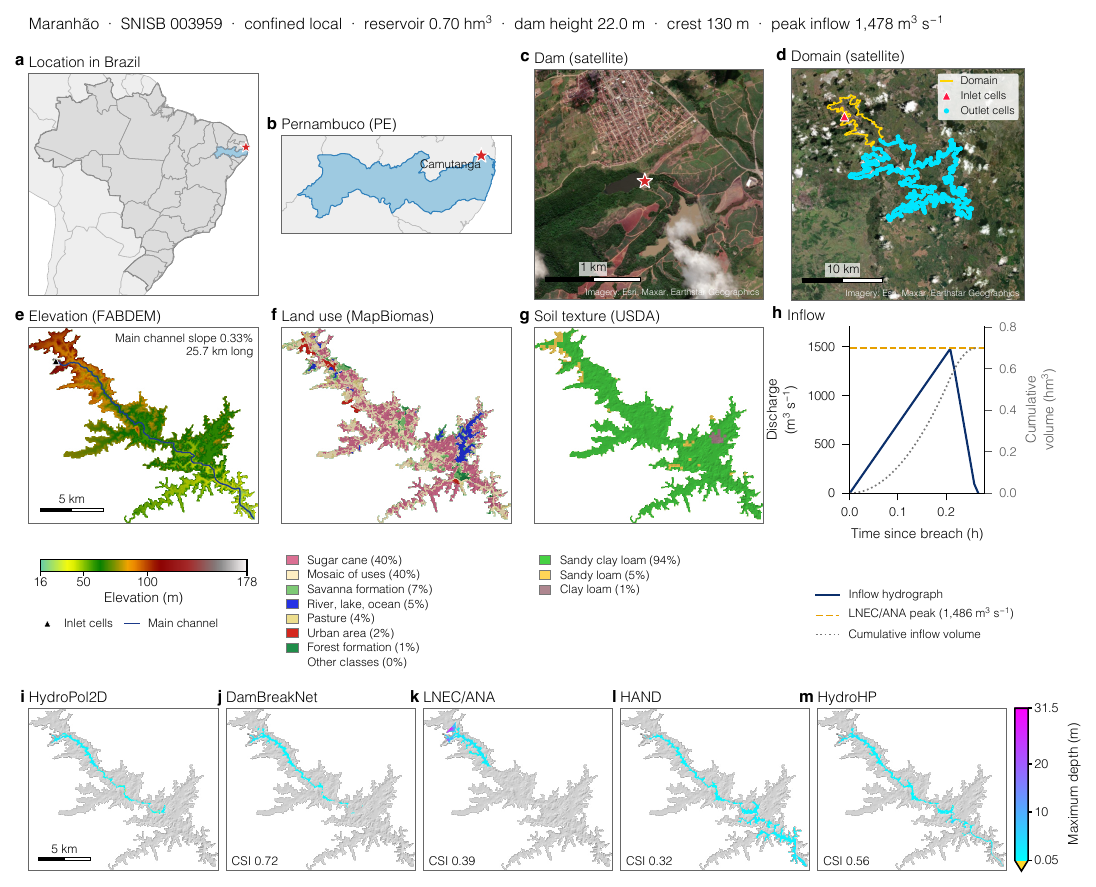}}
  \caption{Maranhão (SNISB 003959) in Camutanga, Pernambuco. Panels as described in Section~\ref{sec:supplementary-dam-panels}.}
\end{figure}
\clearpage

\begin{figure}[p]
  \centering
  \makebox[\textwidth][c]{\includegraphics[width=185mm,height=0.92\textheight,keepaspectratio]{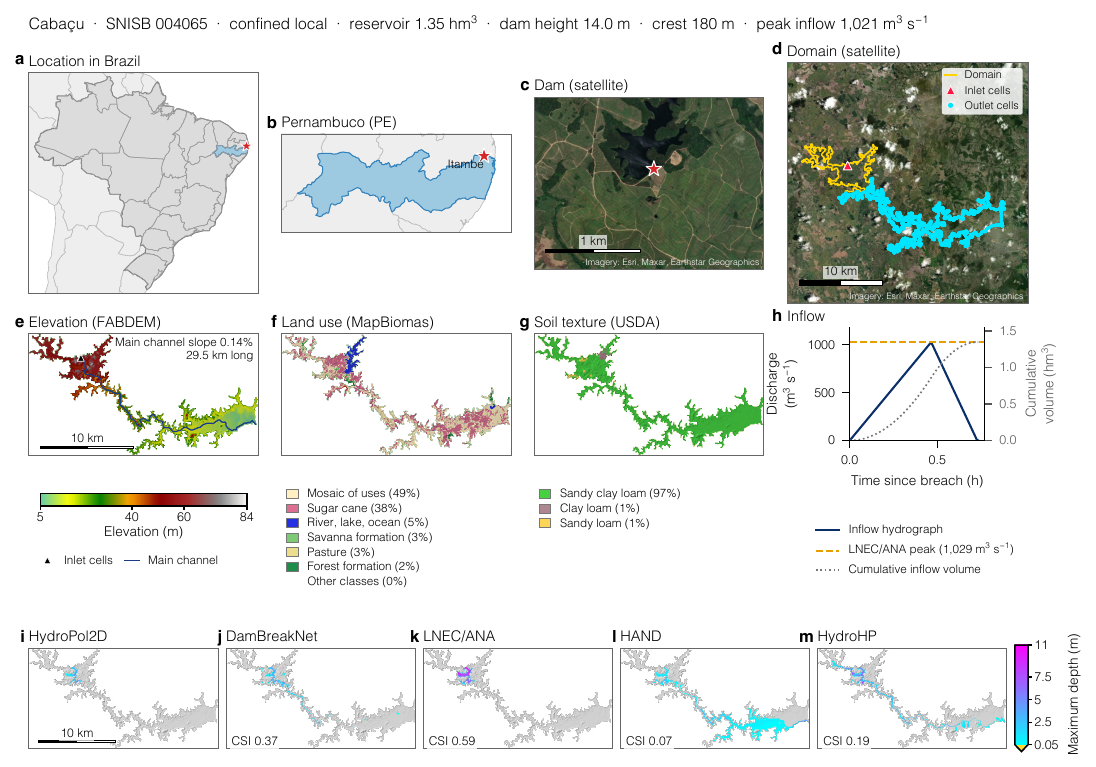}}
  \caption{Cabaçu (SNISB 004065) in Itambé, Pernambuco. Panels as described in Section~\ref{sec:supplementary-dam-panels}.}
\end{figure}
\clearpage

\begin{figure}[p]
  \centering
  \makebox[\textwidth][c]{\includegraphics[width=185mm,height=0.92\textheight,keepaspectratio]{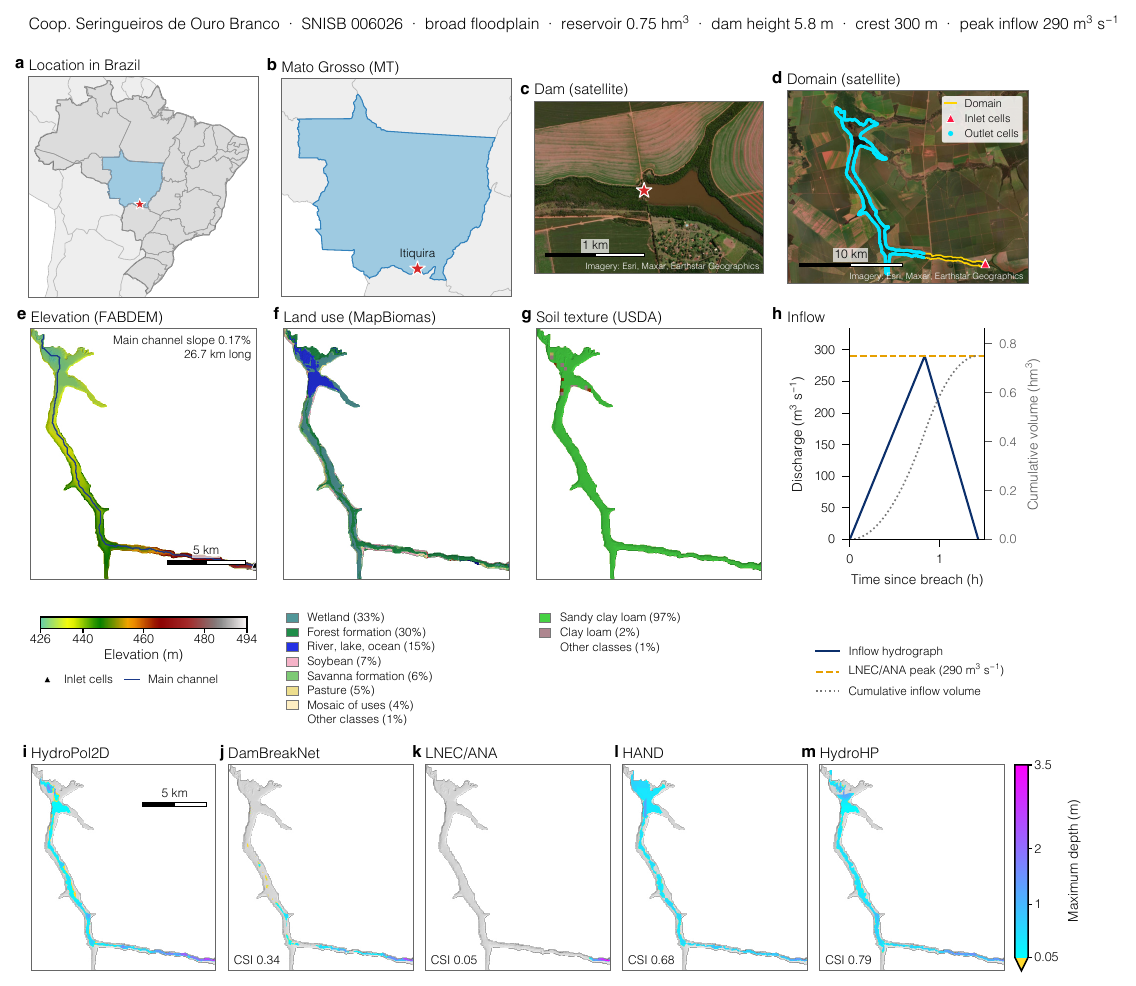}}
  \caption{Coop. Seringueiros de Ouro Branco (SNISB 006026) in Itiquira, Mato Grosso. Panels as described in Section~\ref{sec:supplementary-dam-panels}.}
\end{figure}
\clearpage

\begin{figure}[p]
  \centering
  \makebox[\textwidth][c]{\includegraphics[width=185mm,height=0.92\textheight,keepaspectratio]{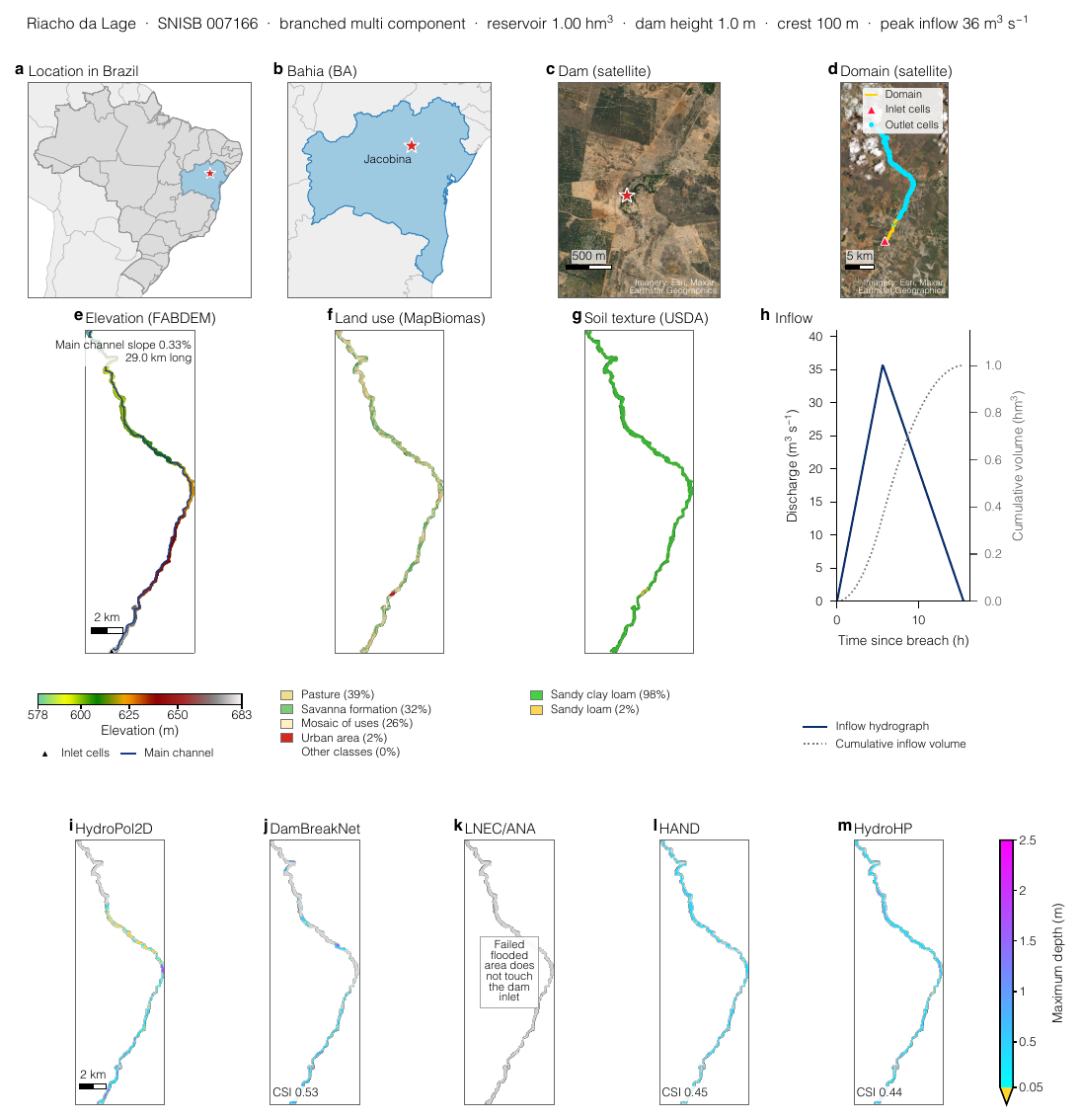}}
  \caption{Riacho da Lage (SNISB 007166) in Jacobina, Bahia. Panels as described in Section~\ref{sec:supplementary-dam-panels}. LNEC/ANA failed because its flooded area did not touch the dam inlet.}
\end{figure}
\clearpage

\begin{figure}[p]
  \centering
  \makebox[\textwidth][c]{\includegraphics[width=185mm,height=0.92\textheight,keepaspectratio]{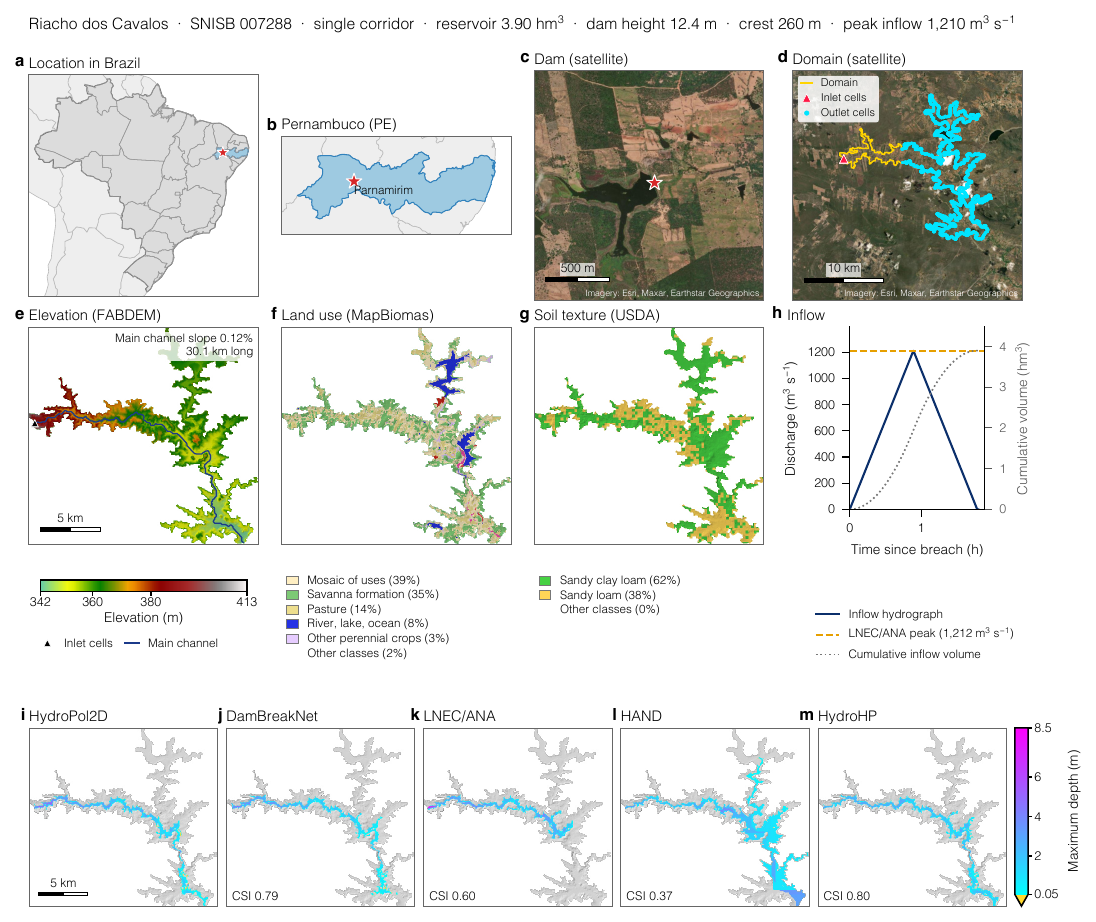}}
  \caption{Riacho dos Cavalos (SNISB 007288) in Parnamirim, Pernambuco. Panels as described in Section~\ref{sec:supplementary-dam-panels}.}
\end{figure}
\clearpage

\begin{figure}[p]
  \centering
  \makebox[\textwidth][c]{\includegraphics[width=185mm,height=0.92\textheight,keepaspectratio]{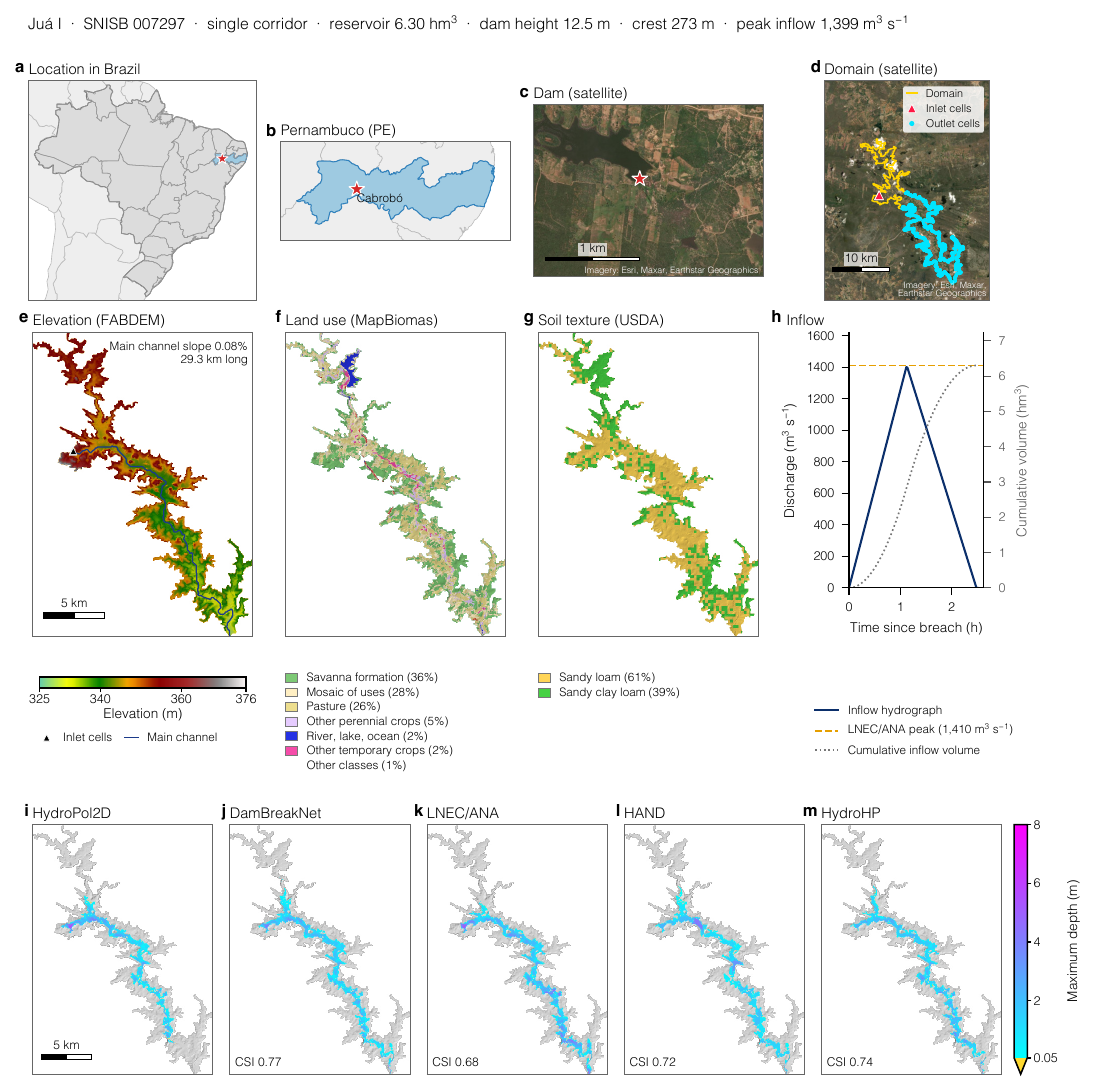}}
  \caption{Juá I (SNISB 007297) in Cabrobó, Pernambuco. Panels as described in Section~\ref{sec:supplementary-dam-panels}.}
\end{figure}
\clearpage

\begin{figure}[p]
  \centering
  \makebox[\textwidth][c]{\includegraphics[width=185mm,height=0.92\textheight,keepaspectratio]{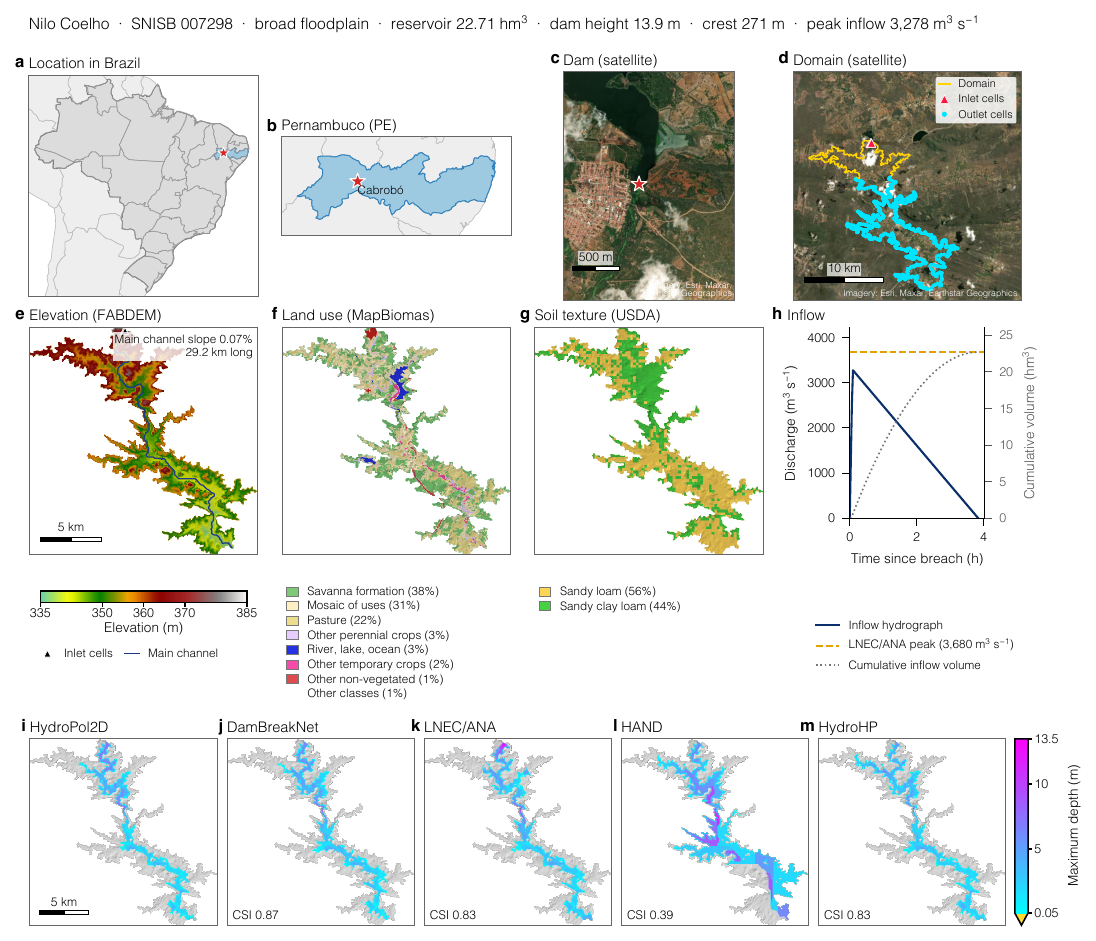}}
  \caption{Nilo Coelho (SNISB 007298) in Cabrobó, Pernambuco. Panels as described in Section~\ref{sec:supplementary-dam-panels}.}
\end{figure}
\clearpage

\begin{figure}[p]
  \centering
  \makebox[\textwidth][c]{\includegraphics[width=185mm,height=0.92\textheight,keepaspectratio]{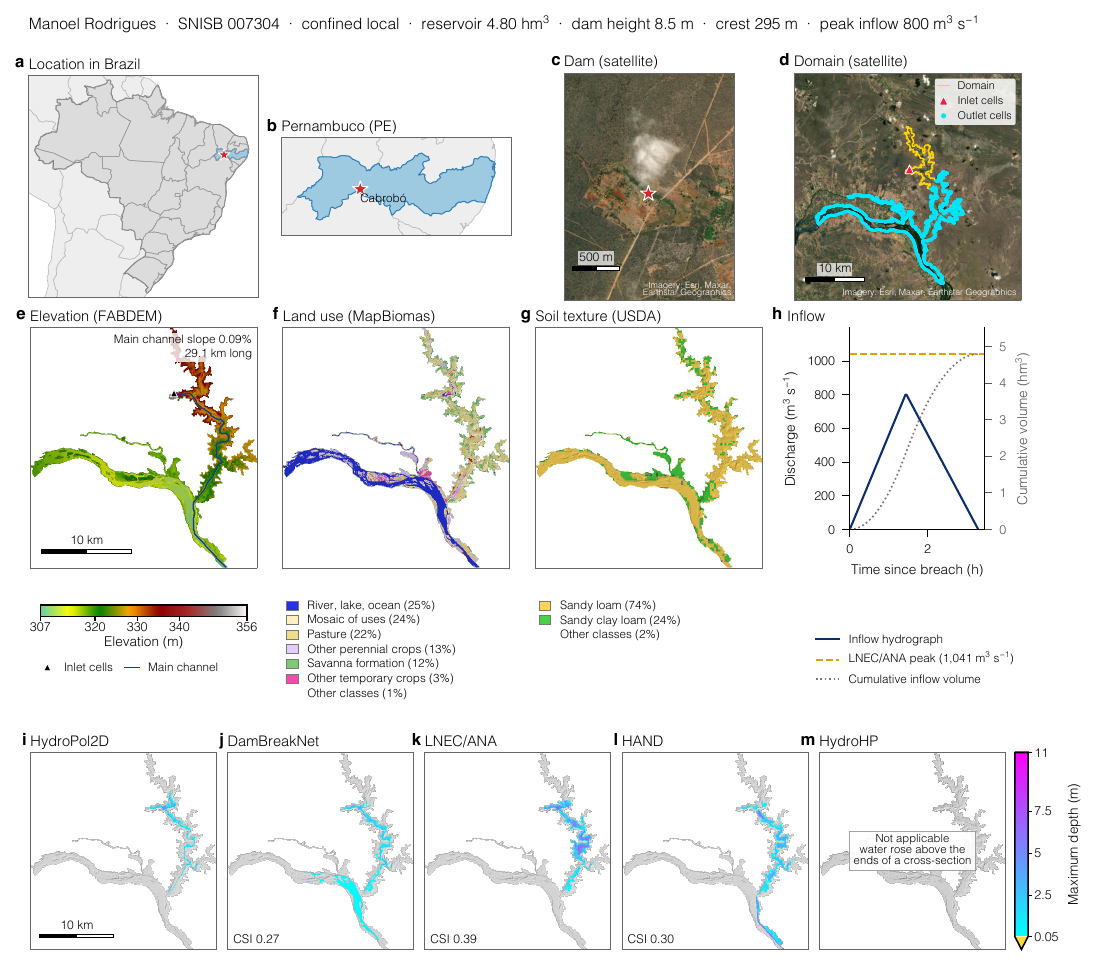}}
  \caption{Manoel Rodrigues (SNISB 007304) in Cabrobó, Pernambuco. Panels as described in Section~\ref{sec:supplementary-dam-panels}. HydroHP was not applicable because the water rose above the end of a cross-section.}
\end{figure}
\clearpage

\begin{figure}[p]
  \centering
  \makebox[\textwidth][c]{\includegraphics[width=185mm,height=0.92\textheight,keepaspectratio]{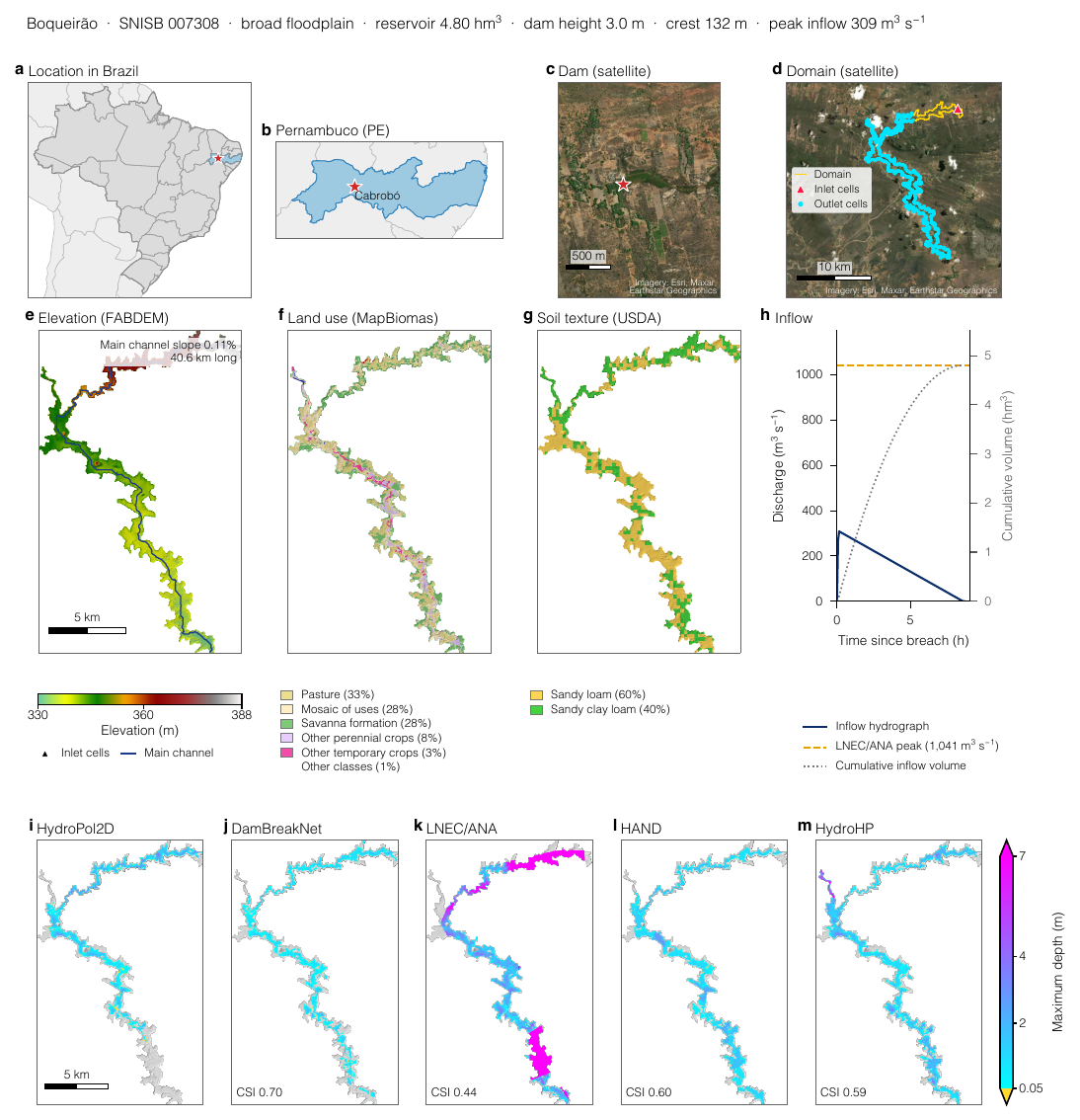}}
  \caption{Boqueirão (SNISB 007308) in Cabrobó, Pernambuco. Panels as described in Section~\ref{sec:supplementary-dam-panels}.}
\end{figure}
\clearpage

\begin{figure}[p]
  \centering
  \makebox[\textwidth][c]{\includegraphics[width=185mm,height=0.92\textheight,keepaspectratio]{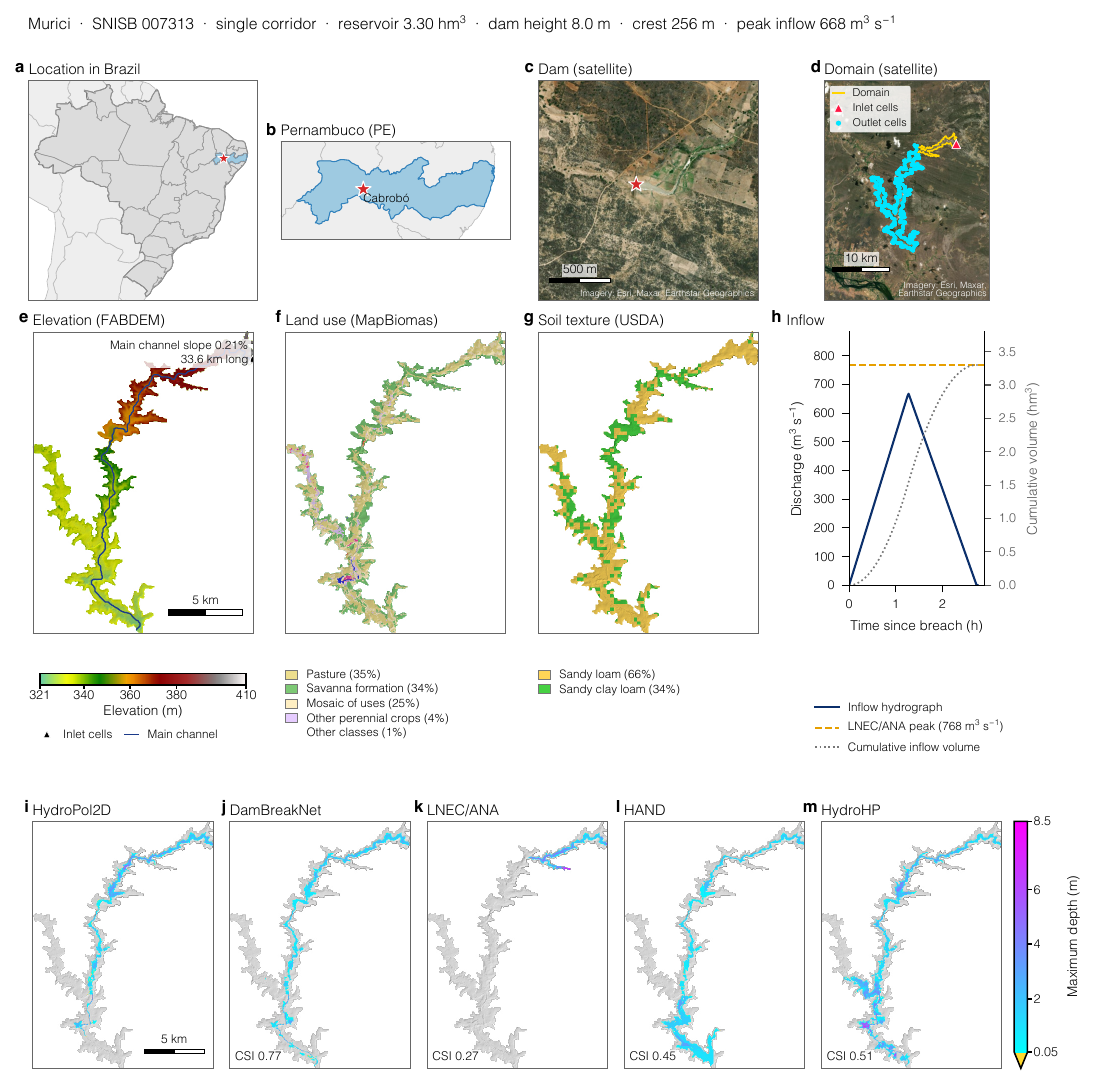}}
  \caption{Murici (SNISB 007313) in Cabrobó, Pernambuco. Panels as described in Section~\ref{sec:supplementary-dam-panels}.}
\end{figure}
\clearpage

\begin{figure}[p]
  \centering
  \makebox[\textwidth][c]{\includegraphics[width=185mm,height=0.92\textheight,keepaspectratio]{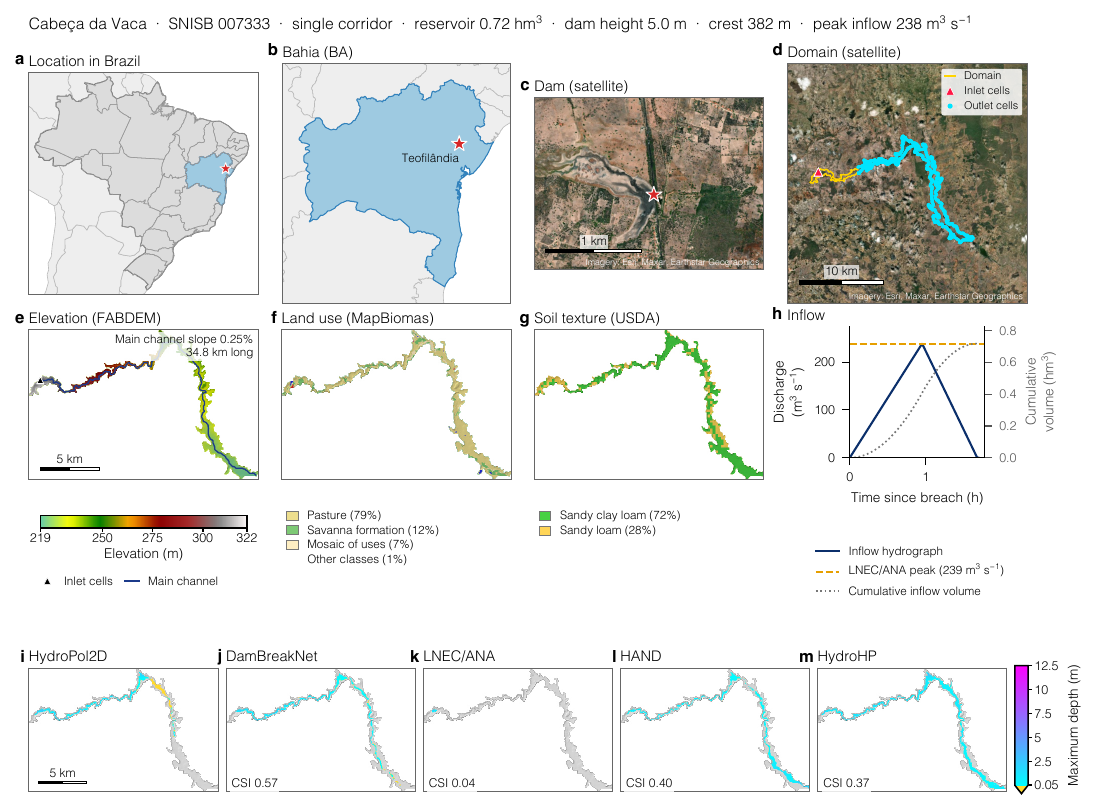}}
  \caption{Cabeça da Vaca (SNISB 007333) in Teofilândia, Bahia. Panels as described in Section~\ref{sec:supplementary-dam-panels}.}
\end{figure}
\clearpage

\begin{figure}[p]
  \centering
  \makebox[\textwidth][c]{\includegraphics[width=185mm,height=0.92\textheight,keepaspectratio]{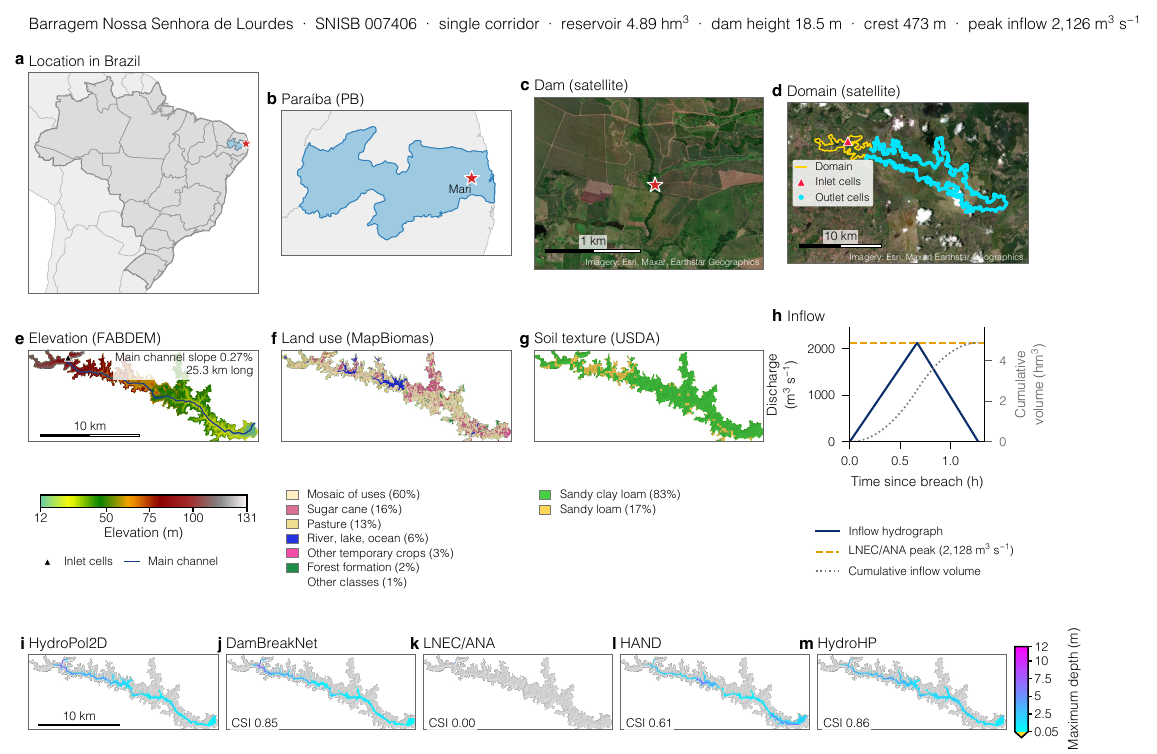}}
  \caption{Barragem Nossa Senhora de Lourdes (SNISB 007406) in Mari, Paraíba. Panels as described in Section~\ref{sec:supplementary-dam-panels}.}
\end{figure}
\clearpage

\begin{figure}[p]
  \centering
  \makebox[\textwidth][c]{\includegraphics[width=185mm,height=0.92\textheight,keepaspectratio]{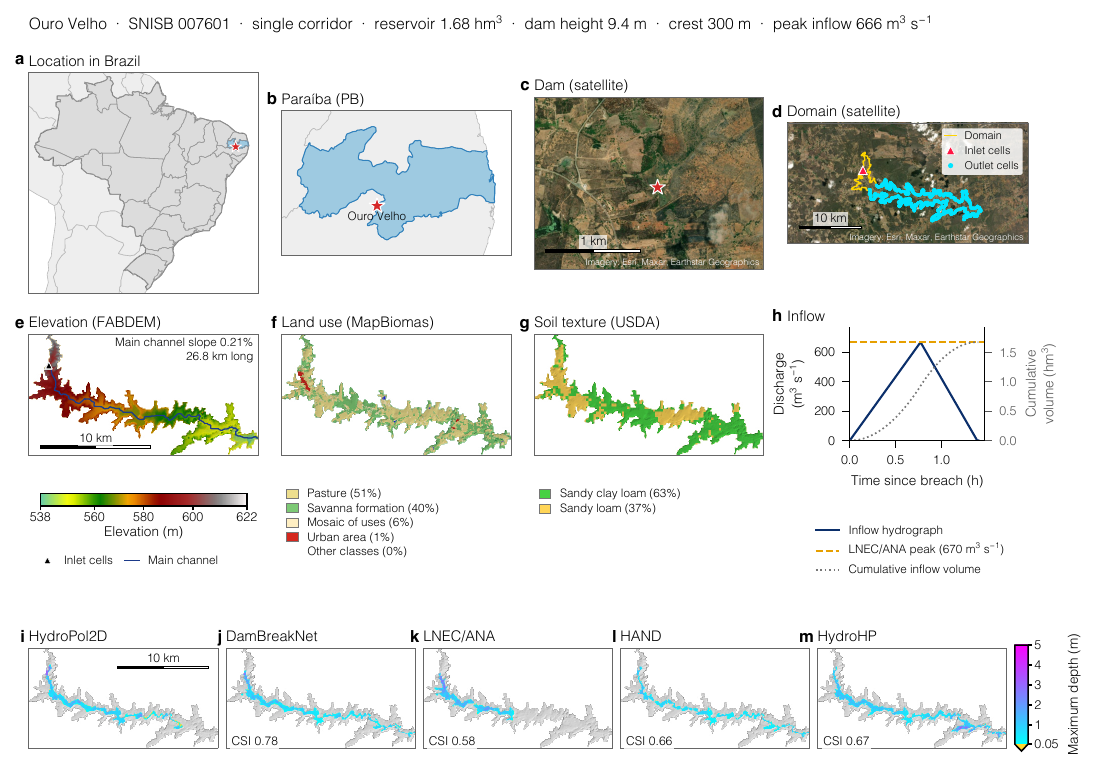}}
  \caption{Ouro Velho (SNISB 007601) in Ouro Velho, Paraíba. Panels as described in Section~\ref{sec:supplementary-dam-panels}.}
\end{figure}
\clearpage

\begin{figure}[p]
  \centering
  \makebox[\textwidth][c]{\includegraphics[width=185mm,height=0.92\textheight,keepaspectratio]{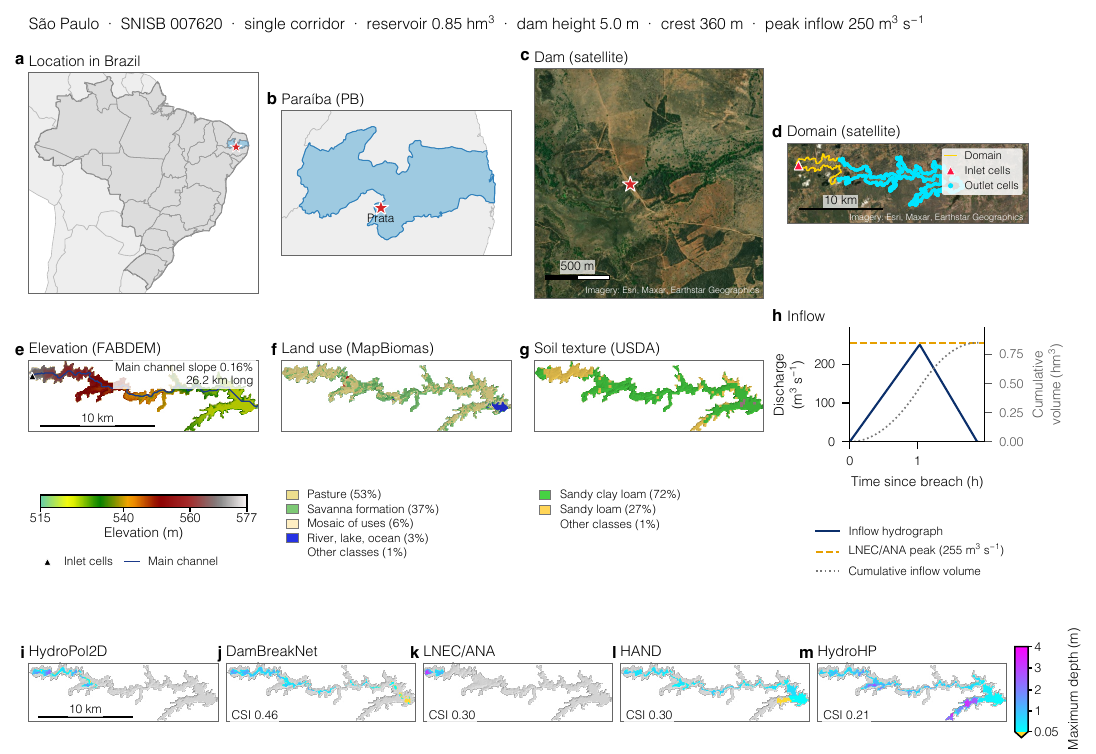}}
  \caption{São Paulo (SNISB 007620) in Prata, Paraíba. Panels as described in Section~\ref{sec:supplementary-dam-panels}.}
\end{figure}
\clearpage

\begin{figure}[p]
  \centering
  \makebox[\textwidth][c]{\includegraphics[width=185mm,height=0.92\textheight,keepaspectratio]{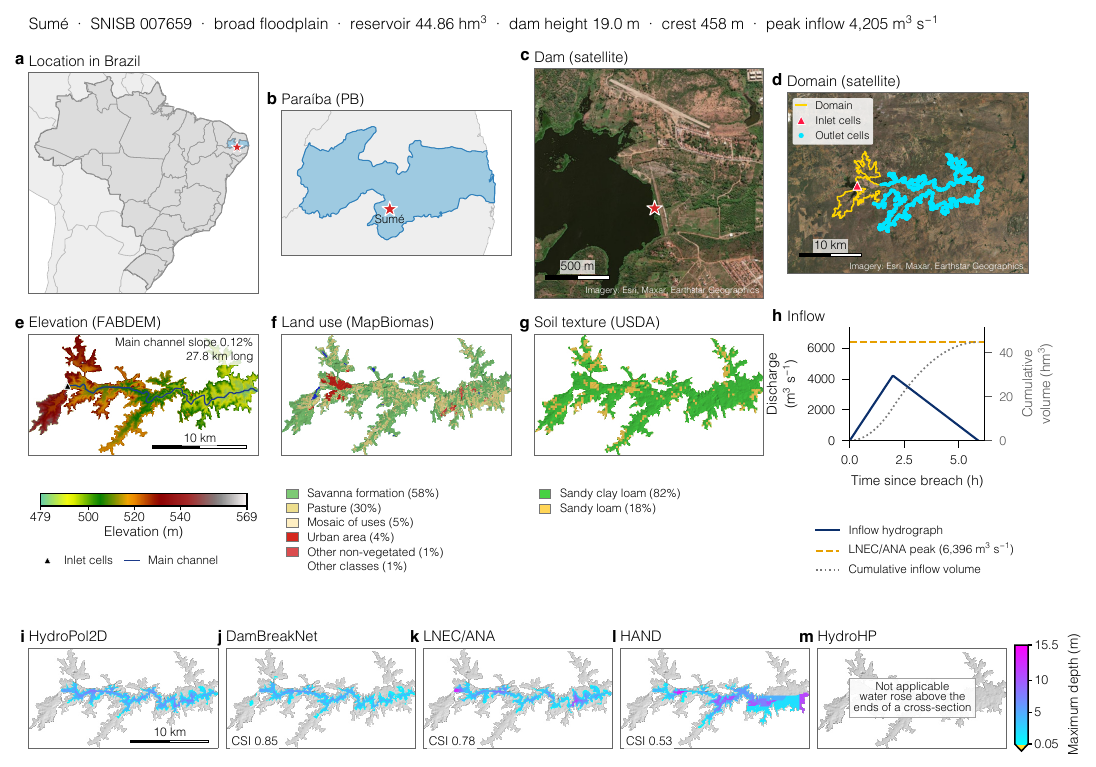}}
  \caption{Sumé (SNISB 007659) in Sumé, Paraíba. Panels as described in Section~\ref{sec:supplementary-dam-panels}. HydroHP was not applicable because the water rose above the end of a cross-section.}
\end{figure}
\clearpage

\begin{figure}[p]
  \centering
  \makebox[\textwidth][c]{\includegraphics[width=185mm,height=0.92\textheight,keepaspectratio]{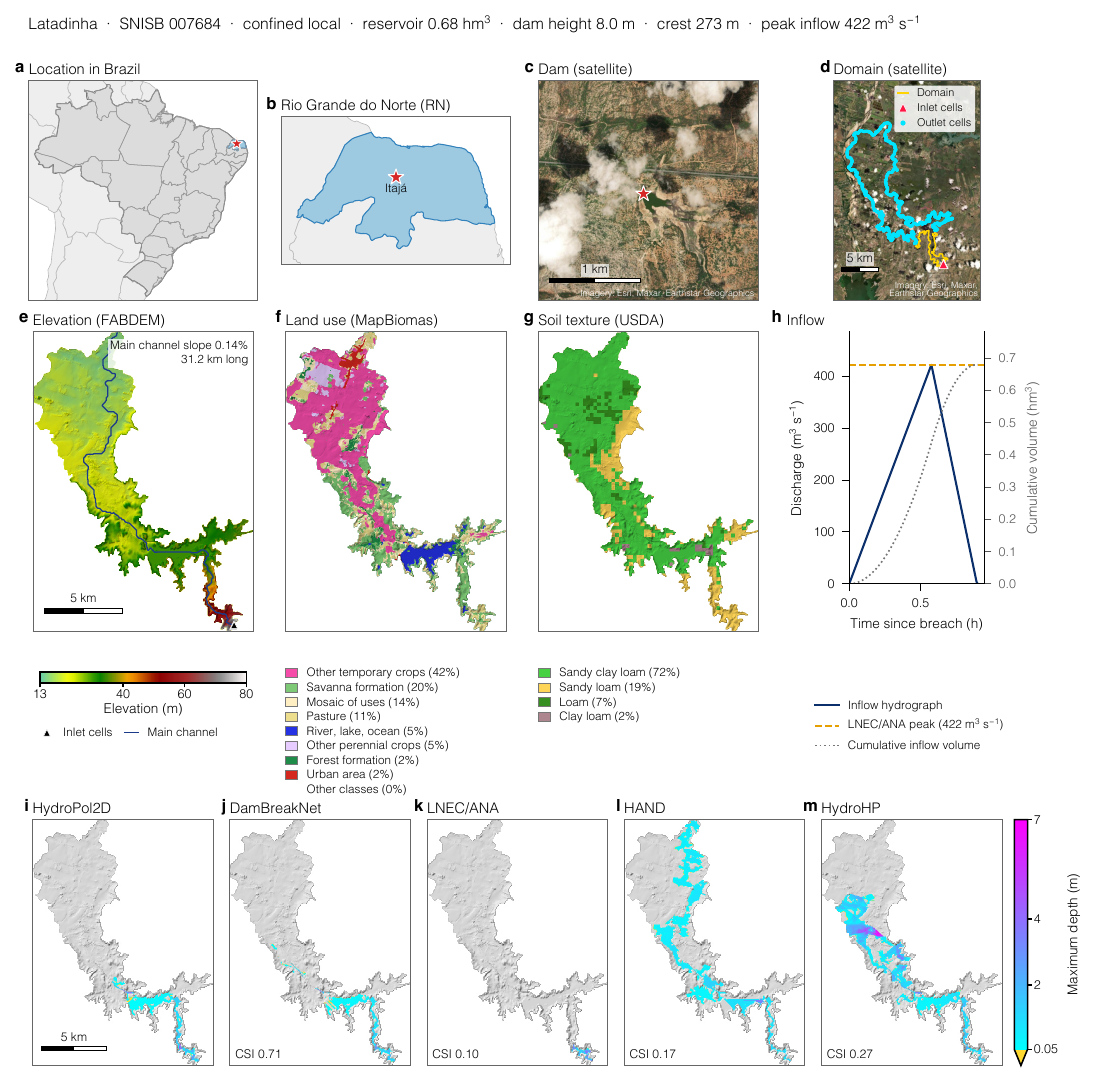}}
  \caption{Latadinha (SNISB 007684) in Itajá, Rio Grande do Norte. Panels as described in Section~\ref{sec:supplementary-dam-panels}.}
\end{figure}
\clearpage

\begin{figure}[p]
  \centering
  \makebox[\textwidth][c]{\includegraphics[width=185mm,height=0.92\textheight,keepaspectratio]{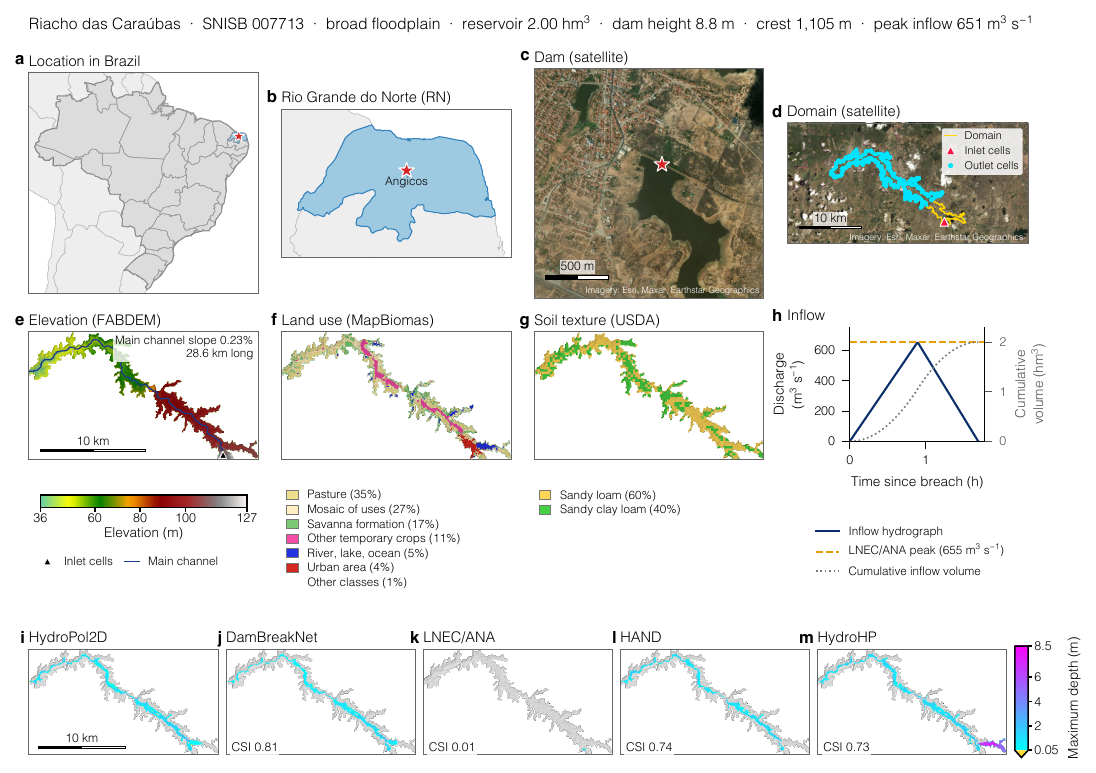}}
  \caption{Riacho das Caraúbas (SNISB 007713) in Angicos, Rio Grande do Norte. Panels as described in Section~\ref{sec:supplementary-dam-panels}.}
\end{figure}
\clearpage

\begin{figure}[p]
  \centering
  \makebox[\textwidth][c]{\includegraphics[width=185mm,height=0.92\textheight,keepaspectratio]{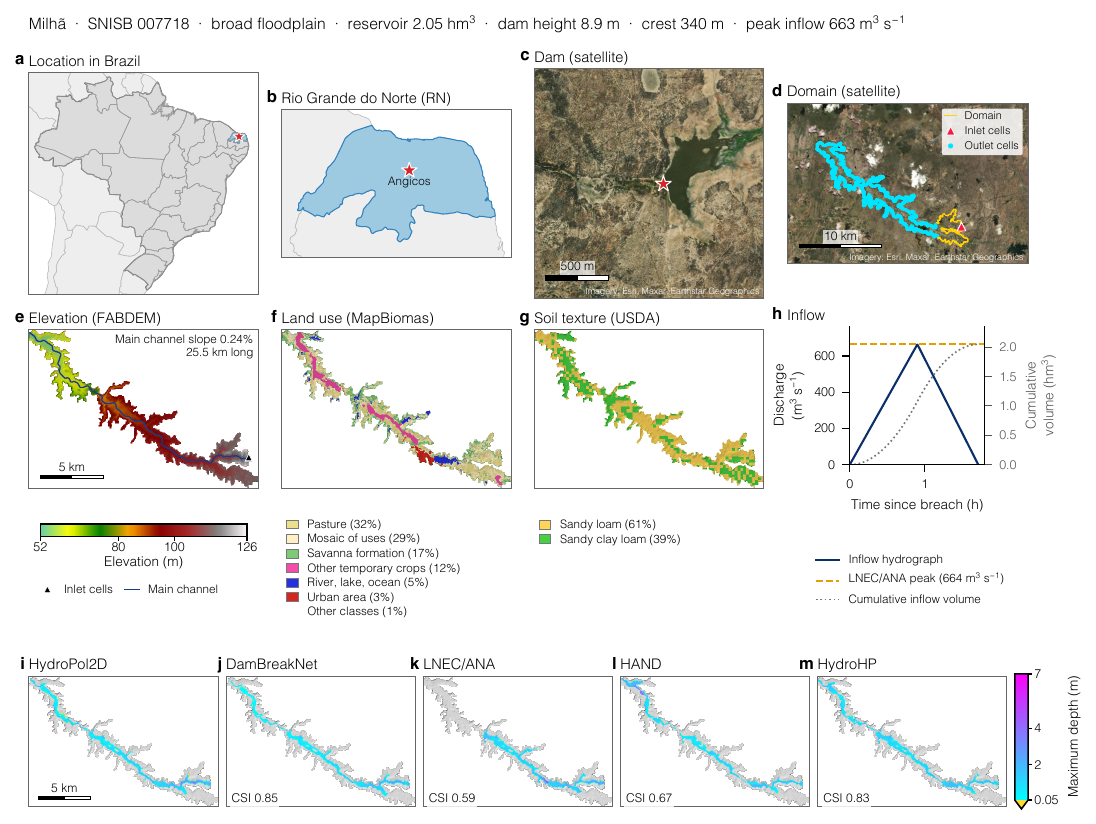}}
  \caption{Milhã (SNISB 007718) in Angicos, Rio Grande do Norte. Panels as described in Section~\ref{sec:supplementary-dam-panels}.}
\end{figure}
\clearpage

\begin{figure}[p]
  \centering
  \makebox[\textwidth][c]{\includegraphics[width=185mm,height=0.92\textheight,keepaspectratio]{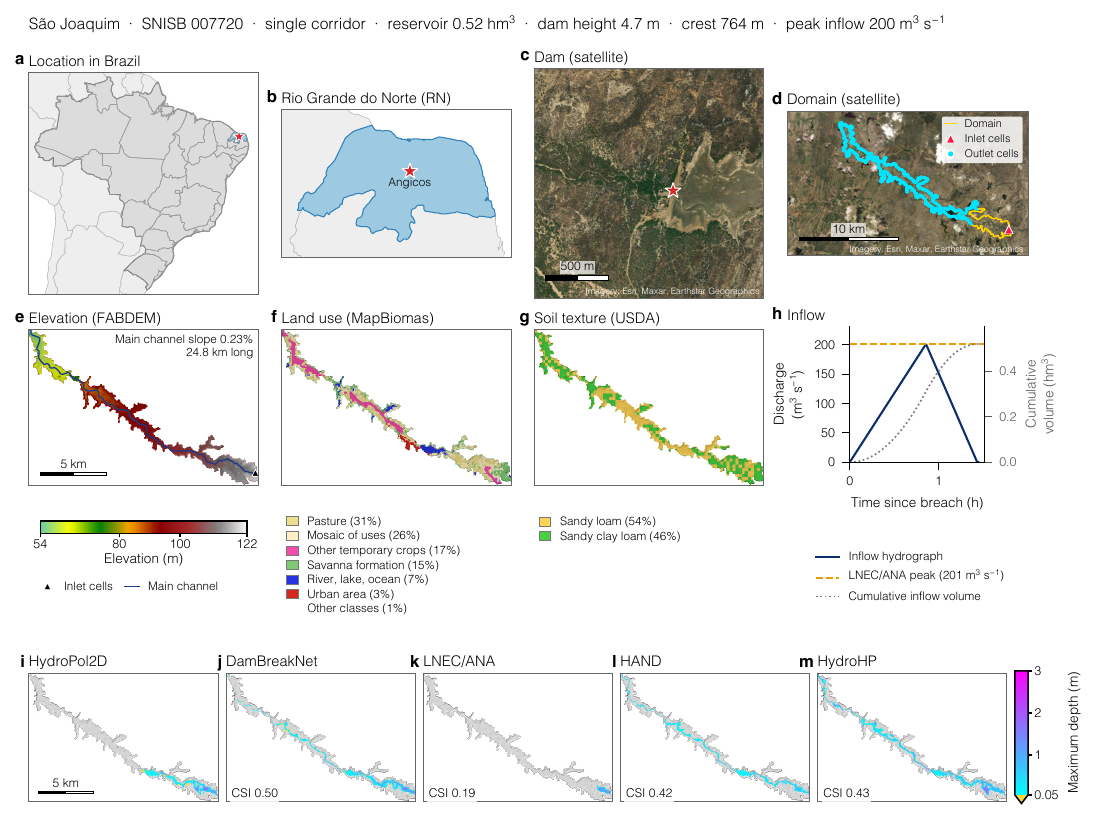}}
  \caption{São Joaquim (SNISB 007720) in Angicos, Rio Grande do Norte. Panels as described in Section~\ref{sec:supplementary-dam-panels}.}
\end{figure}
\clearpage

\begin{figure}[p]
  \centering
  \makebox[\textwidth][c]{\includegraphics[width=185mm,height=0.92\textheight,keepaspectratio]{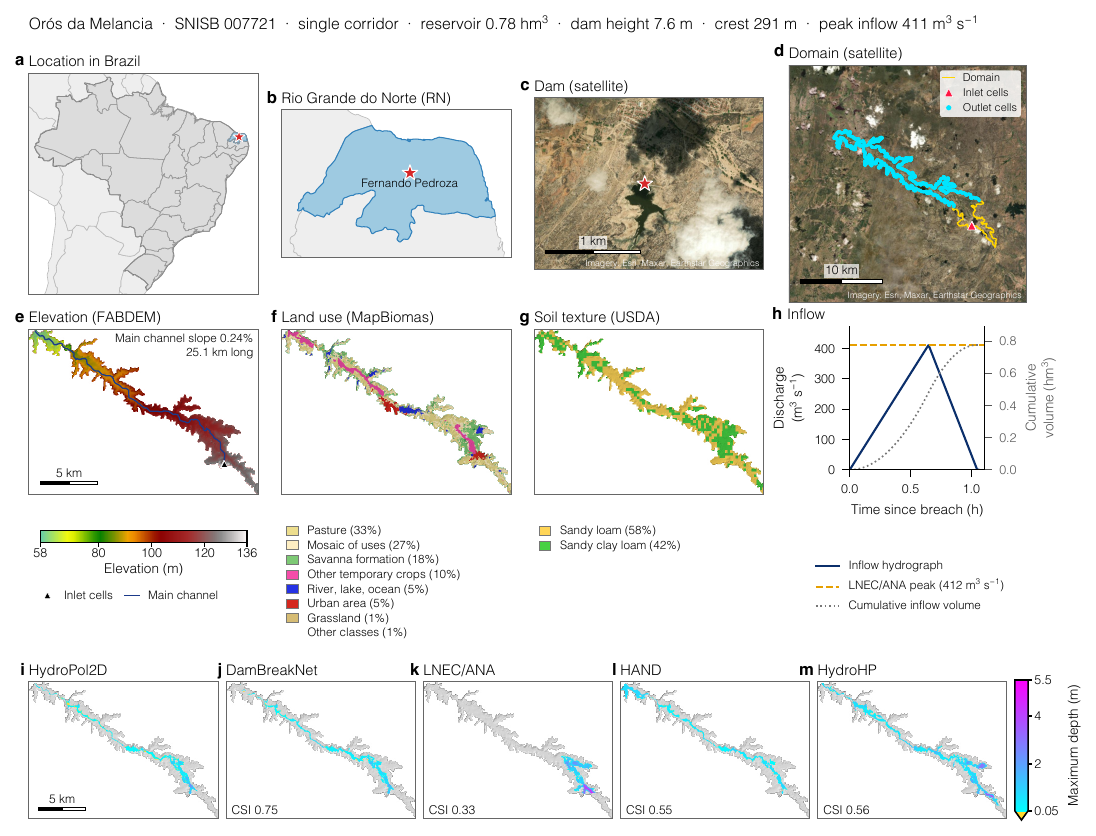}}
  \caption{Orós da Melancia (SNISB 007721) in Fernando Pedroza, Rio Grande do Norte. Panels as described in Section~\ref{sec:supplementary-dam-panels}.}
\end{figure}
\clearpage

\begin{figure}[p]
  \centering
  \makebox[\textwidth][c]{\includegraphics[width=185mm,height=0.92\textheight,keepaspectratio]{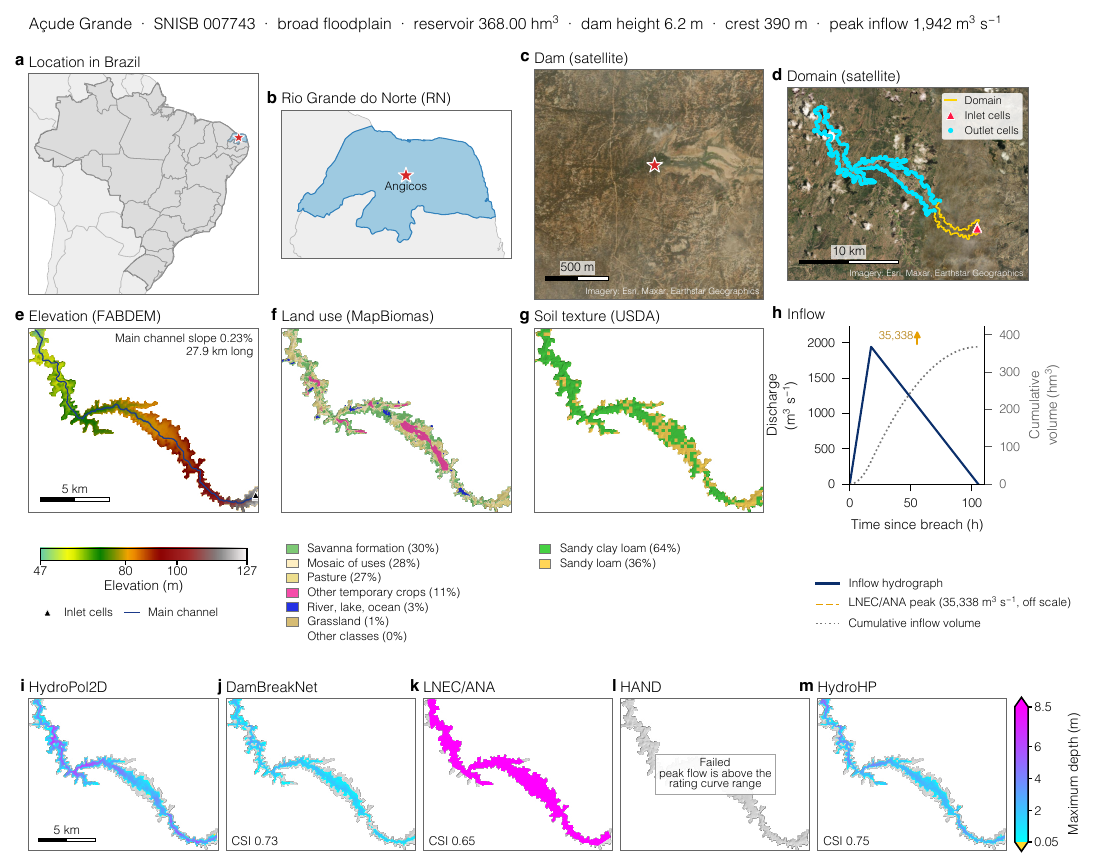}}
  \caption{Açude Grande (SNISB 007743) in Angicos, Rio Grande do Norte. Panels as described in Section~\ref{sec:supplementary-dam-panels}. HAND failed because the peak flow was above the range of its rating curve.}
\end{figure}
\clearpage

\begin{figure}[p]
  \centering
  \makebox[\textwidth][c]{\includegraphics[width=185mm,height=0.92\textheight,keepaspectratio]{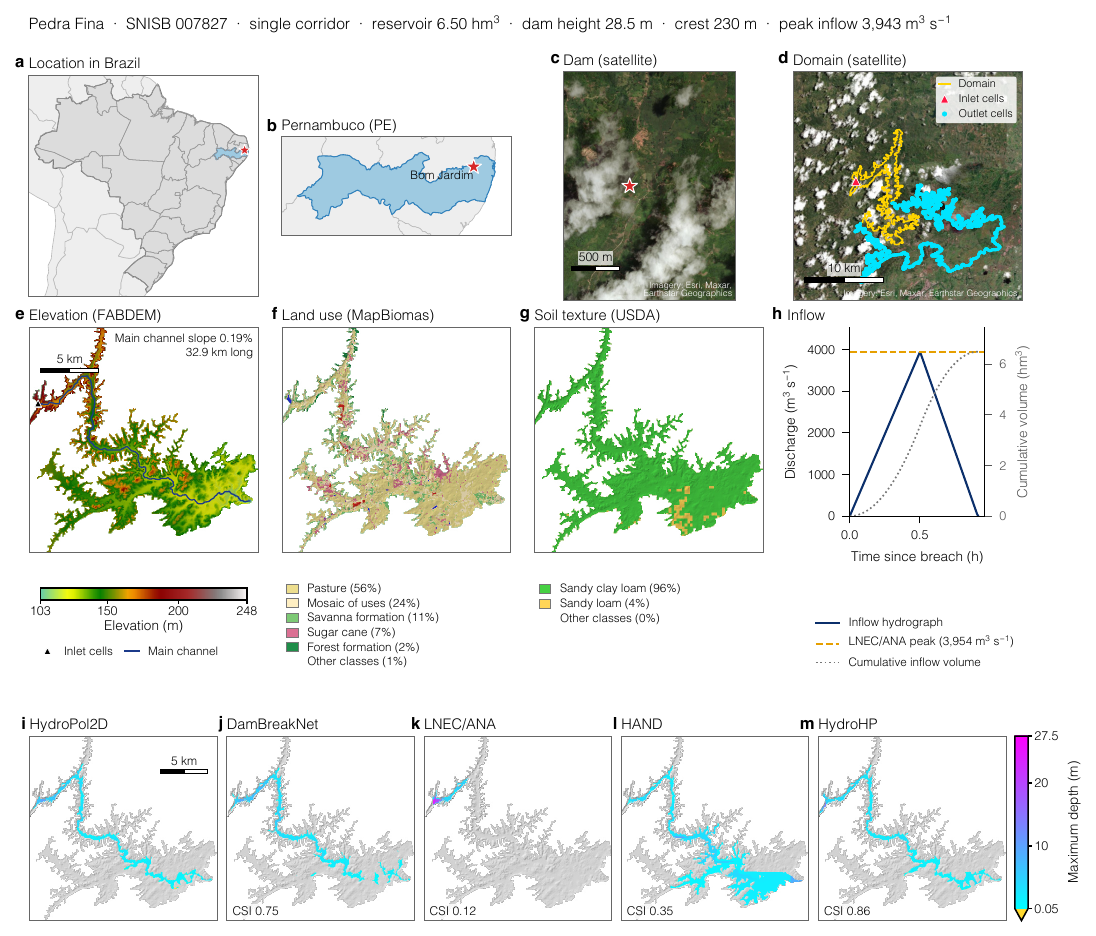}}
  \caption{Pedra Fina (SNISB 007827) in Bom Jardim, Pernambuco. Panels as described in Section~\ref{sec:supplementary-dam-panels}.}
\end{figure}
\clearpage

\begin{figure}[p]
  \centering
  \makebox[\textwidth][c]{\includegraphics[width=185mm,height=0.92\textheight,keepaspectratio]{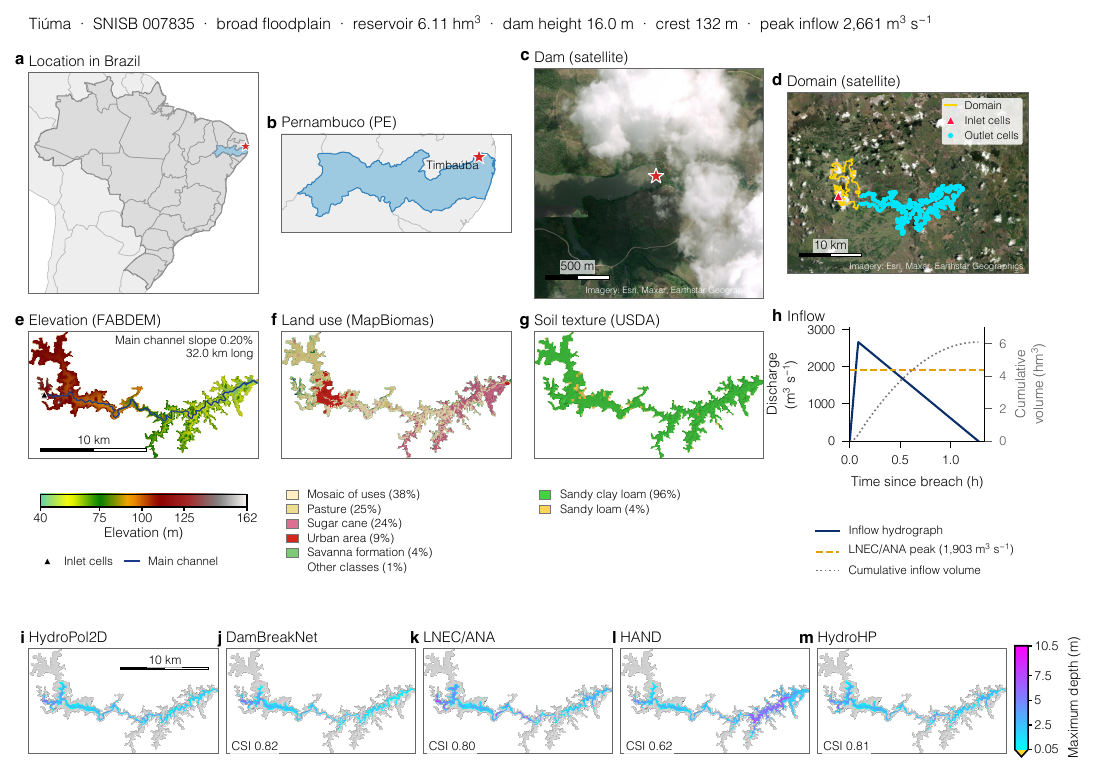}}
  \caption{Tiúma (SNISB 007835) in Timbaúba, Pernambuco. Panels as described in Section~\ref{sec:supplementary-dam-panels}.}
\end{figure}
\clearpage

\begin{figure}[p]
  \centering
  \makebox[\textwidth][c]{\includegraphics[width=185mm,height=0.92\textheight,keepaspectratio]{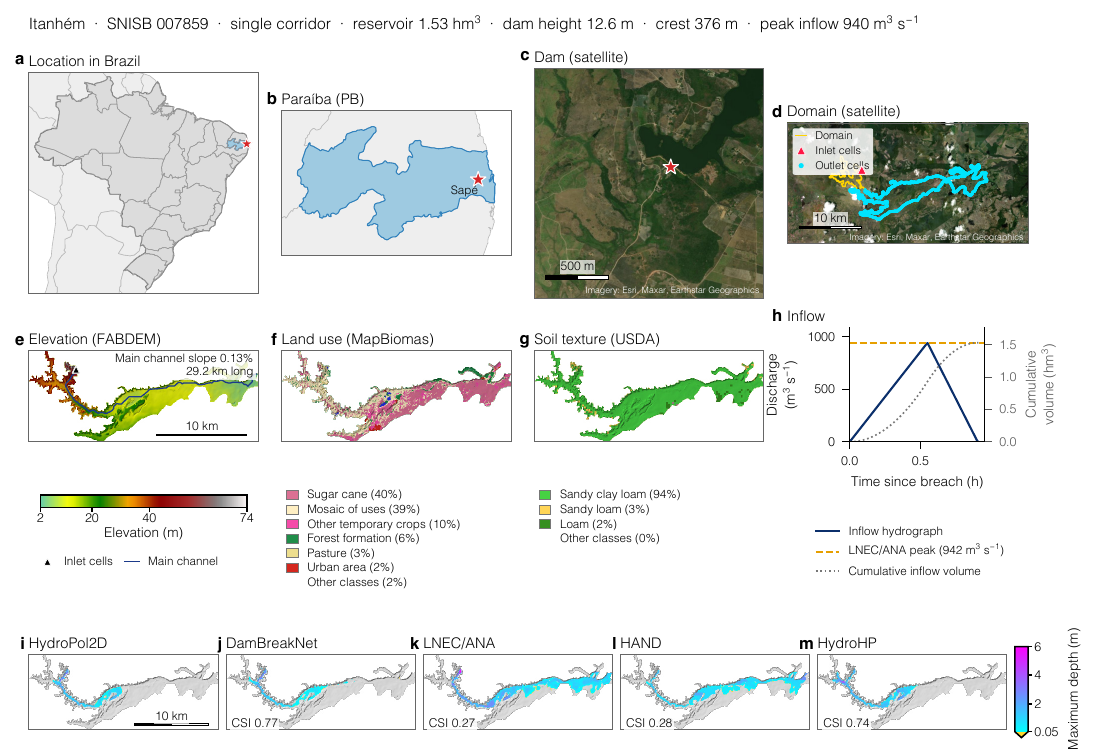}}
  \caption{Itanhém (SNISB 007859) in Sapé, Paraíba. Panels as described in Section~\ref{sec:supplementary-dam-panels}.}
\end{figure}
\clearpage

\begin{figure}[p]
  \centering
  \makebox[\textwidth][c]{\includegraphics[width=185mm,height=0.92\textheight,keepaspectratio]{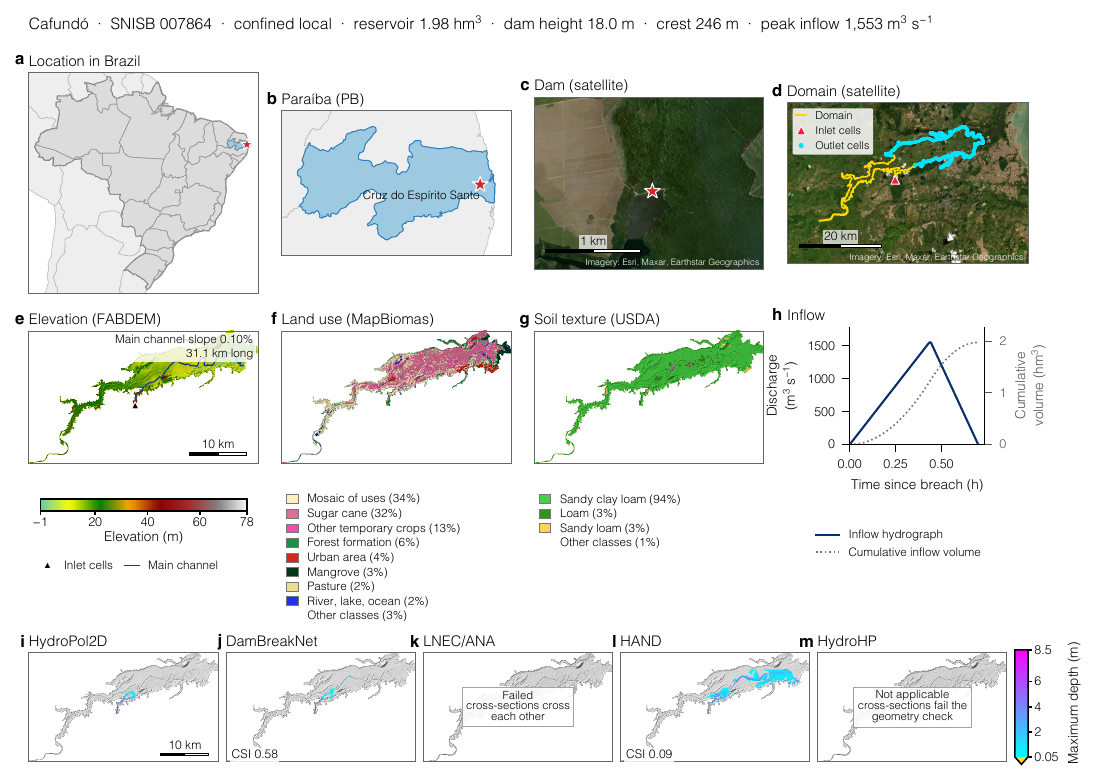}}
  \caption{Cafundó (SNISB 007864) in Cruz do Espírito Santo, Paraíba. Panels as described in Section~\ref{sec:supplementary-dam-panels}. LNEC/ANA failed because its cross-sections crossed each other at every tested rotation. HydroHP was not applicable because its cross-sections failed the geometry check.}
\end{figure}
\clearpage

\begin{figure}[p]
  \centering
  \makebox[\textwidth][c]{\includegraphics[width=185mm,height=0.92\textheight,keepaspectratio]{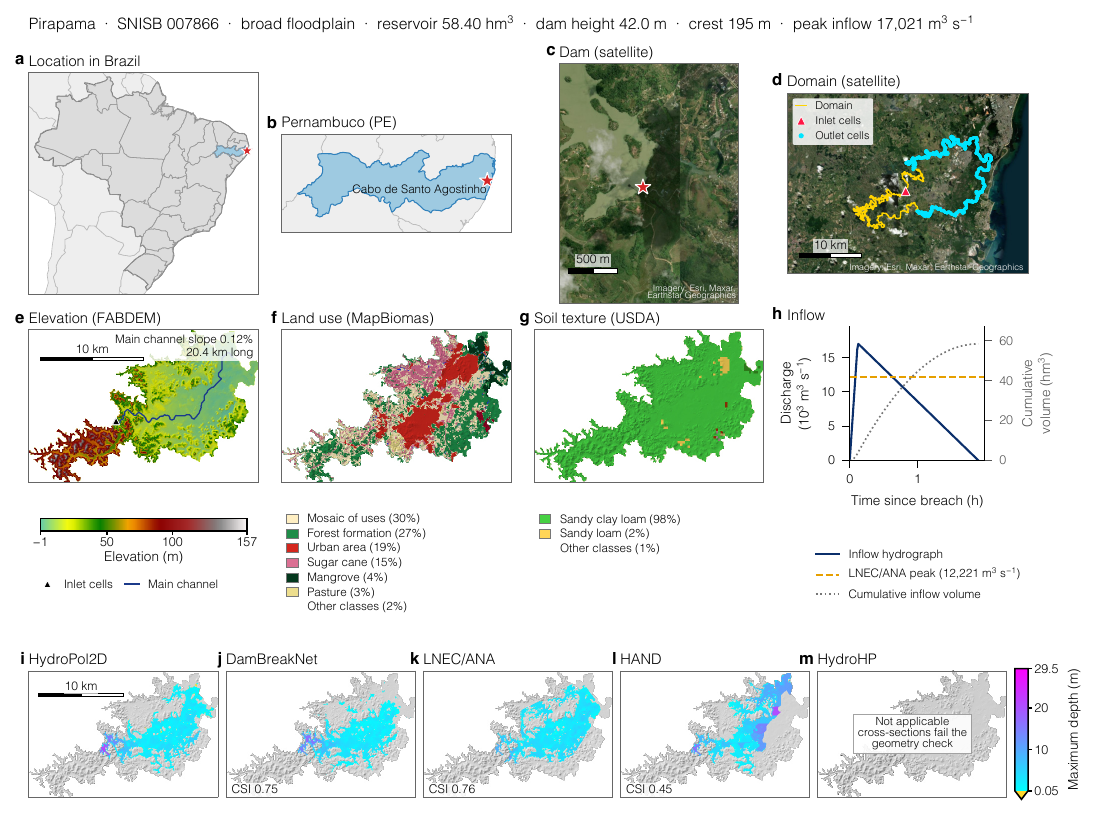}}
  \caption{Pirapama (SNISB 007866) in Cabo de Santo Agostinho, Pernambuco. Panels as described in Section~\ref{sec:supplementary-dam-panels}. HydroHP was not applicable because its cross-sections failed the geometry check.}
\end{figure}
\clearpage

\begin{figure}[p]
  \centering
  \makebox[\textwidth][c]{\includegraphics[width=185mm,height=0.92\textheight,keepaspectratio]{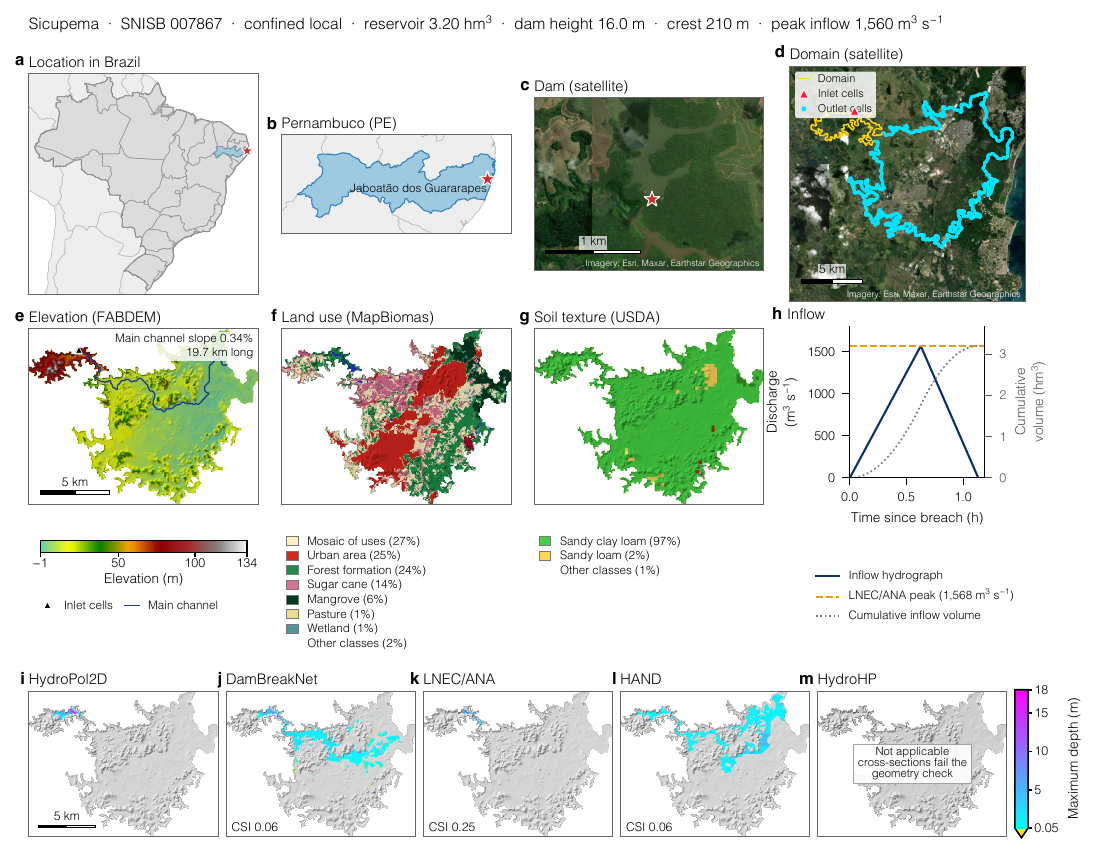}}
  \caption{Sicupema (SNISB 007867) in Jaboatão dos Guararapes, Pernambuco. Panels as described in Section~\ref{sec:supplementary-dam-panels}. HydroHP was not applicable because its cross-sections failed the geometry check.}
\end{figure}
\clearpage

\begin{figure}[p]
  \centering
  \makebox[\textwidth][c]{\includegraphics[width=185mm,height=0.92\textheight,keepaspectratio]{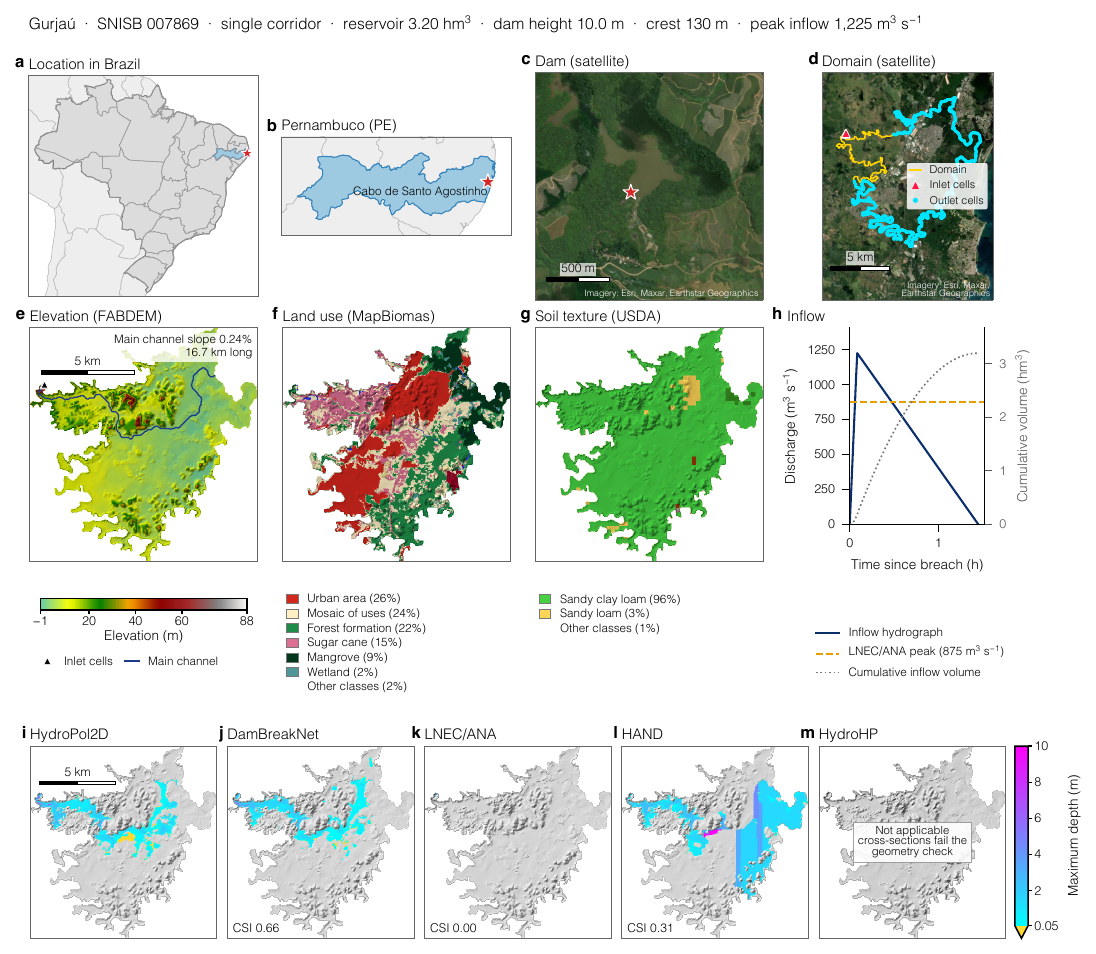}}
  \caption{Gurjaú (SNISB 007869) in Cabo de Santo Agostinho, Pernambuco. Panels as described in Section~\ref{sec:supplementary-dam-panels}. HydroHP was not applicable because its cross-sections failed the geometry check.}
\end{figure}
\clearpage

\begin{figure}[p]
  \centering
  \makebox[\textwidth][c]{\includegraphics[width=185mm,height=0.92\textheight,keepaspectratio]{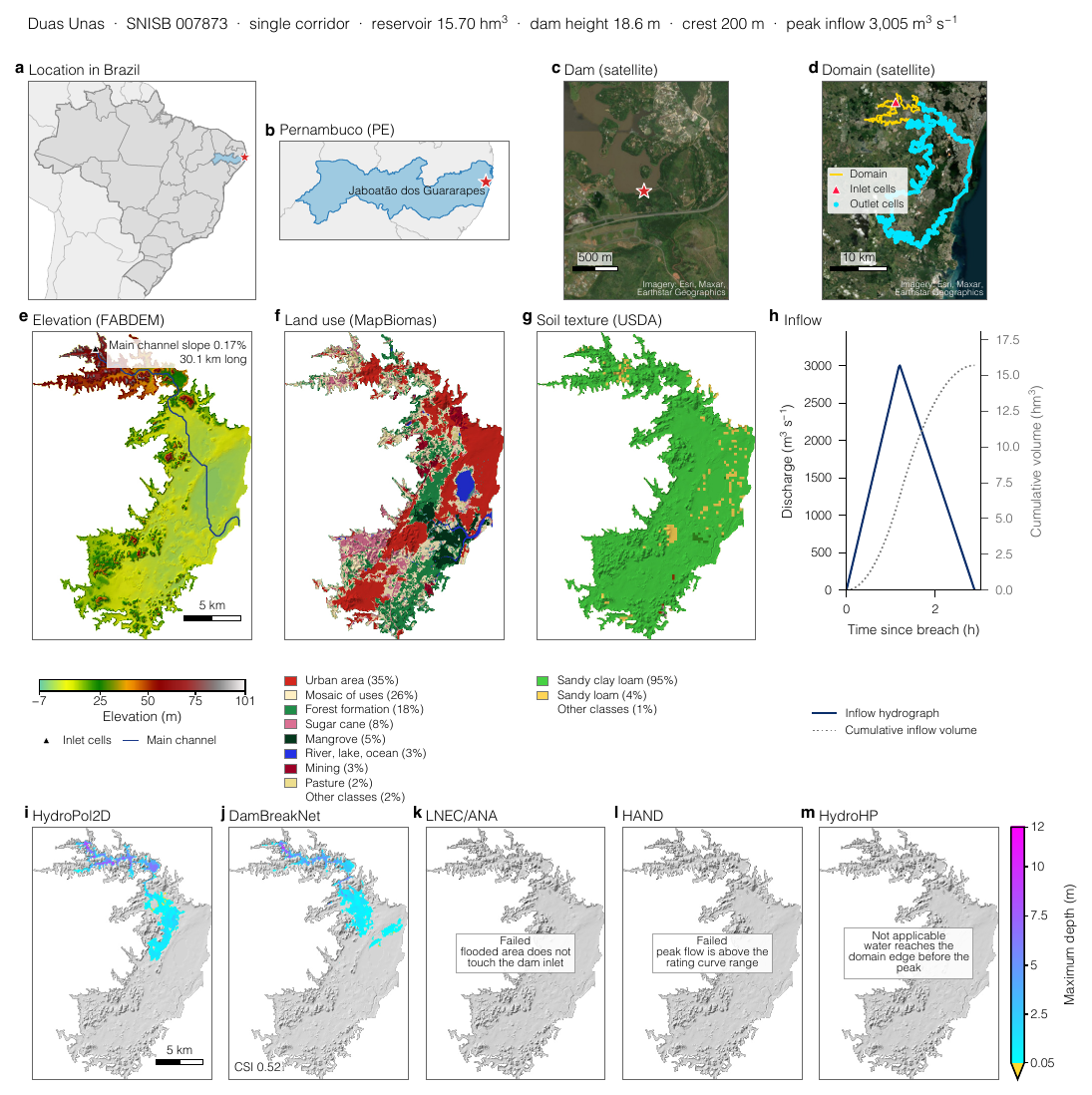}}
  \caption{Duas Unas (SNISB 007873) in Jaboatão dos Guararapes, Pernambuco. Panels as described in Section~\ref{sec:supplementary-dam-panels}. LNEC/ANA failed because its flooded area did not touch the dam inlet. HAND failed because the peak flow was above the range of its rating curve. HydroHP was not applicable because the water connected to the channel reached the domain edge before its cross-sections could carry the peak.}
\end{figure}
\clearpage

\begin{figure}[p]
  \centering
  \makebox[\textwidth][c]{\includegraphics[width=185mm,height=0.92\textheight,keepaspectratio]{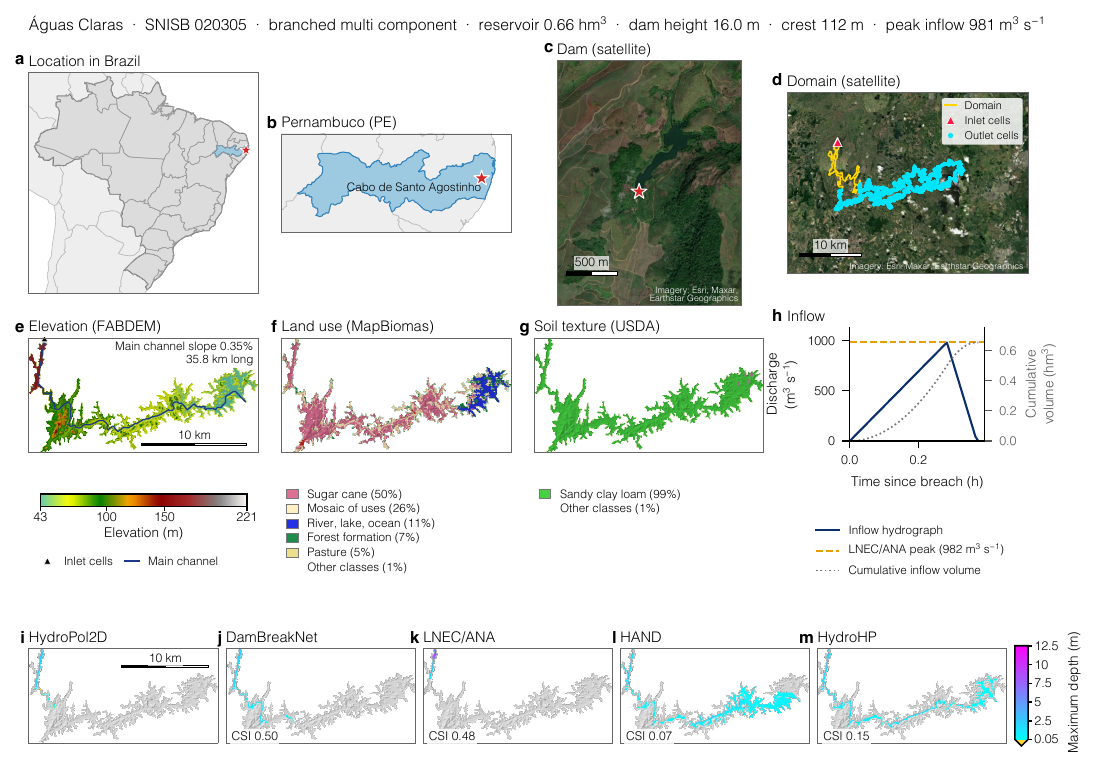}}
  \caption{Águas Claras (SNISB 020305) in Cabo de Santo Agostinho, Pernambuco. Panels as described in Section~\ref{sec:supplementary-dam-panels}.}
\end{figure}
\clearpage

\clearpage

\section{Map-quality flags}
\label{sec:supplementary-map-quality}

\paragraph{Flag rules.}
Three map-quality flags were applied to every method, with thresholds fixed
before the comparison. A map was flagged as overpredicted when $B\geq2.0$ or
$\mathrm{FAR}\geq0.65$ at 0.05~m. It was flagged as underpredicted when
$B\leq0.70$ or $\mathrm{POD}\leq0.50$ at 0.05~m. It was flagged as fragmented
when less than half of its wet area was connected to the source or when it had
at least 15 separate wet pieces. The first two flags need the reference and
describe the errors on the test dams. The fragmentation flag does not, so it
can warn a user about the map of a new dam. A DamBreakNet map was flagged when
a rule held in at least two of its three seeds.

\paragraph{Groups of dams.}
Groups were defined only by the inflow, terrain, and HydroPol2D response,
never by the error of a method. We classed the inflow by the release time
$V/Q_p$, the time needed to release the reservoir volume at the peak flow. The
inflow classes were applied in priority order. A dam was low head or slow
release when $H<3$~m, $Q_p<100$~m$^3$~s$^{-1}$, or $V/Q_p\geq6$~h. It was fast
release when $V/Q_p\leq2$~h, and intermediate otherwise. The HydroPol2D flood
at 0.05~m was also classed in priority order. It was branched when it had at
least three wet pieces and the largest held less than 85\% of the wet cells. It
was a broad floodplain when it covered at least 20\% of the domain and reached
at least 40\% of the domain span from the inlet. It was confined local when it
covered at most 8\% of the domain or reached at most 25\% of the span. It was a
single corridor otherwise. We related the flags to continuous terrain
descriptors only with Spearman correlations, sample sizes, and Holm-adjusted
$p$-values. We read them as associations, not as causes.

\paragraph{Flags by method.}
Table~\ref{tab:map-quality} counts the flags on the 34 test dams. LNEC/ANA
mostly missed part of the flood, with 16 underpredicted maps. HAND and HydroHP
spread water too widely, with 14 overpredicted maps for HAND and 9 for HydroHP.
Most flagged DamBreakNet maps were fragmented, with 22 of the 23 split into
separate wet patches. The baselines keep only water connected to the dam, so
none of their maps was fragmented. DamBreakNet had a map that was produced and
not flagged on 11 of the 34 test dams, LNEC/ANA on 13, and HAND and HydroHP on
18 each. The flags fell on different dams. Twenty-five of the 34 test dams had
an unflagged map from at least one method, but only four had one from all
four. Of the 12 test dams in the steepest slope class (the steepest quarter of
the external dams), 9 had a flagged DamBreakNet map. Figure~S31 shows a
fragmented DamBreakNet map on Gurjaú.

\begin{table}[!htbp]
  \caption{Map-quality flags on the 34 test dams. The same three rules were
  applied to every method. Over- and underprediction use the 0.05~m extent
  against HydroPol2D, and fragmentation is counted on the whole wet area. A
  DamBreakNet map was flagged when a rule held in at least two of its three
  seeds. A map can carry more than one flag. Missing maps are failed runs
  (LNEC/ANA and HAND) or dams outside the range of HydroHP.
  Table~\ref{tab:supp-map-quality} gives the flags of every dam.}
  \label{tab:map-quality}
  \centering
  \small
  \begin{tabular}{@{}lcccccc@{}}
    \toprule
    Method & Maps & Over- & Under- & Frag- & Any & Unflagged \\
           & produced & prediction & prediction & mented & flag & maps \\
    \midrule
    DamBreakNet & 34 & 5 & 2 & 22 & 23 & 11 \\
    LNEC/ANA & 31 & 2 & 16 & 0 & 18 & 13 \\
    HAND & 32 & 14 & 0 & 0 & 14 & 18 \\
    HydroHP & 27 & 9 & 0 & 0 & 9 & 18 \\
    \bottomrule
  \end{tabular}
\end{table}

\paragraph{Flags by dam.}

Table~\ref{tab:supp-map-quality} lists the map-quality flags of every test dam
for the four methods.
O marks overprediction, U underprediction, and F fragmentation. ok marks a map
with no flag, no map a failed run, and n/a a dam outside the range of HydroHP.

Fragmentation is counted on the whole wet area of each map. On the 0.05~m
extent, a water path shallower than 0.05~m splits connected water. Counting
the pieces of the baseline maps on this extent instead gives fragmented counts
of 22 for DamBreakNet, 1 for LNEC/ANA, 0 for HAND, and 0 for HydroHP.
On the whole wet area they are 22 for DamBreakNet, 0 for LNEC/ANA, 0 for HAND, and 0 for HydroHP. The only flag that changed was LNEC/ANA on Canguengo.

Counted on its whole wet area, the HydroPol2D map formed one piece on every test dam. Counted on its 0.05~m extent,
it formed more than one piece on 22 dams and up to 25 pieces. Every LNEC/ANA, HAND,
and HydroHP map formed one piece connected to the dam.

The baselines keep only water connected to the dam, and DamBreakNet does not.
As a sensitivity test, we applied the same filter to the DamBreakNet maps. We
kept only the wet pieces that touch the dam under the rule above and scored the
maps again. The filter uses only the DamBreakNet map. It removed
18\% of the DamBreakNet wet cells. Of the removed cells,
43\% were wet in HydroPol2D at 0.05~m, so the separate patches were partly
real water. The median CSI at 0.05~m changed from 0.70 to 0.69. CSI rose on
20 dams and fell on 14. On the 22 dams with fragmented maps, it rose from
0.58 to 0.65. The largest losses came from maps whose water was mostly not
connected to the dam, so the filter removed most of it, at least 99\% of the
flood on three seed maps. The filter changed the median CSI difference of DamBreakNet against HydroHP by less than 0.01, and lowered it by 0.02 against LNEC/ANA, and raised it by 0.04 against HAND.
We therefore report the unfiltered maps as the main result.

We also scored the DamBreakNet extent as depth of at least 0.05~m instead of
its wet mask. Its CSI changed by a median of less than 0.001 per dam and by at most 0.09.

DamBreakNet maps were flagged mostly on dams the model had not seen. Flagged maps
fell on 2 of the 382 training dams, 16 of the 34 validation dams, and 23 of the 34 test dams.
On the test dams, 22 flagged maps were fragmented. Flags were most common on
steep terrain. The slope classes are those of the external analysis, where
steep means the steepest quarter of the external dams.
Of the 12 steep test dams, 9 had a flagged map, and 8 of these were
fragmented. By comparison, 11 of 17 dams with moderate slopes and 3 of 5 with gentle slopes had a flagged map.
Reservoir volume showed no consistent pattern. Among test dams, flags were
similar in the two volume bands, with 8 of 10 flagged below 1~hm$^3$ and 15 of 24 above.
Among validation dams, the smaller reservoirs were flagged more often, with
6 of 10 against 10 of 24.
These counts are small, and we report them as descriptions, not tests.

\begin{table}[!htbp]
  \caption{Map-quality flags of each test dam, ordered by SNISB code.}
  \label{tab:supp-map-quality}
  \centering
  \footnotesize
  \setlength{\tabcolsep}{4pt}
  \begin{tabular}{@{}p{4.3cm}lllcccc@{}}
    \toprule
    Dam & SNISB & Terrain & $V$ (hm$^3$) & DamBreakNet & LNEC/ANA & HAND & HydroHP \\
    \midrule
    Camará & 003950 & steep & $<1$ & O & ok & O & O \\
    Pau Amarelo & 003952 & steep & $\geq1$ & F & U & O & O \\
    Zumbi & 003958 & steep & $\geq1$ & F & U & ok & ok \\
    Maranhão & 003959 & steep & $<1$ & ok & ok & O & ok \\
    Cabaçu & 004065 & steep & $\geq1$ & OF & ok & O & O \\
    Coop. Seringueiros de Ouro Branco & 006026 & moderate & $<1$ & UF & U & ok & ok \\
    Riacho da Lage & 007166 & steep & $\geq1$ & ok & no map & ok & ok \\
    Riacho dos Cavalos & 007288 & moderate & $\geq1$ & F & ok & O & ok \\
    Juá I & 007297 & moderate & $\geq1$ & F & ok & ok & ok \\
    Nilo Coelho & 007298 & moderate & $\geq1$ & ok & ok & ok & ok \\
    Manoel Rodrigues & 007304 & moderate & $\geq1$ & OF & O & O & n/a \\
    Boqueirão & 007308 & moderate & $\geq1$ & F & ok & ok & ok \\
    Murici & 007313 & gentle & $\geq1$ & ok & U & ok & ok \\
    Cabeça da Vaca & 007333 & moderate & $<1$ & ok & U & ok & O \\
    Barragem Nossa Senhora de Lourdes & 007406 & moderate & $\geq1$ & ok & U & ok & ok \\
    Ouro Velho & 007601 & moderate & $\geq1$ & ok & ok & ok & ok \\
    São Paulo & 007620 & moderate & $<1$ & F & U & O & O \\
    Sumé & 007659 & moderate & $\geq1$ & ok & ok & ok & n/a \\
    Latadinha & 007684 & gentle & $<1$ & F & U & O & O \\
    Riacho das Caraúbas & 007713 & moderate & $\geq1$ & ok & U & ok & ok \\
    Milhã & 007718 & gentle & $\geq1$ & ok & ok & ok & ok \\
    São Joaquim & 007720 & gentle & $<1$ & F & U & ok & O \\
    Orós da Melancia & 007721 & gentle & $<1$ & F & U & ok & ok \\
    Açude Grande & 007743 & moderate & $\geq1$ & F & ok & no map & ok \\
    Pedra Fina & 007827 & steep & $\geq1$ & F & U & O & ok \\
    Tiúma & 007835 & steep & $\geq1$ & ok & ok & ok & ok \\
    Itanhém & 007859 & moderate & $\geq1$ & F & O & O & ok \\
    Cafundó & 007864 & moderate & $\geq1$ & F & no map & O & n/a \\
    Pirapama & 007866 & steep & $\geq1$ & F & ok & ok & n/a \\
    Sicupema & 007867 & steep & $\geq1$ & OF & U & O & n/a \\
    Gurjaú & 007869 & moderate & $\geq1$ & F & U & O & n/a \\
    Duas Unas & 007873 & moderate & $\geq1$ & F & no map & no map & n/a \\
    Águas Claras & 020305 & steep & $<1$ & OF & U & O & O \\
    Canguengo & 020315 & steep & $<1$ & UF & U & ok & O \\
    \midrule
    Unflagged maps & & & & 11 & 13 & 18 & 18 \\
    \bottomrule
  \end{tabular}
\end{table}


\section{LNEC/ANA and HAND sensitivity runs}
\label{sec:supplementary-baseline-sensitivity}

LNEC/ANA computes its own peak discharge from reservoir volume and dam height
(Supplementary Section S1). HAND and HydroHP used the applied peak $Q_p$ of the
breach hydrograph that drove HydroPol2D and DamBreakNet. To test whether this
difference affects the comparison, we ran the same LNEC/ANA code again on
the 34 test dams with the applied peak. Nothing else changed. We also ran the
five failed LNEC/ANA and HAND runs again, each time relaxing the rule that
stopped it, and we ran LNEC/ANA on every dam with a fixed cross-section
spacing. We scored every map on the DEM domain, with HydroPol2D cells without
a value treated as dry. We flagged each map with the rules of
Section~\ref{sec:supplementary-map-quality}.

With the applied peak, the median CSI difference of DamBreakNet against
LNEC/ANA went from 0.25 to 0.30, and DamBreakNet was better on 25 of 31 dams in
both runs. The same three dams failed for the same reasons. The LNEC/ANA peak
was within 10\% of the applied peak on 22 of the 31 dams with maps, and between
0.71 and 18 times it overall. CSI at 0.05~m changed by less than 0.005 on 24
dams, rose on 3, and fell on 4, and its median fell from 0.36 to 0.33.

The largest changes were on the two low dams of the Discussion. On Açude Grande,
the LNEC/ANA peak was 18 times the applied peak. With the applied peak, the mean
absolute depth error fell from 1,820~m to 1.1~m and CSI rose from 0.65 to 0.75.
On Boqueirão, the LNEC/ANA peak was 3.4 times the applied peak. The depth error
fell from 23~m to 1.0~m, but the flooded area shrank and CSI fell from 0.44 to
0.22, so the map became underpredicted. On Manoel Rodrigues, the smaller peak
removed the overprediction flag, and no other flag changed.

With the rule relaxed, all five failed runs produced maps, and four of them were
overpredicted (Table~\ref{tab:supp-baseline-relaxed}). These runs are a
sensitivity test, apart from the main comparison. On Riacho da Lage and Duas
Unas, the LNEC/ANA water began one cell from the inlet, and on Riacho da Lage
its depths were far too high, with a mean absolute error of 44~m. With the
recovered maps, the median CSI difference of DamBreakNet against LNEC/ANA
changed from 0.25 to 0.24 on 34 dams, and the difference against HAND stayed at
0.24 on 34 dams. Leaving the failed runs out of the comparison therefore barely
changed the lead of DamBreakNet over either baseline.

\begin{table}[htbp]
  \caption{LNEC/ANA and HAND runs that failed under the fixed rules and were run
  again with one rule relaxed. CSI is at 0.05~m. O marks overprediction, F a
  fragmented map, and ok a map with no flag.}
  \label{tab:supp-baseline-relaxed}
  \centering
  \small
  \setlength{\tabcolsep}{4pt}
  \begin{tabular}{@{}ll>{\raggedright\arraybackslash}p{3.4cm}>{\raggedright\arraybackslash}p{3.4cm}>{\raggedright\arraybackslash}p{2.8cm}@{}}
    \toprule
    Dam & Method & Original failure & Relaxed rule & Result \\
    \midrule
    Riacho da Lage & LNEC/ANA & Water not connected to the inlet & Keep the wet piece nearest the inlet & CSI 0.33, O, F \\
    Cafundó & LNEC/ANA & Sections intersect at every rotation & Keep the unrotated sections & CSI 0.19, O \\
    Duas Unas & LNEC/ANA & Water not connected to the inlet & Keep the wet piece nearest the inlet & CSI 0.38, O, F \\
    Açude Grande & HAND & Peak exceeds the segment rating & Rating curve extended to twice the dam height & CSI 0.74, ok \\
    Duas Unas & HAND & Peak exceeds the segment rating & Rating curve extended to eight times the dam height & CSI 0.27, O \\
    \bottomrule
  \end{tabular}
\end{table}

The frozen LNEC/ANA rule places 21 cross-sections at equal spacing along the
main channel, from the inlet to the outlet. Because every domain reaches 20~km
downstream, the median reach was 28~km, so the sections lay about 1.4~km apart.
With sections this far apart, the water surface interpolated between two
sections can fall below the valley floor, and the mapped flood can then break
away from the dam, as on Nossa Senhora de Lourdes, where the frozen map reached
a CSI of only 0.002. To test this explanation, we ran the same code on every
dam with a section about every 300~m (10 grid cells), a spacing fixed before
any score was computed and not adjusted afterwards. Nothing else changed.

The denser sections often crossed each other on river bends, so this rule
mapped only 15 of the 34 test dams and 149 of the 232 external dams, against 31
and 222 for the frozen rule (Table~\ref{tab:supp-lnec-spacing}). Where it gave a
map, it was much closer to HydroPol2D. On the 14 test dams that both rules
mapped, the median CSI at 0.05~m rose from 0.16 to 0.61, and on the 143
external dams from 0.27 to 0.36. On Nossa Senhora de Lourdes it rose to 0.79.
DamBreakNet still had the higher CSI on 10 of these 15 test dams and 105 of the
149 external dams. The wide spacing of the frozen rule therefore explains much
of the low LNEC/ANA score on long reaches, but a dense spacing cannot be
applied to most valleys without crossing sections.

\begin{table}[htbp]
  \caption{LNEC/ANA with the frozen 21 cross-sections and with a fixed spacing
  of about 300~m. Values are medians over the dams each rule mapped. CSI is at
  0.05~m, and the exposure error is the absolute relative error at 0.05~m. The
  DamBreakNet lead is the median CSI difference, DamBreakNet minus LNEC/ANA, on
  the same dams.}
  \label{tab:supp-lnec-spacing}
  \centering
  \small
  \begin{tabular}{@{}lcccc@{}}
    \toprule
    & \multicolumn{2}{c}{Test dams} & \multicolumn{2}{c}{External dams} \\
    \cmidrule(lr){2-3}\cmidrule(lr){4-5}
    & 21 sections & 300~m spacing & 21 sections & 300~m spacing \\
    \midrule
    Dams mapped & 31 & 15 & 222 & 149 \\
    CSI & 0.36 & 0.60 & 0.26 & 0.36 \\
    Maximum-depth MAE (m) & 1.06 & 0.79 & 0.73 & 0.60 \\
    Exposure error & 0.70 & 0.40 & 0.87 & 0.83 \\
    DamBreakNet lead in CSI & $+0.25$ & $+0.16$ & $+0.20$ & $+0.14$ \\
    \bottomrule
  \end{tabular}
\end{table}


\section{Hydrograph response test}
\label{sec:supplementary-hydrograph-response}

We tested whether DamBreakNet responds to its hydrograph as a flood should,
without new HydroPol2D runs. We multiplied the inlet hydrograph of every test
dam by $k=0.5$, 1.5, and 2. This changed the peak and volume by $k$ but not the
timing. DamBreakNet reads the breach only through this hydrograph. We
ran the trained model with its three seeds, and again at $k=1$ as a control. The
$k=1$ maps matched the evaluated maps, with an extent overlap of at least 0.998.
Depth differed by more than 1~cm on 1,353 cells in total, by at most 1.5~m, and
these were the same cells that differed in the timing runs, so the differences
come from rerunning the model rather than from the scaling. The scaled peaks stayed
within the training range on 33 of the 34 dams. At $k=0.5$, the volume fell
below the training range on the 10 dams with reservoirs under 1~hm$^3$. At
$k=1.5$ and 2, it rose above the range on Açude Grande.

For comparison, we ran HAND with the same hydrographs. Its stage rises with the segment flow, and every HAND map grew and nested
as $k$ rose. With its fixed rules, HAND stopped when the peak exceeded the
rating curve, which ends at dam height. This happened on 1 dam at $k=0.5$,
2 dams at 1, 6 dams at 1.5, and 7 dams at 2. To compare at every factor, we extended the rating curve where
it stopped, as in Supplementary Section S10. HAND then mapped the same 33 dams
at every factor. On the 27 dams where the unchanged procedure ran at every factor,
the comparison below came out the same way at every factor.

We set four checks before the run. First, the wet area at 0.05~m should not
shrink as $k$ grows. It shrank between two factors on 11 of the 102 DamBreakNet
maps, on 7 dams, and the loss exceeded 1\% on all 7: Açude Grande (up to 13\%),
Pirapama (all three seeds, up to 11\%), Câmara (8.8\%), Cafundó (7.3\%), Pedra
Fina (3.6\%), Nilo Coelho (1.2\%), and Riacho dos Cavalos (1.1\%). Second, the
median depth over the $k=1$ extent should not fall. It fell on 4 maps, on
Açude Grande (one seed, by 25\%), Pirapama (two seeds, by 17 and 8\%), and
Riacho da Lage (1.1\%). Third, the extents should nest. At least 95\% of the
$k=1$ extent should stay wet at larger $k$, and at least 95\% of the $k=0.5$
extent should be wet at $k=1$. This failed in 54 of 306 comparisons, on 15
dams. On 4 of these dams, the lowest share was between 0.91 and 0.95. On the
other 11, it was below 0.90, with 0.77 on Pirapama. Fourth, the area
elasticity, $\ln(A_{2}/A_{0.5})/\ln 4$, had a median of 0.30 and exceeded 1
only for one seed on Canguengo. Every HAND map passed the first
three checks, and its largest elasticity was 0.52.

Thirteen of the 15 dams that failed the third check had a flagged DamBreakNet
map (Supplementary Section S9). Four failures, all on Açude Grande at $k=1.5$
and 2, used a scaled input outside the training range. The number of dams with
fragmented DamBreakNet maps was 20 at $k=0.5$, 21 at 1, 14 at 1.5, and 14 at
2.

HydroPol2D was run only at $k=1$, but its map bounds the floods at the other
factors. With the same timing, a larger inflow is expected to flood at least
the $k=1$ HydroPol2D extent, and a smaller inflow to flood only inside it. For
$k>1$ we therefore measured the share of the $k=1$ HydroPol2D extent that each
map covered. Water there that the map leaves dry is missed for certain. For
$k<1$ we measured the share of each map outside the $k=1$ HydroPol2D extent.
Those cells are false for certain. At $k=1$ the two shares are the POD and FAR
of the main comparison. Table~\ref{tab:supp-response} gives the medians over
the 33 dams.

On the median map, both methods lost 19\% of their wet area when the inflow was
halved. When it was doubled, DamBreakNet gained 19\% and HAND 26\%. The median
depth over the $k=1$ extent rose with an elasticity of 0.81 for DamBreakNet and
0.96 for HAND. The two methods did not agree on which dams respond most. The
Spearman correlation of their area elasticities was $-0.14$.

At every factor, DamBreakNet had the higher median coverage of the water that
floods for certain. The gap narrowed from 0.06 at $k=1$ to 0.01 at $k=2$, as
HAND grew more. At $k=0.5$, on the median dam, at least 10\% of the DamBreakNet
extent and 52\% of the HAND extent lay outside the $k=1$ HydroPol2D flood.
DamBreakNet covered less of the bound at $k=2$ than at $k=1$ on 3 dams, and
HAND on none. Among single seeds, 19 of the 204 maps at $k=1.5$ or 2 covered
less than at $k=1$, by up to 0.14 on Pirapama.

The bound assumes that the HydroPol2D extent grows with the inflow. We expect
this but did not test it. The test therefore shows where a response is
inconsistent and how much of the bound each method meets. It does not measure
the accuracy of either method at $k\neq1$.

\begin{table}[htbp]
  \caption{Hydrograph response of DamBreakNet and HAND on the 33 test dams that
  both mapped at every factor $k$. Coverage and share outside are medians over
  these dams, with DamBreakNet the median of its three seeds on each dam, and
  the wet-area changes are medians over all maps. The last column counts the dams
  where DamBreakNet was closer to the bound, with a higher coverage or a smaller
  share outside.}
  \label{tab:supp-response}
  \centering
  \small
  \begin{tabular}{@{}lcccc@{}}
    \toprule
    Quantity & $k$ & DamBreakNet & HAND & DamBreakNet closer \\
    \midrule
    Wet-area change from $k=1$ & 0.5 & $-19\%$ & $-19\%$ & \\
     & 2 & $+19\%$ & $+26\%$ & \\
    Coverage of the $k=1$ HydroPol2D extent & 1 & 0.88 & 0.82 & 22 \\
     & 1.5 & 0.93 & 0.87 & 22 \\
     & 2 & 0.94 & 0.93 & 20 \\
    Share outside the $k=1$ HydroPol2D extent & 1 & 0.18 & 0.55 & 30 \\
     & 0.5 & 0.10 & 0.52 & 30 \\
    \bottomrule
  \end{tabular}
\end{table}

\section{Statistical tests and basin clustering of the test dams}
\label{sec:supplementary-basin-clustering}

\paragraph{Statistical tests.}
For each hydraulic and exposure metric, we took the difference DamBreakNet
minus baseline on every dam that both methods mapped. We reported the median of
these differences. We used the two-sided Wilcoxon signed-rank test, because it
does not assume normal differences and is not driven by a few extreme values.
Exact zero differences were removed, and ties got average ranks. The
$p$-values used the asymptotic tie-corrected method without continuity
correction. The
rank-biserial effect size was $(R_+-R_-)/(R_++R_-)$, where $R_+$ and
$R_-$ are the positive and negative rank sums. If every difference was zero,
we assigned a test statistic of 0, a $p$-value of 1, and an effect size of 0.
A test needed at least 10 dams with both values before zero differences were removed.
Holm correction was applied across the three baselines within each metric,
threshold, and set, because each DamBreakNet result is tested three times. The
95\% intervals of the median difference are percentiles of 10,000 bootstrap
samples that resample dams (random seed 20260916).

Test dams in the same level-8 basin share terrain and land cover, so their
errors can be related. We measured this with the intraclass correlation $\rho$
of each difference across basins, using the one-way random-effects estimator
for unequal basin sizes. It gives a design effect $D=1+(m-1)\max(\rho,0)$
and an effective number of dams $N/D$. Here $m=\sum_i n_i^2/N$ is the
size-weighted mean number of dams per basin. The dam-level tests are the main
tests. We also repeated them with the same Holm correction. The adjusted test
divides the Wilcoxon $z$ statistic by $\sqrt{D}$, which treats the sample as
$N/D$ independent dams. The basin-unit test uses the basin as the unit, as the
most cautious bound.

\paragraph{Basin clustering.}

The 34 test dams lie in 9 level-8 basins. The basins hold 8, 6, 6, 5, 3, 3, 1, 1, and 1 dams. Dams of one
basin share a climate and a drainage network. Table~\ref{tab:supp-basin-properties}
gives the share of the variation of each dam property that lies within basins. Reservoir volume, dam height, and median slope varied
mostly within basins. The steepest terrain, given by the 90th-percentile slope, and the land cover were mostly basin properties. The
land-cover composition of the dam domains differed between basins (permutation test on Bray--Curtis dissimilarity, pseudo-$F$ 11.22,
$p$ $<0.001$). Only 22\% of its variation lay within basins. The mean
dissimilarity was 0.25 between dams of the same basin and 0.56 between dams of
different basins. Inside the HydroPol2D flood extent, the result was similar, with pseudo-$F$ 8.52, $p$ $<0.001$, and 27\% of the variation within basins.

For every contrast, Table~\ref{tab:supp-basin-contrasts} gives the intraclass correlation of the difference across basins, the
effective number of dams, and three tests. The dam-level test is the one used in the main comparison. The adjusted test divides its statistic by
the square root of the design effect. The basin-unit test treats the dams of a basin as one case. Its interval comes from 20,000 bootstrap
samples of whole basins, and its $p$-value from an exact sign-flip test of whole basins. With 8 basins, the smallest $p$-value this
test can give is 0.008 before the Holm correction, and with 9 basins it is 0.004. This test is therefore the most cautious bound and
not the main test.

\begin{table}[htbp]
  \caption{Variation of the test-dam properties within basins. The within-basin share is the within-basin sum of squares over the total. ICC is
  the intraclass correlation across the 9 basins, and $p$ is the $F$-test of a basin effect. Volume, peak, and domain area are
  on a log scale. Land-cover shares are for the dam domain and the classes that cover at least 5\% of it on average.}
  \label{tab:supp-basin-properties}
  \centering
  \small
  \begin{tabular}{@{}lccc@{}}
    \toprule
    Property & Within basins & ICC & $p$ \\
    \midrule
    Median slope & 48\% & 0.39 & 0.010 \\
    90th-percentile slope & 13\% & 0.85 & $<0.001$ \\
    Relief & 39\% & 0.53 & $<0.001$ \\
    Reservoir volume & 82\% & -0.10 & 0.706 \\
    Dam height & 52\% & 0.34 & 0.022 \\
    Peak inflow & 47\% & 0.42 & 0.007 \\
    Domain area & 38\% & 0.54 & $<0.001$ \\
    Share of savanna formation & 12\% & 0.86 & $<0.001$ \\
    Share of pasture & 34\% & 0.58 & $<0.001$ \\
    Share of sugar cane & 32\% & 0.62 & $<0.001$ \\
    Share of mosaic of uses & 22\% & 0.74 & $<0.001$ \\
    \bottomrule
  \end{tabular}
\end{table}

\begin{table}[htbp]
  \caption{Basin clustering of the differences between DamBreakNet and each baseline on the test dams. ICC is the intraclass
  correlation of the difference across basins. Negative values mean no clustering and give a design effect of 1. The effective number
  of dams is the number of dams divided by the design effect. All $p$-values are Holm-adjusted across the three baselines.}
  \label{tab:supp-basin-contrasts}
  \centering
  \footnotesize
  \setlength{\tabcolsep}{4pt}
  \begin{tabular}{@{}llcccccc@{}}
    \toprule
     & & & Effective & Dam-level & Adjusted & \multicolumn{2}{c}{Basin unit} \\
    \cmidrule(l){7-8}
    Metric & Baseline & ICC & dams & $p$ & $p$ & 95\% interval & $p$ \\
    \midrule
    CSI, 0.05~m & LNEC/ANA & 0.14 & 19 of 31 & $<0.001$ & 0.006 & [+0.12, +0.41] & 0.023 \\
    CSI, 0.05~m & HAND & 0.27 & 15 of 32 & $<0.001$ & 0.006 & [+0.14, +0.29] & 0.039 \\
    CSI, 0.05~m & HydroHP & 0.42 & 10 of 27 & $<0.001$ & 0.042 & [+0.05, +0.15] & 0.039 \\
    CSI, 0.30~m & LNEC/ANA & 0.14 & 19 of 31 & $<0.001$ & 0.005 & [+0.12, +0.38] & 0.035 \\
    CSI, 0.30~m & HAND & 0.14 & 20 of 32 & $<0.001$ & $<0.001$ & [+0.10, +0.30] & 0.035 \\
    CSI, 0.30~m & HydroHP & 0.19 & 15 of 27 & $<0.001$ & 0.012 & [+0.04, +0.18] & 0.035 \\
    CSI, 1.00~m & LNEC/ANA & 0.08 & 23 of 31 & $<0.001$ & $<0.001$ & [+0.10, +0.27] & 0.031 \\
    CSI, 1.00~m & HAND & -0.03 & 32 of 32 & $<0.001$ & $<0.001$ & [+0.28, +0.36] & 0.012 \\
    CSI, 1.00~m & HydroHP & -0.01 & 27 of 27 & $<0.001$ & $<0.001$ & [+0.03, +0.21] & 0.031 \\
    POD, 0.05~m & LNEC/ANA & -0.05 & 31 of 31 & $<0.001$ & $<0.001$ & [+0.12, +0.50] & 0.023 \\
    POD, 0.05~m & HAND & 0.56 & 10 of 32 & 0.033 & 0.248 & [-0.02, +0.12] & 0.090 \\
    POD, 0.05~m & HydroHP & 0.49 & 9 of 27 & 0.015 & 0.248 & [-0.07, -0.00] & 0.047 \\
    FAR, 0.05~m & LNEC/ANA & 0.21 & 16 of 31 & 0.570 & 0.683 & [-0.04, +0.15] & 0.641 \\
    FAR, 0.05~m & HAND & -0.11 & 32 of 32 & $<0.001$ & $<0.001$ & [-0.29, -0.14] & 0.012 \\
    FAR, 0.05~m & HydroHP & -0.35 & 27 of 27 & $<0.001$ & $<0.001$ & [-0.20, -0.10] & 0.012 \\
    Depth MAE & LNEC/ANA & -0.15 & 31 of 31 & $<0.001$ & $<0.001$ & [-0.73, -0.31] & 0.023 \\
    Depth MAE & HAND & 0.19 & 18 of 32 & $<0.001$ & $<0.001$ & [-0.55, -0.14] & 0.031 \\
    Depth MAE & HydroHP & -0.12 & 27 of 27 & $<0.001$ & $<0.001$ & [-0.19, -0.06] & 0.043 \\
    \bottomrule
  \end{tabular}
\end{table}


\section{Section-scale velocity of HydroHP}
\label{sec:supplementary-section-velocity}

HydroHP gives one mean velocity per cross-section, and its map assigns that
value to every wet cell of the section. A cell-by-cell comparison with
HydroPol2D therefore also counts the spread of velocity across the section,
which a one-dimensional model cannot represent. We compared the two models on
the HydroHP cross-sections themselves. For each of the 21 fixed sections on
the 27 dams where HydroHP ran, we took the HydroPol2D cells crossed by the
section line and weighted them equally. HydroPol2D stored the depth $h$ and
unit discharge $q$ every 5~min. From these, we computed the section-mean
velocity $\sum q/\sum h$ over the cells deeper than 0.01~m. We took its maximum
over time, as HydroHP does with $Q/A$. HydroPol2D had no water on 166 sections,
mostly near the downstream end of the reach, so we compared 401 sections on
27 dams.

The HydroHP section velocity was higher than the HydroPol2D section-mean
velocity on 389 of the 401 sections and on all 27 dams. Over sections, the
median difference was 0.73~m\,s$^{-1}$, with an interquartile range of 0.39 to
1.16~m\,s$^{-1}$. Over dams, it was 0.67~m\,s$^{-1}$. At the time of the largest
section flow, the median difference was 0.83~m\,s$^{-1}$. At that time, the
HydroHP value lay between the 10th and 90th percentiles of the HydroPol2D cell
velocities on 9\% of the sections. It was above the 90th percentile of the
HydroPol2D cell maxima on 89\% of the sections.

The spread across the section accounts for about a fifth of the HydroHP cell
error, with a median ratio of 0.22. The best single value for a section is the
mean of the HydroPol2D cell maxima. It would still miss those cells by a median
of 0.18~m\,s$^{-1}$. The HydroHP value missed them by a median of
0.87~m\,s$^{-1}$. The rest of the HydroHP error comes from a higher section
velocity.

Both models reached their largest section velocity close to their largest depth,
at a median of 0.93 (HydroHP) and 0.87 (HydroPol2D) of the time to the maximum
depth. The HydroHP maximum came in the first tenth of that time on 2\% of the
sections. The arrival of the flood front on the dry bed therefore does not
explain the difference.

Three checks bound the HydroPol2D estimate. The cell maxima of the 5-min maps
reached a median of 99.5\% of the maximum velocity that HydroPol2D recorded in
each cell at every time step, and with the every-step maxima the median HydroHP
velocity error changed by less than 0.01~m\,s$^{-1}$. The depth-weighted mean of
the cell maxima does not depend on the sampling, and HydroHP was higher than it
on 393 of the 401 sections, by a median of 0.77~m\,s$^{-1}$. Because $q$ is the
magnitude of the unit discharge, $\sum q/\sum h$ can only overestimate the
section mean where the flow is not normal to the section. That would raise the
HydroPol2D value and reduce the difference. HydroPol2D placed no limit on
velocity, and its largest velocity on these dams was 8.5~m\,s$^{-1}$.

The comparison shows that the HydroHP velocities were
higher than those of HydroPol2D at the scale of the cross-section. It does not
test which model is closer to the true flow.


\section{Model domains}
\label{sec:supplementary-domains}

Each dam has its own domain, built from the 30~m DEM before any model was run.
The algorithm priority-filled the DEM and computed D8 flow directions and flow
accumulation. It located a high-accumulation breach cell near the registered
dam. It traced the main downstream reach for 20~km, measured in a straight line
from the dam, or to the coast where the river reaches the sea first. Lakes and
reservoirs along the reach stay in the domain, and the sea is cut out of it.
HAND was then computed relative to this reach. At a distance $d$
downstream of dam $i$, the domain keeps land up to a height $T_i(d)$ above the
reach, with
\begin{equation}
  T_i(d)=H_i\left[2-\min\left(\frac{d}{1500\ \mathrm{m}},1\right)\right],
  \label{eq:variable-hand-domain}
\end{equation}
where $H_i$ is the dam height. At the dam, the domain therefore admits land up
to twice the dam height above the reach. This limit falls to one dam height at
1.5~km and beyond, so the domain is widest where the flood is highest. The
domain kept the cells with $\mathrm{HAND}\leq T_i(d)$ that connect to the inlet
or the main reach. It excluded cells, other than the inlet, that drain into the
breach from upstream.
Gaps of two cells were then closed, a one-cell buffer was added, and internal
holes were filled. The inlet cells are where the breach hydrograph enters the
rapid methods, and HydroPol2D took the hydrograph at the toe of the embankment
on the same channel (Section~\ref{sec:methods}). The outlet cells were the
largest connected band within the downstream-most 80\% of the non-inlet
perimeter. On 8 domains this band missed the place where the river leaves the
domain, so there the outlets were the perimeter cells nearest the last 20\% of
the channel inside the domain, in the lower half by elevation, together with
the cell where the channel leaves. Of the 682 domains, 668 reach 20~km
downstream and 14 end at the coast, 9 of them among the 450 primary dams.

Before the runs, a check of every domain looked for floods that would back up
against closed edges or over the dam crest. It led to changes on 22 dams. On
19, the HydroPol2D inlet cells were widened along the section at the toe until a source
level at most 0.8 dam heights above the breach bed could carry the peak
discharge. On 6, a channel one cell wide was lowered by at most 1.6~m through a
road fill on the flood path. On 7, closed edge cells that held water above the
terrain just outside were opened as outlets, and on one dam its own reservoir
basin, dry in the DEM, was removed from the domain. These changes were made
before DamBreakNet was trained, and the rapid methods received the same
domains.

\end{document}